\documentclass[journal]{IEEEtran}
\usepackage{amsmath,amssymb,amsthm,graphicx,booktabs,array,cite,url}
\usepackage[caption=false,font=footnotesize,subrefformat=simple]{subfig}
\newtheorem{proposition}{Proposition}
\newtheorem{theorem}{Theorem}
\newcommand{\avg}[1]{\left\langle #1\right\rangle}
\begin{document}
\title{Selective Wireless Energy Transfer\\With Nonlinear Rectifier Memory}
\author{Ahmed El Shafie,~\IEEEmembership{Senior Member,~IEEE}\thanks{Ahmed El Shafie is with Apple Inc., San Diego, CA, USA.}}
\maketitle
\begin{abstract}
With a common radio-frequency (RF) excitation, receivers with identical static responses but different response times can deliver different load powers when the order and duration of the transmitted power levels change, even though the fraction of time spent at each level remains fixed. We derive exact periodic powers and switching limits for asymmetric dynamics, and characterize spectral selectivity, peak-feasible waveform synthesis, and joint load-power optimization for symmetric dynamics. Under mean and peak power constraints without a bandwidth restriction, we derive exact individual power bounds for binary excitation and for arbitrary profiles in specified two-rate and prescribed-voltage diode models. For two otherwise identical contractive rectifiers, nested duty-cycle envelopes characterize the exact asymptotic binary power-gap limits as the response-time ratio tends to infinity. We further establish conditions for exact joint optima and a convergent block-based optimization method for finite response-time ratios. For a carrier-averaged nonlinear diode, second-order spectral analysis identifies the voltage threshold for reversal under prescribed terminal voltage. We prove that sufficiently small nonconstant modulation about a static resistance match favors the faster of two otherwise identical receivers, with a uniform selectivity coefficient above 0.56 within the no-breakdown regime at positive operating amplitudes. At equal available RF power, the faster receiver delivers 30\% more load power in a matched example, although approximately 1~dB of additional path loss removes this advantage. With local threshold calibration and feasible hold power, common activation and reset schedules enable class selection for the evaluated fixed-link gains spanning 20~dB, including reference and response-time uncertainty. These results characterize selectivity through waveform timing without spatial beamforming or explicit address signaling.
\end{abstract}
\begin{IEEEkeywords}
Wireless power transfer, nonlinear energy harvesting, rectifier memory, multisine waveform design, selective energy delivery.
\end{IEEEkeywords}
\section{Introduction}
Rectifier memory introduces a temporal degree of freedom for selective wireless energy delivery. Because the output voltage depends on the duration and order of the power levels, receivers with identical static responses can deliver different load powers even when channel gains and the distribution of transmitted power remain fixed. Here, a fixed power distribution means that the probability distribution of $T(t)$ over one period is unchanged. For a finite-level waveform, this is equivalent to keeping the dwell fraction at each power level fixed.

Selective activation is relevant to energy-constrained devices addressed by the Third Generation Partnership Project (3GPP) Ambient Internet of Things (IoT) specifications~\cite{tr38848,ts38291,ts38191,ts38194} and IEEE P802.11bp~\cite{ieeeamp}. Group triggering~\cite{ts22369}, low-power wake-up signaling~\cite{ieeewur,wurtiming,tr38869,nrwur19,wurhighlight}, passive wake-up receivers~\cite{passivewur}, and unified energy and information receivers~\cite{dem1,dem2,mav2026,ashraf2026} motivate mechanisms that select receivers before decoding. Charging waveforms also face peak and spectral constraints, addressed by techniques such as crest factor reduction and digital predistortion~\cite{braithwaite}.

Static nonlinear harvester models have provided a basis for resource allocation and signal design~\cite{boshkovska,clerckxsurvey,morsi2020}. While multisine designs exploit rectifier nonlinearity~\cite{clerckx}, the interaction between tone spacing and rectifier bandwidth~\cite{bandwidthprior} illustrates the importance of temporal dynamics. Shanin \emph{et al.}~\cite{shanin1,shanin2} model rectifier memory in simultaneous wireless information and power transfer (SWIPT), and Demarchou \emph{et al.}~\cite{dem1,dem2} examine its role in integrated receivers. Ayir \emph{et al.}~\cite{ayir} establish pulsed-tone optimality for an envelope-distribution model, while measurements~\cite{ayirpapr,ayirmismatch} relate efficiency to input power, peak-to-average power ratio, load resistance, and mismatch.

Existing multiuser and fairness designs~\cite{shaninmulti,fair} optimize energy delivery across receivers, while Zhang \emph{et al.}~\cite{zhangselect} exploit differences in resonant frequencies to select loads. Here the discriminating frequency is that of the power envelope, governed by rectifier response times. We characterize the joint load-power region under a common waveform at a fixed power distribution. By exploiting differences in rectifier dynamics, the proposed approach enables selective energy delivery under common RF excitation without spatial beamforming or explicit address signaling.

One motivating application is selective wake-up in energy-constrained IoT networks. Devices can be grouped by distance from the RF transmitter or by long-term channel gain, so devices within a group may experience comparable path losses. In that setting, received power alone provides limited selectivity. Differences in rectifier response times provide an additional way to distinguish devices using the timing of a common transmitted waveform. With suitable activation and reset thresholds and a feasible hold power, the mechanism can potentially activate a target receiver class within a group while leaving the other devices inactive in the final state. This application motivates the equal-link-gain comparisons, while the unequal-gain analysis examines robustness to variations in received power.

Our main contributions are as follows.
\begin{itemize}
\item We derive exact finite-level periodic responses, rapid- and slow-switching limits, and approximation bounds for asymmetric rectifiers. The short-period expansions also characterize the effect of excitation order on receiver preference. For symmetric dynamics, voltage nesting yields activation and reset conditions for sequential class selection.
\item We characterize the symmetric spectral power region and derive the modulation frequency maximizing pairwise contrast. The attainable small-variance affine region leads to linear programs (LPs) for selective delivery and fairness. Peak-feasible multitone synthesis and on-off optimality connect these results to waveform design.
\item We characterize exact individual power extrema under binary excitation and derive closed-form bounds for two-rate rectifiers, including arbitrary power profiles under specified curvature and asymmetry conditions. For prescribed-voltage diodes, we obtain exact arbitrary-profile extrema and identify when contiguous binary pulses are optimal at a fixed period.
\item We derive the exact asymptotic joint binary power-gap limits for two otherwise identical contractive rectifiers and construct nested waveforms attaining them in the limit. We also establish conditions for exact joint optima without requiring a large response-time ratio and derive a convergent block-based optimization framework with explicit error bounds for general contractive receivers.
\item For nonlinear diodes, we develop second-order spectral design and link the prescribed-voltage reversal threshold to local-duty curvature. We prove a uniform matched-resistance selectivity bound, calibrate reduced rectifier dynamics, and quantify conversion efficiency and path-loss sensitivity. Common activation and reset schedules with calibrated thresholds address class selection under unequal fixed-link gains and reference and time-constant uncertainty.
\end{itemize}
\section{System Model and Charging Waveforms}\label{sec:common}
For periodic charging, let $T(t)$ denote normalized transmitted RF power, $P>0$ the period (s), and $t$ time (s). For any integrable periodic $\varphi(t)$, write $\avg{\varphi}=P^{-1}\int_0^P\varphi(t)\,dt$. The power constraints are
\begin{equation}\label{eq:constraints}
0\le T(t)\le M,\qquad \avg{T}=1,
\end{equation}
where $M\ge1$ is the normalized peak power. 

\begin{figure}[!t]
\centering\includegraphics[width=0.84\columnwidth]{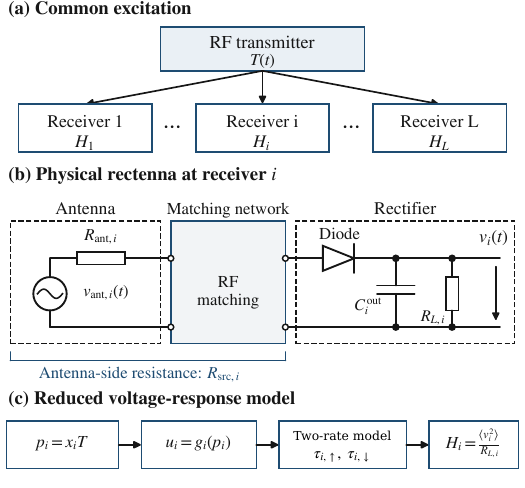}
\caption{(a) Common RF excitation of heterogeneous receivers through fixed, frequency-flat links. (b) Physical rectenna architecture redrawn using the notation of this paper, based on~\cite{shanin1,shanin2}. The antenna and matching network form the antenna-side Th\'evenin equivalent, with an assumed direct-current return path. (c) Reduced two-rate voltage-response model with charging and discharging time constants.}\label{fig:systemmodel}
\end{figure}

Let $L$ be the number of receivers and let $i\in\{1,\ldots,L\}$ index those sharing the RF excitation in Fig.~\ref{fig:systemmodel}(a). Each rectenna comprises an antenna, matching network, and diode rectifier with output capacitance $C_i^{\rm out}$ (F) and load resistance $R_{L,i}$~\cite{shanin1,shanin2}. Figure~\ref{fig:systemmodel}(b) shows the antenna open-circuit voltage $v_{\rm ant,i}(t)$ and resistance $R_{\rm ant,i}$. The output voltage $v_i(t)$ carries the dependence on past excitation. In periodic steady state the stored capacitor energy is unchanged across period boundaries. Under a resistive approximation at the carrier, the antenna and matching network form a Th\'evenin equivalent at the rectifier input. Its resistance $R_{\rm src,i}$, referred to as the antenna-side resistance, generally differs from $R_{\rm ant,i}$.

We first describe rectifier memory using the reduced first-order voltage model in Fig.~\ref{fig:systemmodel}(c). Let $x_i$ denote the mean RF power (W) delivered to the input terminals of rectifier $i$ assuming a fixed link and no coupling between receivers. The reduced model prescribes $p_i(t)=x_iT(t)$ independently of the rectifier state. Comparisons at common $x_i$ fix delivered input power, whereas the source-coupled diode model accounts for available RF power. The output voltage approaches its static value at the applied RF power, and the charging and discharging rates can differ~\cite{mav2026}. Define the driving voltage $u_i(t)=g_i(x_iT(t))$, where $g_i$ is the bounded nonnegative static voltage response (V). We adopt the two-rate model
\begin{equation}\label{eq:asymode}
\dot v_i=\begin{cases}
(u_i-v_i)/\tau_{i,\uparrow},&u_i\ge v_i,\\
(u_i-v_i)/\tau_{i,\downarrow},&u_i<v_i,
\end{cases}
\end{equation}
where $\tau_{i,\uparrow}$ and $\tau_{i,\downarrow}$ are positive charging and discharging time constants (s). Linearization of a smooth scalar rectifier yields a single local response time, motivating the symmetric model. When $\tau_{i,\uparrow}=\tau_{i,\downarrow}=\tau_i$, the model reduces to
\begin{equation}\label{eq:ode}
\tau_i\dot v_i(t)+v_i(t)=u_i(t).
\end{equation}
Section~\ref{sec:calibration} calibrates the two-rate model to the nonlinear circuit. Equal charging and discharging times are required for the reduced-model spectral and quadratic optimality results.
For load resistance $R_{L,i}>0$ ($\Omega$), delivered load power (W) is
\begin{equation}\label{eq:harvest}
H_i=\frac{\avg{v_i^2}}{R_{L,i}}.
\end{equation}

The driving-voltage interval is invariant, and the two-rate drift decreases in voltage with slope at most $-1/\max\{\tau_{i,\uparrow},\tau_{i,\downarrow}\}$. The period map is therefore a contraction with a unique attracting fixed point. A passive static voltage law satisfies $g_i(p_{\rm in})^2/R_{L,i}\le p_{\rm in}$ at each input power $p_{\rm in}$. This condition ensures $H_i\le x_i$ in the symmetric case. For asymmetric dynamics, physical feasibility additionally requires $H_i\le x_i$. The unrestricted-profile extrema below use the input constraints alone. They retain their achievability claims under this additional power constraint only when the optimizing constructions satisfy it. Normalized affine-model powers use the scales specified in Section~\ref{sec:numerical}.

For finite-tone charging, the normalized complex envelope is
\begin{equation}\label{eq:tones}
s_N(t)=\sum_{k=0}^{N-1}a_k e^{j2\pi k t/P},\quad T_N(t)=|s_N(t)|^2,
\end{equation}
where $j$ is the imaginary unit ($j^2=-1$), $a_k$ is the normalized complex coefficient at grid index $k$, $N$ is the number of equally spaced tone positions, and $\sum_k|a_k|^2=1$. The tone spacing and span are $1/P$ and $(N-1)/P$, respectively. We impose $T_N(t)\le M$ and $(N-1)/P\le B_{\rm tone}$, where $B_{\rm tone}$ is the admitted tone span (Hz).

We assume frequency-flat links and matching over the tone span. Frequency-selective links require receiver-specific inputs. The finite-duration activation and reset schedules use a separate preparation and hold power budget. Standard-specific emission limits and hardware implementation are outside our scope. Table~\ref{tab:principalnotation} summarizes the principal notation used throughout the paper.
\begin{table}[!t]

\centering
\caption{Principal notation}
\label{tab:principalnotation}
\begin{tabular}{@{}p{0.23\columnwidth}p{0.70\columnwidth}@{}}
\toprule
Symbol & Meaning\\\midrule
$T(t),M$ & Normalized transmitted power and peak limit (dimensionless)\\
$P$ & Period (s)\\
$L,i$ & Number and index of receivers (dimensionless)\\
$x_i,p_i(t)$ & Mean and instantaneous delivered input RF power (W)\\
$g_i,u_i,v_i$ & Static voltage response, driving and output voltages (V)\\
$R_{L,i},C_i^{\rm out}$ & Load resistance ($\Omega$), output capacitance (F)\\
$\tau_{i,\uparrow},\tau_{i,\downarrow},\tau_i$ & Charging, discharging and symmetric times (s)\\
$H_i$ & Average delivered load power (W)\\
$P_{\rm blk}$ & Block duration (s)\\
$\mathcal D_{\rm A},\mathcal D_{\rm R}$ & Normalized activation and reset durations (dimensionless)\\
$N,B_{\rm tone}$ & Number of tone positions (dimensionless); admitted tone span (Hz)\\
$d_{\rm on},d,\Lambda_i$ & High-level duty fraction, local duty coordinate, and discharge-to-charge time ratio (dimensionless)\\
$\alpha_i,\gamma_i$ & Affine voltage intercept and slope (V)\\
$c_i^{\rm drv},\mathcal R_i$ & Common-profile voltage scale (V for dimensionless profile); retained-variance fraction (dimensionless)\\
$\sigma_T^2,\nu_k$ & Normalized power variance and spectral weight (dimensionless)\\
$r_\tau,\chi_{\mathrm{dio}}$ & Reduced-model and intrinsic diode time ratios (dimensionless)\\
$y_i,\varrho_i,\tau_i^{\mathrm{dio}}$ & Normalized diode voltage and diode parameter (dimensionless); intrinsic time (s)\\
$\mu_i,\tau_{{\rm eff},i}$ & Normalized drift slope magnitude (dimensionless); effective time (s)\\
$\varsigma_{\rm g},y_{\rm c}$ & Selectivity coefficient and normalized reversal voltage (dimensionless)\\
$a_i^{\mathrm{dio}},a_i^{\rm oc}$ & Normalized terminal and open-circuit amplitudes (dimensionless)\\
$P_{{\rm acc},i},P_{{\rm av},i}$ & Accepted and available RF power (W)\\
$\eta_{{\rm dc},i},\eta_{{\rm rx},i}$ & Conversion and receiver efficiencies (dimensionless)\\\bottomrule
\end{tabular}
\end{table}
\section{Periodic Load Power and Selective Activation}\label{sec:exactharvest}
\subsection{Two-Level Periodic Excitation}
Two-level excitation allows the switching period to vary at a fixed power distribution. Its exact periodic response also provides the dwell maps used for finite-level waveforms and pulse arrangements.
Consider lower and upper power levels $T_L,T_H$, respectively, where $0\le T_L\le T_H\le M$. The upper level occupies a fraction $d_{\rm on}\in(0,1)$ of each period, with $d_{\rm on} T_H+(1-d_{\rm on})T_L=1$. Write $u_{i,L}=g_i(x_iT_L)$, $u_{i,H}=g_i(x_iT_H)$, and $\Delta_i=u_{i,H}-u_{i,L}$.
Assume $u_{i,H}>u_{i,L}$ and one upper-level dwell followed by one lower-level dwell per period. In periodic steady state the voltage increases on the upper dwell and decreases on the lower dwell. Define the two exponential factors
\begin{equation}\label{eq:asymdecay}
\begin{aligned}
\delta_{i,H}&=e^{-d_{\rm on}P/\tau_{i,\uparrow}},\\
\delta_{i,L}&=e^{-(1-d_{\rm on})P/\tau_{i,\downarrow}}.
\end{aligned}
\end{equation}
Let $v_{i,0}$ and $v_{i,1}$ denote the voltages at the beginning and end of the upper-level interval, respectively. Composition of the two exponential responses yields the periodic trough and peak,
\begin{align}
 v_{i,0}&=u_{i,L}+\frac{\Delta_i\delta_{i,L}(1-\delta_{i,H})}{1-\delta_{i,H}\delta_{i,L}},\label{eq:asymtrough}\\
 v_{i,1}&=u_{i,L}+\frac{\Delta_i(1-\delta_{i,H})}{1-\delta_{i,H}\delta_{i,L}}.\label{eq:asympeak}
\end{align}
Both endpoints lie between the driving voltages. Define $\Delta v_i=v_{i,1}-v_{i,0}$ and $v_{i,{\rm mid}}=(v_{i,1}+v_{i,0})/2$. Integrating $u_i^2-v_i^2=\tau_{i,\rm act}(u_i+v_i)\dot v_i$ over each dwell, where $\tau_{i,\rm act}$ is the applicable time constant, yields
\begin{align}\label{eq:asymcompact}
R_{L,i}H_i(P)&=d_{\rm on}u_{i,H}^2+(1-d_{\rm on})u_{i,L}^2\nonumber\\
&\quad+\frac{\Delta v_i}{P}\big[\tau_{i,\downarrow}(u_{i,L}+v_{i,{\rm mid}})\nonumber\\
&\hspace{35mm}-\tau_{i,\uparrow}(u_{i,H}+v_{i,{\rm mid}})\big].
\end{align}
For equal charging and discharging time constants, this reduces to
\begin{equation}\label{eq:square}
H_i=\frac{d_{\rm on}u_{i,H}^2+(1-d_{\rm on})u_{i,L}^2}{R_{L,i}}-\frac{\tau_i\Delta_i\Delta v_i}{PR_{L,i}}.
\end{equation}
In the rapid-switching limit, both endpoints converge to the rate-weighted mean $[d_{\rm on}u_{i,H}/\tau_{i,\uparrow}+(1-d_{\rm on})u_{i,L}/\tau_{i,\downarrow}]/[d_{\rm on}/\tau_{i,\uparrow}+(1-d_{\rm on})/\tau_{i,\downarrow}]$. In the slow-switching limit, the mean squared output voltage tends to the duty-weighted mean of the squared equilibrium voltages. Asymmetric dynamics can therefore change both the mean and variance of the output voltage. Finite-level excitation composes the corresponding dwell maps (Appendix~\ref{app:finite}). Appendix~\ref{app:globaltwo} gives fixed-period pulse optimality and global individual power bounds.
\subsection{Switching Limits and Receiver Ordering}
To predict receiver ordering without solving the full periodic trajectory, we extend the two switching limits to general voltage distributions.

Define $\Lambda_i=\tau_{i,\downarrow}/\tau_{i,\uparrow}$ and $(z)_+=\max\{z,0\}$. Write $u_i(t)=u_i^{\rm ph}(t/P)$ with a fixed bounded nonnegative phase profile $u_i^{\rm ph}$ of unit period. Let $\mathfrak e_i$ denote the unique solution of
\begin{equation}\label{eq:expectile}
\Lambda_i\int_0^1(u_i^{\rm ph}-\mathfrak e_i)_+ds=\int_0^1(\mathfrak e_i-u_i^{\rm ph})_+ds,
\end{equation}
where $s$ is normalized phase. The balance of the upward and downward drifts defines the expectile~\cite{neweypowell} of the voltage distribution at level $\Lambda_i/(1+\Lambda_i)$. It equals the mean driving voltage for equal time constants and exceeds it for slower discharge under nonconstant excitation.
\begin{proposition}\label{prop:asymgeneralend}
For the fixed phase profile, the periodic output converges uniformly to $\mathfrak e_i$ as $P\to0$. For piecewise-continuous $u_i^{\rm ph}$, the limiting average powers are
\begin{equation}\label{eq:asymgeneralend}
H_i(0^+)=\mathfrak e_i^2/R_{L,i},\quad H_i(\infty)=\avg{u_i^2}/R_{L,i}.
\end{equation}
For two receivers with a common driving-voltage profile and equal load resistances, let the slower time constants equal $r_\tau>1$ times the faster ones. Then $H_{\rm slow}(P)=H_{\rm fast}(P/r_\tau)$. If $\mathfrak e_i^2>\avg{u_i^2}$, some period favors the slower receiver for every $r_\tau>1$. Conversely, the reverse strict inequality guarantees a period favoring the faster receiver.
\end{proposition}
\begin{proof}
The invariant interval bounds $|\dot v_i|$, so the voltage oscillation over one period is $O(P)$. Replacing the voltage by its mean in the averaged state equation introduces an $O(P)$ error. The averaged drift is strictly decreasing with slope at most $-1/\max\{\tau_{i,\uparrow},\tau_{i,\downarrow}\}$ and root \eqref{eq:expectile}, giving uniform convergence. At any continuity point of the phase profile, the duration of a preceding nearly constant-drive phase interval grows with $P$. Contraction and comparison with constant drives yield pointwise convergence to the drive, and bounded convergence gives the slow limit. Time rescaling in \eqref{eq:asymode} gives the receiver identity. If $H_{\rm fast}(P/r_\tau)\le H_{\rm fast}(P)$ for all $P$, iteration yields $H_{\rm fast}(0^+)\le H_{\rm fast}(P)$. The slow limit contradicts the first strict inequality. Reversing the inequalities proves the other case.
\end{proof}
Energy consistency requires $\mathfrak e_i^2/R_{L,i}\le x_i$ in the rapid limit. The stronger condition $\operatorname*{ess\,sup}_t u_i^2/R_{L,i}\le x_i$ ensures this bound at every period. For two levels, \eqref{eq:expectile} reduces to the rate-weighted mean above. When $u_{i,L}=0$, the condition $\mathfrak e_i^2>\avg{u_i^2}$ is equivalent to $\Lambda_i>1+d_{\rm on}^{-1/2}$. For half-duty excitation this threshold is $1+\sqrt{2}\approx2.41$. Section~\ref{sec:jointglobal} examines the corresponding joint selectivity limits.
With $\|z\|_2=\sqrt{\avg{|z|^2}}$ and $\tau_{i,\min},\tau_{i,\max}$ the smaller and larger time constants, respectively, the response to a perturbed drive $\widetilde u_i$ satisfies $\|v_i-\widetilde v_i\|_2\le\sqrt{\tau_{i,\max}/\tau_{i,\min}}\|u_i-\widetilde u_i\|_2$. For drives with a square-integrable derivative, $\|v_i-u_i\|_2\le\tau_{i,\max}\|\dot u_i\|_2$. Under half-duty binary excitation with zero lower voltage, $2<\Lambda_i<3$ guarantees slow-receiver preference at sufficiently short periods and fast-receiver preference at sufficiently long periods, for otherwise identical receivers with proportionally scaled times. Moreover, reversing the order of multilevel excitation can reverse receiver preference at sufficiently short periods. See Appendix~\ref{app:asymbounds} for the bounds and expansions.
\subsection{Selective Wake-Up and Receiver Grouping}
If the faster receiver reaches a higher peak or a lower trough under common excitation, a voltage threshold between the corresponding extrema can distinguish the classes even when their mean voltages coincide. Activation or reset occurs when the corresponding extremum reaches its threshold.
\begin{proposition}\label{prop:wakeorder}
For a common bounded periodic driving voltage in \eqref{eq:ode}, with $\tau_{\mathrm{fast}}<\tau_{\mathrm{slow}}$, the steady-state output-voltage ranges satisfy
\begin{equation}\label{eq:wakeorder}
\min_t v_{\mathrm{fast}}\le\min_t v_{\mathrm{slow}}
\le\max_t v_{\mathrm{slow}}\le\max_t v_{\mathrm{fast}}.
\end{equation}
Both mean voltages are equal, and $H_{\mathrm{slow}}\le H_{\mathrm{fast}}$ for equal load resistances.
\end{proposition}
\begin{proof}
The ratio of the slow to the fast transfer function is a weighted sum of a unit gain and the slow filter. Consequently,
\begin{align}
v_{\mathrm{slow}}(t)&=\frac{\tau_{\mathrm{fast}}}{\tau_{\mathrm{slow}}}v_{\mathrm{fast}}(t)\nonumber\\
&\quad+\left(1-\frac{\tau_{\mathrm{fast}}}{\tau_{\mathrm{slow}}}\right)\nonumber\\ &\qquad\times\int_0^\infty\frac{e^{-t_{\rm lag}/\tau_{\mathrm{slow}}}}{\tau_{\mathrm{slow}}}v_{\mathrm{fast}}(t-t_{\rm lag})\,dt_{\rm lag}.
\end{align}
Here $t_{\rm lag}$ denotes the integration delay. The weights are nonnegative and sum to one, yielding \eqref{eq:wakeorder}. Time averaging gives equal means, and Jensen's inequality gives the power ordering.
\end{proof}
For zero initial voltage and nonnegative common drive, extend the fast voltage by zero before excitation. The same identity bounds the slow voltage by the largest fast voltage attained so far. The fast receiver therefore reaches any common positive activation threshold no later than the slow receiver.

With a common activation threshold, the nested ranges favor groups of faster receivers. An undervoltage reset stage can then remove faster members of an initially active group, retaining slower classes. Assume initially inactive devices at zero voltage, a common driving-voltage response to $T$, circuit parameters independent of activation state, and distinct symmetric time constants ordered from smallest to largest. Let $0<v_{\rm R}<v_{\rm A}<u_{\rm w}$ be the reset, activation, and feasible high-drive levels. To select class $k$, apply $u_{\rm w}$ for $t_{k,{\rm A}}\le t_{\rm w}<t_{k+1,{\rm A}}$, where $t_{i,{\rm A}}=\tau_i\ln[u_{\rm w}/(u_{\rm w}-v_{\rm A})]$. Next, apply zero drive for $\max_{i<k}t_{i,{\rm R}}\le t_{\rm r}<t_{k,{\rm R}}$, where $t_{i,{\rm R}}=\tau_i\ln[u_{\rm w}(1-e^{-t_{\rm w}/\tau_i})/v_{\rm R}]$. Omit the activation upper bound for the last class and the reset stage for the first. With hysteretic activation and reset, a feasible constant hold between thresholds retains the selected state. If the high, zero, and hold drives are feasible, $v_{\rm A}/v_{\rm R}\ge e$ suffices for every class to be selectable (Appendix~\ref{sec:sequentialwake}). Under periodic excitation, the mean voltage cannot distinguish these symmetric responses. Devices within a class require another addressing mechanism.
\section{Spectral Selectivity and Waveform Design}\label{sec:dynamicregion}
The preceding analysis shows how unequal charging and discharging rates can affect receiver ordering. When $\tau_{i,\uparrow}=\tau_{i,\downarrow}=\tau_i$, the dynamics are linear in the driving voltage, so its spectral components provide a direct means of characterizing load power and designing selective charging waveforms.
\subsection{Spectral Representation of Load Power}
For a symmetric receiver, the mean driving voltage determines the constant component of the output, and the response time determines how much of each nonconstant component reaches the load.

Let $u_i(t)=\sum_{k\in\mathbb Z}U_{i,k}e^{jk\omega_0 t}$ be the Fourier series of a square-integrable real periodic driving voltage, where $\omega_0=2\pi/P$ is the fundamental angular frequency (rad/s). The frequency response is $1/(1+jk\omega_0\tau_i)$, so Parseval's identity gives
\begin{equation}\label{eq:fourier}
H_i=\frac{1}{R_{L,i}}\sum_{k\in\mathbb Z}\frac{|U_{i,k}|^2}{1+k^2\omega_0^2\tau_i^2}.
\end{equation}
For a fixed phase profile with positive voltage variance, increasing the period lowers the harmonic frequencies without changing their coefficients. The receivers therefore retain more of the driving-voltage variance, and load power increases strictly from $\avg{u_i}^2/R_{L,i}$ to $\avg{u_i^2}/R_{L,i}$. Because a nonlinear $g_i$ can generate additional harmonics even with two RF tones, the driving-voltage coefficients $U_{i,k}$ must be distinguished from the RF tone coefficients in \eqref{eq:tones}.
Let $H_i^{\rm stat}(p_{\rm in})\ge0$ denote a continuous memoryless load-power response on $[0,x_i M]$. To compare the dynamic and memoryless systems with the same static response, choose
\begin{equation}\label{eq:match}
g_i(p_{\rm in})=\sqrt{R_{L,i}H_i^{\rm stat}(p_{\rm in})}.
\end{equation}
At fixed waveform, dominated convergence in \eqref{eq:fourier} as $\tau_i\to0$ gives $H_i\to\avg{H_i^{\rm stat}(x_iT)}$. Periodicity also gives $\avg{H_i^{\rm stat}(x_iT)}-H_i=\tau_i^2\avg{\dot v_i^2}/R_{L,i}$. If $g_i$ is Lipschitz with constant $\ell_{g,i}$ (V/W) and the tone span is at most $B_{\rm tone}$, then
\begin{equation}\label{eq:uniform}
0\le\avg{{ H_i^{\rm stat}(}x_iT)}-H_i\le\frac{(2\pi B_{\rm tone}\tau_i \ell_{g,i}x_i)^2(M-1)}{R_{L,i}}.
\end{equation}
For finite-tone $T$ and Lipschitz $g_i$, $u_i$ is absolutely continuous. We used $\avg{\dot v_i^2}\le\avg{\dot u_i^2}$, $\avg{\dot T^2}\le(2\pi B_{\rm tone})^2\avg{(T-1)^2}$ and $\avg{T^2}\le M$. The bound is uniform over the admitted waveforms. Even a Lipschitz static power response can produce a non-Lipschitz voltage response at zero through the square-root mapping in \eqref{eq:match}.
\subsection{Variance Retention and Pairwise Selectivity}
To design a waveform that favors the faster receiver, we need to know how much variance the slower receiver must retain for a given retention at the faster one. The common spectral weights yield a sharp relationship between these two quantities.
The normalized variance depends on the response time and spectral weights, independently of the drive amplitude and DC component.

Suppose $u_i(t)=u_{i,0}^{\rm drv}+c_i^{\rm drv} w(t)$, where $w$ is a common real periodic waveform with positive variance, $u_{i,0}^{\rm drv}$ and $c_i^{\rm drv}\ne0$ are constants, and $r_\tau=\tau_{\mathrm{slow}}/\tau_{\mathrm{fast}}\ge1$. Let $\mathcal R_i$ denote the ratio of output voltage variance to driving voltage variance. With Fourier coefficients $\widehat w_k$ of $w$ and harmonic indices $k$ and $m$, define $q_k=|\widehat w_k|^2/\sum_{m\ne0}|\widehat w_m|^2$ for $k\ne0$. Equation \eqref{eq:fourier} gives
\begin{equation}\label{eq:retention}
\mathcal R_i=\sum_{k\ne0}\frac{q_k}{1+k^2\omega_0^2\tau_i^2}.
\end{equation}
\begin{proposition}\label{prop:jensen}
The retained fractions of driving-voltage variance satisfy
\begin{equation}\label{eq:jensen}
\frac{\mathcal R_{\mathrm{fast}}}{r_\tau^2+(1-r_\tau^2)\mathcal R_{\mathrm{fast}}}\le\mathcal R_{\mathrm{slow}}\le\mathcal R_{\mathrm{fast}}.
\end{equation}
\end{proposition}
\begin{proof}
Set the fast-rectifier retention factor $z_k=(1+k^2\omega_0^2\tau_{\mathrm{fast}}^2)^{-1}$. The slower rectifier's retention factor at harmonic $k$ is $\psi(z_k)$, where $\psi(z)=z/[r_\tau^2+(1-r_\tau^2)z]$. For $0\le z\le1$ and $r_\tau\ge1$, $\psi(z)\le z$ and $\psi$ is convex. Jensen's inequality gives $\mathcal R_{\mathrm{slow}}=\sum q_k \psi(z_k)\ge \psi(\sum q_k z_k)=\psi(\mathcal R_{\mathrm{fast}})$. Averaging $\psi(z_k)\le z_k$ gives the upper bound.
\end{proof}

For unequal time constants, equality at the lower boundary requires a single nonzero frequency magnitude.

For an affine static voltage response, $u_i=\alpha_i+\gamma_iT$, where $\gamma_i>0$ is the slope and $\alpha_i\ge0$ is the voltage intercept. The delivered load power is
\begin{equation}\label{eq:affine}
H_i=\frac{(\alpha_i+\gamma_i)^2+\gamma_i^2 \sigma_T^2\mathcal R_i}{R_{L,i}},\quad \sigma_T^2=\avg{(T-1)^2}.
\end{equation}
With $T-1$ as the common driving waveform, the lower boundary of \eqref{eq:jensen} bounds the minimum slow-receiver power for prescribed variance and fast-receiver power. Attainment depends on whether the corresponding modulation frequency and amplitude satisfy the spectral and peak constraints. For more general power objectives, the variance can itself be optimized.
\subsection{Modulation Bandwidth and Peak Constraints}\label{sec:twotonefeas}
The ideal pairwise contrast may require a modulation frequency or variance that the transmitter cannot generate. For affine driving voltages, the admissible frequency span and peak envelope constrain the modulation frequency and available variance.

For a common driving spectrum with nonzero frequency magnitudes in $[f_{\min},B_{\rm tone}]$, where $f_{\min}>0$ is the lower frequency bound, let $z_-=[1+(2\pi B_{\rm tone}\tau_{\rm fast})^2]^{-1}$ and $z_+=[1+(2\pi f_{\min}\tau_{\rm fast})^2]^{-1}$. For $z_-<z_+$, convexity of $\psi$ in the proof of Proposition~\ref{prop:jensen} gives the upper bound
\begin{equation}\label{eq:chord}
\mathcal R_{\rm slow}\le\frac{(z_+-\mathcal R_{\rm fast})\psi(z_-)+(\mathcal R_{\rm fast}-z_-)\psi(z_+)}{z_+-z_-}.
\end{equation}
This is the secant bound for $\mathcal R_{\rm fast}\in[z_-,z_+]$. For affine voltage responses, the nonzero harmonics of an $N$-tone power profile lie between $1/P$ and $(N-1)/P$. Nonlinear voltage responses can generate additional harmonics.

Two RF tones at spacing $1/P$ produce $T_2(t)=1+m_T\cos(2\pi t/P+\phi)$, where $m_T=2|a_0a_1|$ and $\phi$ is their relative phase. The attainable variance satisfies
\begin{equation}\label{eq:var}
0\le\sigma_{T,2}^2=m_T^2/2\le\min\{1,M-1\}^2/2.
\end{equation}
Choose squared tone magnitudes $(1\pm\sqrt{1-m_T^2})/2$ to realize any such variance. For arbitrary peak-limited power profiles, $\sigma_T^2\le M-1$ follows from $T^2\le MT$, with equality for binary excitation at levels 0 and $M$ with duty $1/M$.
\subsection{Joint Load-Power Region}
A common spectral allocation couples all receiver powers. The resulting convex hull characterizes their simultaneous retained variances before imposing the peak constraint.

For $L$ rectifiers with proportional driving-voltage variations, define the spectral response vector at modulation frequency $f>0$ as
\begin{equation}\label{eq:retvector}
\boldsymbol\kappa(f)=\left(\frac{1}{1+(2\pi f\tau_i)^2}\right)_{i=1}^{L}.
\end{equation}

For a prescribed period and a nonzero common driving variance, define $\mathcal F_{\rm adm}$ as the set of permitted positive harmonic frequencies of the common driving waveform. A single modulation frequency determines a point in the joint retention region. Distributing variance among several frequencies forms mixtures of these points, which bounds the load-power combinations attainable under common excitation.
\begin{proposition}\label{prop:multi}
The vector of retained-variance fractions $\boldsymbol{\mathcal R}=(\mathcal R_1,\ldots,\mathcal R_L)^\top$ lies in the closed convex hull of $\{\boldsymbol\kappa(f):f\in\mathcal F_{\rm adm}\}$. For any real weight vector $\boldsymbol\xi$ ($\top$ denotes transpose),
\begin{equation}\label{eq:supportmulti}
\boldsymbol\xi^\top\boldsymbol{\mathcal R}\le\sup_{f\in\mathcal F_{\rm adm}}\boldsymbol\xi^\top\boldsymbol\kappa(f).
\end{equation}
For finite $\mathcal F_{\rm adm}$, a single admitted frequency attains the support value in the spectral relaxation. With affine driving voltages and fixed positive input variance $\sigma_T^2$ satisfying \eqref{eq:var}, that value is attained by a feasible two-tone waveform.
\end{proposition}
\begin{proof}
Equation \eqref{eq:retention} gives a convex combination of $\boldsymbol\kappa(f)$, weighted by fractions of nonzero driving spectral energy. In the finite relaxation, a linear objective is maximized by allocating all weight to a maximizing frequency. For affine voltage responses, a sinusoidal power variation with amplitude $\sqrt{2\sigma_T^2}$ is physically realizable with two tones by the construction in Section~\ref{sec:twotonefeas}, provided the variance satisfies \eqref{eq:var}. For the admitted frequency $k/P$, the tones occupy grid positions 0 and $k$, so the profile remains $P$-periodic.
\end{proof}

For an affine static voltage response, define the baseline $H_{i,0}=(\alpha_i+\gamma_i)^2/R_{L,i}$ and variance-to-power scaling $\mathcal S_i=\gamma_i^2/R_{L,i}$. Then $H_i=H_{i,0}+\mathcal S_i\sigma_T^2\mathcal R_i$. A signed weighted energy objective at fixed $\sigma_T^2$ reduces to \eqref{eq:supportmulti} with weights incorporating $\mathcal S_i$. Because every receiver retains more voltage variance at lower frequencies, positive weights favor slow excitation. Selective delivery can instead involve signed weights, for which the optimum may occur at an interior frequency. For a continuous frequency interval, write $\zeta=(2\pi f)^2$ and set the derivative of $\sum_i \xi_i/(1+\tau_i^2\zeta)$ to zero. After multiplication by $\prod_i(1+\tau_i^2\zeta)^2$, the stationary points are roots of a polynomial of degree at most $2L-2$. For a nonconstant objective, the feasible roots and interval endpoints (or their limits) determine the relaxed optimum.

In particular, for two distinct time constants $\tau_{\mathrm{fast}}<\tau_{\mathrm{slow}}$, the contrast $\mathcal R_{\mathrm{fast}}-\mathcal R_{\mathrm{slow}}$ is bounded by
\begin{equation}\label{eq:contrast}
\mathcal R_{\mathrm{fast}}-\mathcal R_{\mathrm{slow}}\le\frac{\tau_{\mathrm{slow}}-\tau_{\mathrm{fast}}}{\tau_{\mathrm{slow}}+\tau_{\mathrm{fast}}}.
\end{equation}
The response-factor difference is maximized at
\begin{equation}\label{eq:fstar}
f^\star=\frac{1}{2\pi\sqrt{\tau_{\mathrm{fast}}\tau_{\mathrm{slow}}}}.
\end{equation}
Differentiating with respect to $\zeta$ gives $-\tau_{\mathrm{fast}}^2/(1+\tau_{\mathrm{fast}}^2\zeta)^2+\tau_{\mathrm{slow}}^2/(1+\tau_{\mathrm{slow}}^2\zeta)^2=0$, whose positive solution is $1/(\tau_{\mathrm{fast}}\tau_{\mathrm{slow}})$. The contrast vanishes at both frequency extremes because both receivers track slow modulation and suppress rapid modulation. Averaging the pointwise bound proves \eqref{eq:contrast}. If a continuous frequency interval excludes $f^\star$, the endpoint on the side of the interval nearest $f^\star$ is optimal. For a discrete harmonic set, the optimum is the admitted harmonic with the largest contrast. A sinusoid attains the unconstrained contrast bound when its frequency and amplitude are feasible. The absolute power gap also depends on $H_{i,0}$, $\mathcal S_i$, and $\sigma_T^2$, and can increase with variance despite lower normalized contrast. Figure~\ref{fig:spectraldesign}(a) illustrates the resulting contrast bound. Receiver-specific power limits, considered in Section~\ref{sec:deliverylp}, require optimizing the absolute powers.

To use the spectral region for waveform optimization, we must also satisfy the peak constraint. We establish a sufficient variance condition under which every point in the hull can be synthesized.
\begin{proposition}\label{prop:smallvar}
Consider affine driving voltages, a finite set of admitted positive harmonics of $1/P$, and a prescribed power variance $\sigma_T^2>0$. Let $m_{\max}=\min\{1,M-1\}$. If
\begin{equation}\label{eq:smallvar}
\sigma_T^2\le\frac{m_{\max}^2}{2(L+1)},
\end{equation}
then every point of the spectral convex hull in Proposition~\ref{prop:multi} is realizable by a peak-feasible multitone waveform. Its power profile requires at most $L+1$ distinct positive harmonic frequencies, assuming the RF grid from zero to the highest admitted harmonic is available.
\end{proposition}
\begin{proof}
By Carath\'eodory's theorem in $\mathbb R^L$, any point of the finite spectral convex hull is a mixture of $m_f\le L+1$ response vectors at distinct positive harmonics $f_\iota$, with nonnegative combined frequency weights $\nu_\iota$ summing to one. Choose the power profile
\begin{equation}\label{eq:smallprofile}
T(t)=1+\sum_{\iota=1}^{m_f}\sqrt{2\sigma_T^2\nu_\iota}\cos(2\pi f_\iota t+\phi_\iota),
\end{equation}
where $\iota$ indexes the selected frequencies and $\phi_\iota$ are arbitrary phases. Orthogonality gives unit mean, variance $\sigma_T^2$, and the desired spectral weights. The deviation from unit mean is bounded in magnitude by $\sqrt{2\sigma_T^2}\sum_\iota\sqrt{\nu_\iota}\le\sqrt{2\sigma_T^2m_f}\le m_{\max}$. The resulting trigonometric polynomial satisfies both the peak and nonnegativity constraints. Fej\'er--Riesz factorization~\cite{dritschel} realizes it by complex RF tones on the harmonic grid, with at most $1+P\max_\iota f_\iota$ available tone positions and no greater span than $\max_\iota f_\iota$. Substitution into \eqref{eq:retention} completes the proof.
\end{proof}

For a specified mixture, the sharper sufficient condition is $\sqrt{2\sigma_T^2}\sum_\iota\sqrt{\nu_\iota}\le m_{\max}$. Beyond the sufficient variance condition, the hull is an outer bound.

\subsection{Peak-Feasible Multitone Synthesis}\label{sec:waveforms}
A desired power profile may contain infinitely many harmonics and thus be impossible to generate exactly with finitely many RF tones. We use Fej\'er smoothing to approximate the target by nonnegative trigonometric polynomials that preserve its mean and peak constraints.

Let $\widehat T_k$ denote the Fourier coefficients of a periodic power profile $T$. For a target $T^\star(t)$ satisfying \eqref{eq:constraints}, denote its coefficients by $\widehat T_k^\star$. Define the Fej\'er-smoothed power profile
\begin{equation}\label{eq:fejer}
T_N(t)=\sum_{|k|<N}\left(1-\frac{|k|}{N}\right)\widehat T_k^\star e^{j2\pi kt/P}.
\end{equation}

\begin{theorem}\label{thm:approx}
For each $N\ge1$, the profile in \eqref{eq:fejer} is realizable by at most $N$ equally spaced complex tones, satisfies the mean and peak constraints, and converges to $T^\star$ in $L^2$. For symmetric dynamics and continuous static voltage responses, the corresponding delivered load powers converge to those of $T^\star$ for fixed positive time constants. Let $g_{i,\max}=\max_{0\le p_{\rm in}\le x_i M}|g_i(p_{\rm in})|$. If $g_i$ is Lipschitz continuous with constant $\ell_{g,i}$ (V/W), then
\begin{equation}\label{eq:err}
|H_i(T_N)-H_i(T^\star)|\le\frac{2g_{i,\max} \ell_{g,i} x_i}{R_{L,i}}\|T_N-T^\star\|_2.
\end{equation}
\end{theorem}
\begin{proof}
The nonnegative, unit-integral Fej\'er kernel preserves the mean and pointwise bounds on $T^\star$ under normalized convolution. The resulting nonnegative trigonometric polynomial of degree at most $N-1$ admits a Fej\'er--Riesz spectral factor \cite{dritschel}, giving the waveform in \eqref{eq:tones}. Its unit mean gives $\sum_k|a_k|^2=1$. Parseval's identity and dominated convergence on the Fourier coefficients yield $L^2$ convergence of $T_N$ to $T^\star$. Continuity and boundedness of $g_i$ on the compact input interval imply $L^2$ convergence of the corresponding driving voltages. The first-order filter is an $L^2$ contraction because its frequency-response magnitude is at most one. The output voltages converge in $L^2$ and have norms bounded by $g_{i,\max}$. The difference between their squared norms is bounded by $2g_{i,\max}$ times their norm difference. Using the Lipschitz condition on the driving voltage gives \eqref{eq:err}.
\end{proof}

\begin{figure}[!t]
\centering\includegraphics[width=\columnwidth]{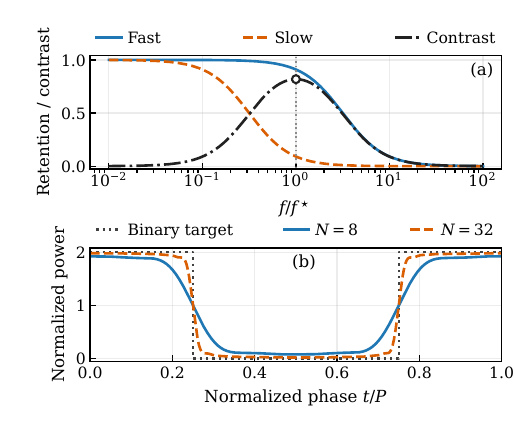}
\caption{Spectral design and finite-tone realization. (a) Variance retention and contrast for a response-time ratio of 10. (b) Peak-feasible Fej\'er profiles approximating half-duty excitation with $M=2$.}\label{fig:spectraldesign}
\end{figure}

For any normalized unclipped signal on $N$ tone positions, the Cauchy--Schwarz inequality gives
\begin{equation}\label{eq:ncap}
T_N(t)\le\left(\sum_{k=0}^{N-1}|a_k|\right)^2\le N.
\end{equation}
Figure~\ref{fig:spectraldesign}(b) illustrates the synthesis. For $B_{\rm tone}>0$, reaching peak $M$ requires $N\ge\lceil M\rceil$ and hence $P\ge(\lceil M\rceil-1)/B_{\rm tone}$. This peak condition is necessary but not sufficient for exact binary synthesis.
\subsection{On-Off Optimality}\label{sec:energyopt}
The spectral bound fixes the variance. If the variance is unrestricted, concentrating power at its extreme levels can maximize a nonnegative quadratic spectral objective. We establish this property over all measurable profiles at a fixed period.
\begin{theorem}\label{thm:onoff}
Fix $P$ and $M>1$ and allow all measurable profiles satisfying \eqref{eq:constraints} almost everywhere. Let $\widehat T_k$ denote the Fourier coefficients of the candidate power profile. For nonnegative real weights $\varpi_k$ with $\varpi_k\to0$ as $|k|\to\infty$, the objective $\sum_{k\ne0}\varpi_k|\widehat T_k|^2$ attains a maximum at a profile taking only values zero and $M$, with upper-level duty cycle $1/M$.
\end{theorem}
\begin{proof}
The feasible set is convex and compact in the weak-star topology. Moreover, Parseval's identity bounds the Fourier tail uniformly by $(M-1)\sup_{|k|>K_{\rm cut}}\varpi_k$, where $K_{\rm cut}$ is an integer cutoff. This establishes continuity of the convex objective in this topology. By Bauer's maximum principle~\cite{bauer}, a maximum occurs at an extreme point. An endpoint-valued profile cannot be a nontrivial convex combination of feasible profiles. Any other profile admits opposite mean-preserving perturbations on a positive-measure subset bounded away from both endpoints. The mean constraint gives duty cycle $1/M$.
\end{proof}
For equal affine variance-to-power scaling, the fast--slow power gap has nonnegative weights proportional to $\kappa_{\rm fast}(|k|/P)-\kappa_{\rm slow}(|k|/P)$, where $\kappa_i(f)$ is component $i$ of \eqref{eq:retvector}, and positive weighted energy sums have nonnegative weights as well. An optimal endpoint-valued profile may have multiple disjoint upper-level intervals or a more general measurable upper-level set, so its switching times remain to be optimized. The single-pulse construction evaluated below varies the period within that waveform family, and Theorem~\ref{thm:approx} gives finite-tone approximations to these profiles. A prescribed finite bandwidth adds a constraint beyond Theorem~\ref{thm:onoff}.

\subsection{Selective Delivery and Fairness Optimization}\label{sec:deliverylp}
A large normalized contrast does not necessarily satisfy a protected receiver's power limit or the minimum power required by other receivers. The attainable spectral region allows these requirements to be imposed directly on the delivered powers.

At prescribed variance $\sigma_T^2$ in the affine model, write $H_i=H_{i,0}+\mathcal S_i \sigma_T^2\sum_{k\in\mathcal K}\nu_k \kappa_i(k/P)$, where $\nu_k=q_k+q_{-k}$ is the combined weight at harmonic magnitude $k$ and $\mathcal K$ is a finite set of positive admitted harmonic indices, $\nu_k\ge0$ and $\sum_k \nu_k=1$. Let $i_{\rm tar}$ index the prioritized receiver, $\mathcal I_{\rm prot}$ the set of protected receivers, and $H_i^{\max}$ and $H_i^{\min}$ the upper and lower load-power requirements, respectively. With $\boldsymbol\nu$ the vector of combined spectral weights and $\mathbf 1$ the all-ones vector, consider
\begin{align}
\max_{\boldsymbol\nu}\quad &H_{i_{\rm tar}} \\
\mathrm{s.t.}\quad &H_i\le H_i^{\max},\quad i\in\mathcal I_{\rm prot},\\
 &H_i\ge H_i^{\min},\quad i\notin\mathcal I_{\rm prot},\\
 &\boldsymbol\nu\ge0,\quad \mathbf 1^\top\boldsymbol\nu=1.
\end{align}
All power constraints and the objective are affine in $\boldsymbol\nu$. For max-min fairness, maximize $H_{\rm fair}$ (the minimum priority-normalized power) subject to $H_i\ge H_{\rm fair}\pi_i$, with positive dimensionless priorities $\pi_i$. Under the variance condition in Proposition~\ref{prop:smallvar}, both LPs are exact and \eqref{eq:smallprofile} realizes their solutions. Beyond the sufficient variance condition, the LP gives an upper bound, and attainability requires a separate peak-feasible construction. At fixed variance within this realizable region and without upper caps, the lowest admitted harmonic maximizes every affine load power. Caps or mixed-sign nonlinear coefficients can create fairness trade-offs.

For interval uncertainty in the time constants, each retention factor decreases with its own time constant at every admitted harmonic, independently of the spectral weights. The robust lower-power constraints and worst-case target objective therefore use the upper interval endpoint, while the upper-power constraints use the lower endpoint. The robust formulation remains a linear program of the same size. In the second-order diode model, the endpoint choices reverse for negative spectral coefficients when only the time constant is uncertain.

\section{Two-Receiver Selectivity Limits Under Binary Excitation}\label{sec:jointglobal}
Individual power bounds may not be jointly attainable under common excitation because the same binary profile drives both receiver states. A sharper characterization is possible when receivers differ only in response speed. Consider a common binary waveform with upper-level indicator $b(t)\in\{0,1\}$ and mean $d_{\rm on}$. Suppose the fast and slow output voltages satisfy
\begin{align}
\dot v_{\rm fast}&=(1-b)f_{\rm L}(v_{\rm fast})+bf_{\rm H}(v_{\rm fast}),\nonumber\\
r_\tau\dot v_{\rm slow}&=(1-b)f_{\rm L}(v_{\rm slow})+bf_{\rm H}(v_{\rm slow}),\label{eq:separatedode}
\end{align}
where both receivers have the same load resistance $R_L$, and $r_\tau>1$ is the response-time ratio. Assume the two drifts are Lipschitz and uniformly contractive on a common nonnegative voltage interval with distinct low- and high-level equilibria at its endpoints. The upper-level drift is positive below its equilibrium, and the lower-level drift is negative above its equilibrium. Assume that
\begin{equation}\label{eq:separatedduty}
 d_{\rm eq}(v)=\frac{-f_{\rm L}(v)}{f_{\rm H}(v)-f_{\rm L}(v)}
\end{equation}
is strictly increasing from 0 to 1 on this interval. These assumptions hold for the two-rate model and the binary diode models when the receivers differ only in capacitance. Write $Q(d)=[d_{\rm eq}^{-1}(d)]^2/R_L$, the common equilibrium power (W) under rapid binary excitation of duty $d$. Let $Q^+=\operatorname{conc} Q$ and $Q^-=\operatorname{conv} Q$ denote its least concave majorant and greatest convex minorant on $[0,1]$.

To bound the power difference between receivers, we first optimize each individual power. The equivalent local duty reduces this problem to the curvature of the equilibrium-power curve.
\begin{proposition}\label{prop:individual}
Under the drift assumptions above, for a single receiver with binary duty $d_{\rm on}$ and unrestricted periods, the infimum and supremum of average delivered load power are $Q^-(d_{\rm on})$ and $Q^+(d_{\rm on})$, respectively.
\end{proposition}
\begin{proof}
For the periodic state $v$, the period average of $\varphi_{\rm test}(v)\dot v$ vanishes for every continuous test function $\varphi_{\rm test}$ because the integrand is a total derivative. Under uniform time sampling, with expectation denoted by $\mathbb{E}$, the conditional mean drift vanishes. Since $f_{\rm H}(v)-f_{\rm L}(v)>0$ throughout the interval, $\mathbb{E}[b\mid v]=d_{\rm eq}(v)$. Thus $\mathbb{E}[d_{\rm eq}(v)]=d_{\rm on}$ and $H=\mathbb{E}[Q(d_{\rm eq}(v))]$. Jensen's inequality for the two envelopes gives the bounds. A mixture of at most two equilibrium duties attains each envelope value in the limit through long blocks of the prescribed fractions with rapid binary repetitions within each block. Averaging and contractivity make the state converge to the corresponding local equilibrium except for a vanishing transition fraction.
\end{proof}
Appendix~\ref{app:globaljoint} gives exact joint optima under additional curvature and asymmetry conditions, including arbitrary power profiles for affine responses.

The individual bounds do not account for common excitation. As the response-time ratio grows, the faster receiver can follow local duty changes that the slower receiver averages. This separation of time scales determines the largest attainable power difference in either direction.
\begin{theorem}[Joint selectivity at large response-time ratios]\label{thm:separated}
Under the stated common-drift assumptions, for unrestricted periods and binary duty $d_{\rm on}$, the exact asymptotic signed power-gap suprema are
\begin{align}
\lim_{r_\tau\to\infty}\sup_{P,b}(H_{\rm fast}-H_{\rm slow})&=\bigl(\operatorname{conc}[Q^+-Q]\bigr)(d_{\rm on}),\label{eq:separatedfast}\\
\lim_{r_\tau\to\infty}\sup_{P,b}(H_{\rm slow}-H_{\rm fast})&=\bigl(\operatorname{conc}[Q-Q^-]\bigr)(d_{\rm on}).\label{eq:separatedslow}
\end{align}
Both limits are approached by nested binary waveforms with three separated time scales.
\end{theorem}
\begin{proof}
For a sequence of increasing response-time ratios and admissible periodic profiles, take a weakly convergent subsequence of their joint occupation probability measures on the compact space of $(v_{\rm fast},v_{\rm slow},b)$. The average of $b$ is $d_{\rm on}$ for each measure and hence also for the limit. Denote expectation under the limiting measure by $\mathbb{E}$. Write $f(v,b)=f_{\rm L}(v)+b[f_{\rm H}(v)-f_{\rm L}(v)]$. For each periodic occupation measure, let $\psi$ and $\phi$ be continuously differentiable functions on the invariant interval and let $\Phi'=\phi$. Periodicity of $\psi(v_{\rm slow})\Phi(v_{\rm fast})$ gives
\begin{align*}
0={}&\avg{\psi(v_{\rm slow})\phi(v_{\rm fast})f(v_{\rm fast},b)}\\
&+r_\tau^{-1}\avg{\psi'(v_{\rm slow})\Phi(v_{\rm fast})f(v_{\rm slow},b)}.
\end{align*}
The second term tends to zero because its integrand is uniformly bounded. Therefore, for every pair of test functions, weak convergence gives
\begin{equation*}
\mathbb E\!\left[\psi(v_{\rm slow})\phi(v_{\rm fast})f(v_{\rm fast},b)\right]=0.
\end{equation*}
Finite sums of products of the two voltage test functions are dense in the continuous functions on the voltage rectangle. It follows that
\begin{equation*}
\mathbb E\!\left[f(v_{\rm fast},b)\mid v_{\rm fast},v_{\rm slow}\right]=0
\quad\text{almost surely}.
\end{equation*}
Next, periodicity of $\Phi(v_{\rm slow})$ gives $\avg{\phi(v_{\rm slow})f(v_{\rm slow},b)}=0$ after multiplication by $r_\tau$. Passing to the limit and using the arbitrariness of $\phi$ yields
\begin{equation*}
\mathbb E\!\left[f(v_{\rm slow},b)\mid v_{\rm slow}\right]=0
\quad\text{almost surely}.
\end{equation*}
Solving these two affine drift-balance equations for the relevant conditional means of $b$, and using the positive denominator in \eqref{eq:separatedduty}, gives
\begin{align*}
\mathbb E[b\mid v_{\rm fast},v_{\rm slow}]&=d_{\rm eq}(v_{\rm fast}),\\
\mathbb E[b\mid v_{\rm slow}]&=d_{\rm eq}(v_{\rm slow}).
\end{align*}
Put $d_{\rm f}=d_{\rm eq}(v_{\rm fast})$ and $d_{\rm s}=d_{\rm eq}(v_{\rm slow})$. Since $d_{\rm s}$ is a function of the slow voltage, the tower property gives
\begin{align*}
\mathbb E[d_{\rm f}\mid v_{\rm slow}]&=\mathbb E[b\mid v_{\rm slow}]=d_{\rm s},\\
\mathbb E[d_{\rm f}\mid d_{\rm s}]&=\mathbb E[d_{\rm s}\mid d_{\rm s}]=d_{\rm s},\\
\mathbb E[d_{\rm s}]&=\mathbb E[b]=d_{\rm on}.
\end{align*}
Conditional Jensen's inequality gives
\begin{equation*}
 Q^-(d_{\rm s})\le\mathbb{E}[Q(d_{\rm f})\mid d_{\rm s}]\le Q^+(d_{\rm s}).
\end{equation*}
The gaps are bounded by the expectations of $Q^+-Q$ and $Q-Q^-$ at $d_{\rm s}$. Applying Jensen's inequality to their concave majorants gives \eqref{eq:separatedfast} and \eqref{eq:separatedslow} as bounds on the respective limit superiors. Compactness applies even to sequences of waveforms chosen to approach the supremum at each response-time ratio.
To attain the bounds asymptotically, choose at most two outer duties realizing the relevant outer envelope at $d_{\rm on}$. For each outer duty, choose at most two inner duties whose mixture realizes $Q^+$ or $Q^-$ and has that mean. Use rapid binary microperiods for each inner duty, allocate their fractions within a medium cycle, and repeat the medium cycle within a long outer interval. For a fixed fast time unit, choose microperiods of order $r_\tau^{-1/4}$, medium cycles of order $r_\tau^{1/2}$, and outer intervals of order $r_\tau^2$. Freezing the state over a microperiod incurs a cycle-end error quadratic in its duration. Contractivity bounds accumulated fast voltage error by $O(r_\tau^{-1/4})$. The slow drift is bounded and Lipschitz in voltage, with both bounds proportional to $r_\tau^{-1}$. Over a medium cycle, freezing the slow state gives an integrated drift error of $O(r_\tau^{-1})$. The frozen drift has exactly the selected outer mean duty. The contraction factor per cycle is at most $e^{-c_{\rm sep}r_\tau^{-1/2}}$ for some $c_{\rm sep}>0$. Summing the cycle-end errors thus gives an $O(r_\tau^{-1/2})$ slow voltage error away from outer-interval transients. The integrated fast transient error per inner block is bounded by a constant, and the slow transient error per outer interval is $O(r_\tau)$. Their average contributions vanish. Choose outer lengths equal to their prescribed fractions of a period $r_\tau^2$. Divide each positive outer length into equal medium cycles using the ceiling of its length divided by $r_\tau^{1/2}$. Divide each positive inner interval into equal microperiods by the same rule with target length $r_\tau^{-1/4}$. Zero-length intervals are omitted and endpoint duties use constant excitation. This preserves the duty fractions exactly. The resulting average powers converge to the envelope mixtures with global duty $d_{\rm on}$. This proves the matching lower bounds.
\end{proof}
The outer envelopes account for the slow voltage constraint on the fast receiver's local mean duty. This coupling distinguishes joint optimization from separate receiver optimizations. The difference $Q^+-Q^-$ of the independent envelopes can overestimate the attainable gap in either direction. For a common symmetric affine response with upper and lower voltages $u_H,u_L$, $Q(d)=(u_L+(u_H-u_L)d)^2/R_L$ is convex. In this case \eqref{eq:separatedfast} reduces to $(u_H-u_L)^2d_{\rm on}(1-d_{\rm on})/R_L$, while \eqref{eq:separatedslow} is zero, in agreement with the spectral ordering in Section~\ref{sec:dynamicregion}. More generally, when $Q$ is convex on the entire interval, the former limit is its endpoint chord minus $Q$ and the latter is zero. When $Q$ is concave, the roles reverse.

To illustrate the effect of asymmetry, let the normalized upper and lower voltages be 1 and 0, the common normalized load resistance be 1, and the fast charging and discharging times be 0.4 and 1. With unit mean received RF power, the upper voltage ensures $H_i\le1$ for any period. Then $Q(d)=25d^2/(2+3d)^2$. Its concave majorant follows the chord $25d/24$ up to $d=2/3$ and $Q$ thereafter. Its convex minorant follows $Q$ up to $d=1/6$ and the chord $(16d-1)/15$ thereafter. At half duty the independent upper bound for either gap is $13/240$. The nested envelopes tighten this bound. Their contact coordinates are
\begin{equation}\label{eq:separatedroots}
 d_+=\frac{12-2\sqrt{21}}{15},\qquad d_-=\frac{21+\sqrt{825}}{96}.
\end{equation}
Indeed, differentiating $(Q^+-Q)/(1-d)$ and $(Q-Q^-)/d$ gives their maxima at $d_+$ and $d_-$, respectively. A chord from $d_+$ to 1 supports the first outer envelope at half duty, and a chord from 0 to $d_->1/2$ supports the second at half duty. Substitution gives the exact limits $[Q^+(d_+)-Q(d_+)]/[2(1-d_+)]$ and $[Q(d_-)-Q^-(d_-)]/(2d_-)$, respectively. In units of $10^{-2}$, these are 3.78 and 4.36, compared with the separate-envelope bound of 5.42. The separate-envelope bound is unattainable in either direction in this example.
\begin{figure}[!t]
\centering\includegraphics[width=0.96\columnwidth]{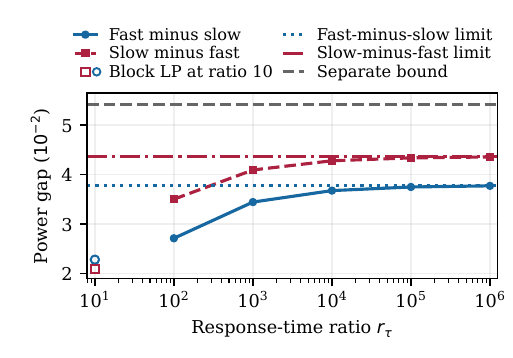}
\caption{Joint gaps for otherwise identical two-rate receivers with asymmetry ratio $\Lambda=\tau_\downarrow/\tau_\uparrow=2.5$ and half duty. The vertical axis is the dimensionless normalized power gap (scaled by $10^{-2}$). Horizontal lines show bounds and the two open markers at ratio 10 show the block-LP benchmarks in the two gap directions.}\label{fig:jointnested}
\end{figure}
Realizing the separated time scales requires a modulation bandwidth sufficient for the fast receiver and consistent with carrier averaging. Figure~\ref{fig:jointnested} evaluates the nested construction through exact compositions of the two-level state and energy maps. At a response-time ratio of 10, a block LP over a finite binary-waveform library yields gaps of $2.28\times10^{-2}$ and $2.09\times10^{-2}$, respectively. These gaps reach 60\% and 48\% of the respective asymptotic limits. Appendix~\ref{app:jointmethod} develops the finite-ratio optimization and its approximation bounds.
\section{Nonlinear Diode Dynamics and Selectivity}\label{sec:nonlineartheory}
\subsection{Carrier-Averaged Nonlinear Diode Model}
To examine how diode nonlinearity affects selectivity, consider a Shockley diode below reverse breakdown, with negligible series resistance, driven by a prescribed RF voltage amplitude $V_{\rm RF,i}(t)$. Let $I_{s,i}$ be the diode saturation current (A), $n_i$ the dimensionless ideality factor, and $V_T$ the thermal voltage (V). Averaging the Shockley current over the RF carrier, assuming that the envelope and output voltage vary slowly on the carrier time scale, gives
\begin{equation}\label{eq:diode}
C_i^{\rm out}\dot v_i=I_{s,i}\left[e^{-v_i/(n_iV_T)}I_0\left(\frac{V_{\rm RF,i}(t)}{n_iV_T}\right)-1\right]-\frac{v_i}{R_{L,i}},
\end{equation}
where $I_0$ denotes the modified Bessel function of the first kind of order zero. Define $y_i=v_i/(n_iV_T)$, $\varrho_i=R_{L,i}I_{s,i}/(n_iV_T)$, $\tau_i^{\mathrm{dio}}=R_{L,i}C_i^{\rm out}$, and $G_i^{\mathrm{dio}}=I_0(V_{\rm RF,i}/(n_iV_T))$. Then
\begin{equation}\label{eq:dode}
\tau_i^{\mathrm{dio}}\dot y_i=\varrho_i(G_i^{\mathrm{dio}}e^{-y_i}-1)-y_i.
\end{equation}
For constant $G_i^{\mathrm{dio}}$, the right-hand side is strictly decreasing in $y_i$. The resulting unique stable equilibrium is
\begin{equation}\label{eq:lambert}
y_i^\star=W_0(\varrho_iG_i^{\mathrm{dio}} e^{\varrho_i})-\varrho_i,
\end{equation}
where $W_0$ is the principal Lambert function. For rapid binary excitation, use $\bar G_i^{\mathrm{dio}}=d_{\rm on} G_{i,H}^{\mathrm{dio}}+(1-d_{\rm on})G_{i,L}^{\mathrm{dio}}$, where $G_{i,H}^{\mathrm{dio}}$ and $G_{i,L}^{\mathrm{dio}}$ are the upper and lower drive levels. Its equilibrium voltage determines the rapid-switching limit. Under slow switching, load power approaches the duty-weighted mean of the static powers. The rapid-switching limit is a theoretical benchmark because carrier averaging requires modulation well below the RF carrier frequency. Memoryless load power is the mean squared normalized equilibrium voltage scaled by $(n_iV_T)^2/R_{L,i}$. In the prescribed-voltage examples, $V_{\rm RF,i}/(n_iV_T)$ scales as $\sqrt{T}$, so the Bessel drive varies nonlinearly and accepted RF power is not prescribed.

\subsection{Small-Signal Selectivity}
The linear voltage model predicts that a faster response preserves more variance. Nonlinear diode dynamics can also shift the mean output voltage, so variance retention alone cannot determine the delivered power. A second-order expansion accounts for both effects and identifies the coefficient governing receiver ordering.

Suppress the receiver index and consider a scalar envelope equation $\tau^{\mathrm{dio}}\dot y=\mathcal A(y,\vartheta_{\rm drv})$, with $\tau^{\mathrm{dio}}>0$, $\vartheta_{\rm drv}=\vartheta_{\rm ref}+\epsilon\mathcal E(t)$, and stable equilibrium $y_0$ at the constant drive $\vartheta_{\rm ref}$. Here $\mathcal E(t)$ is a bounded, real, zero-mean $P$-periodic perturbation with Fourier coefficients $\widehat{\mathcal E}_k$, and $\epsilon$ is its amplitude parameter. Assume $\mathcal A$ is three times continuously differentiable near the equilibrium. Let $\mu=-\mathcal A_y>0$ and assume $\mathcal A_{\vartheta}\ne0$. Subscripts $y$ and $\vartheta$ denote partial derivatives with respect to state and drive, evaluated at $(y_0,\vartheta_{\rm ref})$.
\begin{proposition}\label{prop:generaldiode}
For fixed $P$ and sufficiently small $\epsilon$, the locally stable periodic solution near $y_0$ satisfies
\begin{align}\label{eq:generaldiode}
\avg{y^2}=y_0^2+\epsilon^2\bigg[&\varsigma_{\rm g}\sum_{k\ne0}\frac{\mathcal A_{\vartheta}^2|\widehat{\mathcal E}_k|^2}{\mu^2+k^2\omega_0^2(\tau^{\mathrm{dio}})^2}\nonumber\\
&+\frac{y_0\mathcal A_{\vartheta\vartheta}}{\mu}\avg{\mathcal E^2}\bigg]+O(\epsilon^3),
\end{align}
where the expansion is for $\epsilon\to0$ and
\begin{equation}\label{eq:generalsign}
\varsigma_{\rm g}=1+\frac{y_0}{\mu}\left(\mathcal A_{yy}+\frac{2\mu\mathcal A_{y\vartheta}}{\mathcal A_{\vartheta}}\right).
\end{equation}
For a common perturbation with positive variance and two receivers with distinct time constants, identical static parameters, and equal load-power scaling, the faster receiver delivers more power if $\varsigma_{\rm g}>0$ and the slower receiver delivers more if $\varsigma_{\rm g}<0$, for sufficiently small nonzero $\epsilon$. When $\varsigma_{\rm g}=0$, the second-order term does not distinguish the receivers.
\end{proposition}
\begin{proof}
The unperturbed period map has derivative $e^{-\mu P/\tau^{\mathrm{dio}}}<1$ at $y_0$. Its smooth dependence on the initial state and $\epsilon$ follows from the bounded perturbation and the assumed three continuous drift derivatives. The implicit function theorem gives a locally unique stable periodic solution with the uniform-in-time expansion $y=y_0+\epsilon y^{(1)}+\epsilon^2y^{(2)}+O(\epsilon^3)$. Substitution gives
\begin{align}
\tau^{\mathrm{dio}}\dot y^{(1)}+\mu y^{(1)}&=\mathcal A_{\vartheta}\mathcal E,\\
\tau^{\mathrm{dio}}\dot y^{(2)}+\mu y^{(2)}&=\tfrac12\mathcal A_{yy}(y^{(1)})^2\nonumber\\
&\quad+\mathcal A_{y\vartheta}y^{(1)}\mathcal E+\tfrac12\mathcal A_{\vartheta\vartheta}\mathcal E^2.
\end{align}
Period averaging the first equation yields $\avg{y^{(1)}}=0$. Multiplying it by $y^{(1)}$ and averaging gives $\mathcal A_{\vartheta}\avg{y^{(1)}\mathcal E}=\mu\avg{(y^{(1)})^2}$. Averaging the second equation and expanding $\avg{y^2}$ yields the two terms in \eqref{eq:generaldiode}, with the frequency-dependent term equal to $\varsigma_{\rm g}\avg{(y^{(1)})^2}$. Parseval's identity applied to the first equation gives the spectral sum. For identical static parameters and equal load-power scaling, the curvature term is independent of the time constant, while each nonzero harmonic retention decreases strictly with it. This gives the ordering for either nonzero sign.
\end{proof}
The expansion identifies $\tau_{\rm eff}=\tau^{\mathrm{dio}}/\mu$ as the effective time constant. Although the drive-curvature term shifts both powers equally for otherwise identical receivers, the antenna-side resistance can change the sign of the frequency-dependent coefficient in \eqref{eq:generalsign}.

\subsection{Selectivity Reversal Under Prescribed Terminal Voltage}
To determine whether the receiver ordering can reverse, we specialize the expansion to prescribed terminal voltage and identify the critical operating voltage.

For the diode model in \eqref{eq:dode}, use the Bessel drive $\vartheta_{\rm drv}=G^{\mathrm{dio}}(t)$ and its mean $\vartheta_{\rm ref}=\overline G^{\mathrm{dio}}$. Then $y_0=y^\star(\overline G^{\mathrm{dio}})$, $\mu=1+\varrho+y_0$, and $\beta=(y_0+\varrho)/\overline G^{\mathrm{dio}}$.
\begin{proposition}\label{prop:diodesign}
For sufficiently small $\epsilon$ and fixed $P$, the periodic normalized diode load power is
\begin{equation}\label{eq:diodespec}
\avg{y^2}=y_0^2+\epsilon^2\sum_{k\ne0}\frac{\beta^2\varsigma_{\rm g}|\widehat{\mathcal E}_k|^2}{\mu^2+k^2\omega_0^2(\tau^{\mathrm{dio}})^2}+O(\epsilon^3).
\end{equation}
For prescribed terminal voltage, $\varsigma_{\rm g}=[(1+\varrho)(1-y_0)-y_0^2]/\mu$. For positive $\varrho$, the coefficient $\varsigma_{\rm g}$ changes sign at
\begin{equation}\label{eq:diodecritical}
y_{\rm c}=\frac{\sqrt{(1+\varrho)^2+4(1+\varrho)}-(1+\varrho)}{2}.
\end{equation}
\end{proposition}
\begin{proof}
For $\mathcal A=\varrho(G^{\mathrm{dio}}e^{-y}-1)-y$, the derivatives are $\mathcal A_{\vartheta}=\beta$, $\mathcal A_{yy}=y_0+\varrho$, $\mathcal A_{y\vartheta}=-\beta$, and $\mathcal A_{\vartheta\vartheta}=0$. Substitution in \eqref{eq:generalsign} gives $\varsigma_{\rm g}=1+y_0[(y_0+\varrho)-2\mu]/\mu$, which simplifies to the stated expression. The state derivative is strictly negative, so the periodic solution is unique for bounded physical drive. Equation \eqref{eq:generaldiode} then gives \eqref{eq:diodespec}, and solving $\varsigma_{\rm g}=0$ for the positive root yields \eqref{eq:diodecritical}.
\end{proof}
With identical static parameters and small modulation, faster receivers are favored below $y_{\rm c}$ and slower ones above it. For $\varrho=1$, $y_{\rm c}\approx0.73$, or 19--23 mV at 300 K for ideality factors of 1--1.2. Equation~\eqref{eq:fstar} applies with the effective time constants. A smooth drive reparametrization with nonzero derivative preserves $\mathcal A_{y\vartheta}/\mathcal A_\vartheta=-1$ and hence the reversal threshold. For $\mu_i\in[\mu_{\min},\mu_{\max}]$, local response-time ordering is robust if $\tau_{\rm slow}^{\mathrm{dio}}/\tau_{\rm fast}^{\mathrm{dio}}>\mu_{\max}/\mu_{\min}$. For $\varrho=1$, constant prescribed terminal amplitudes 1--6 give a slope-factor ratio of 2.29 (3.19 for 1--$6\sqrt2$). Appendices~\ref{app:diode} and~\ref{app:pathloss} examine the effect of unequal drive on load-power and wake-up ordering.

Take the common drive coordinate as $T=1+\epsilon\mathcal E(t)$ in Proposition~\ref{prop:generaldiode}, incorporating the RF-to-drive map into $\mathcal A_i$. With $\avg{\mathcal E^2}=1$, define ${ \mathcal C_{i,\rm curv}}=y_{0,i}\mathcal A_{\vartheta\vartheta,i}/\mu_i$ and $\mathcal C_{i,\rm spec}=\varsigma_{{\rm g},i}\mathcal A_{\vartheta,i}^2/\mu_i^2$. The normalized delivered powers satisfy
\begin{equation}\label{eq:nonlinearLP}
\avg{y_i^2}=y_{0,i}^2+\epsilon^2\left[{ \mathcal C_{i,\rm curv}}+\mathcal C_{i,\rm spec}\sum_{k\in\mathcal K}\nu_k\kappa_i(k/P)\right]+O(\epsilon^3),
\end{equation}
where $\kappa_i$ uses $\tau_i^{\mathrm{dio}}/\mu_i$. Multiplication by $(n_iV_T)^2/R_{L,i}$ gives physical load power. The LP in Section~\ref{sec:deliverylp} therefore optimizes the second-order region for positive or negative $\mathcal C_{i,\rm spec}$, with realizability of the second-order region under the variance condition of Proposition~\ref{prop:smallvar}. Exact nonlinear power constraints require verification or a margin for the remainder.
\subsection{Local-Duty Power and Its Curvature}
The local spectral analysis identifies the voltage at which the receiver ordering reverses. To connect this threshold to the global binary-excitation results in Section~\ref{sec:jointglobal}, we examine the curvature of the equilibrium power as a function of local duty.
For prescribed terminal voltage, denote the two values of the Bessel drive by $G_{\rm H}^{\mathrm{dio}}$ and $G_{\rm L}^{\mathrm{dio}}$. The normalized local-duty power curve is given by
\begin{equation}\label{eq:diodelocalcurve}
Y_{\rm loc}(d)=W_0\!\left(\varrho e^{\varrho}[G_{\rm L}^{\mathrm{dio}}+d(G_{\rm H}^{\mathrm{dio}}-G_{\rm L}^{\mathrm{dio}})]\right)-\varrho.
\end{equation}
Define $\mathcal Q_{\mathrm{dio}}(d)=Y_{\rm loc}(d)^2$. Let $\mathcal G_{\rm eq}(y)=(1+y/\varrho)e^y$. Differentiation of its inverse gives
\begin{equation}\label{eq:diodeenvelope_curvature}
\mathcal Q_{\mathrm{dio}}''(d)=2[Y_{\rm loc}'(d)]^2\frac{(1+\varrho)(1-Y_{\rm loc})-Y_{\rm loc}^2}{1+\varrho+Y_{\rm loc}}.
\end{equation}
The factor multiplying $2[Y_{\rm loc}^\prime(d)]^2$ is the prescribed-voltage selectivity coefficient evaluated at $Y_{\rm loc}(d)$, so both signs change at the threshold in \eqref{eq:diodecritical}. Below this voltage throughout the excitation interval, the individual supremum is the slow limit and the infimum is the rapid limit. Above it, the roles reverse. When the voltage interval crosses the threshold, the envelopes may include endpoint chords with tangencies satisfying $d\mathcal Q_{\mathrm{dio}}^\prime(d)=\mathcal Q_{\mathrm{dio}}(d)-\mathcal Q_{\mathrm{dio}}(0)$ and $(1-d)\mathcal Q_{\mathrm{dio}}^\prime(d)=\mathcal Q_{\mathrm{dio}}(1)-\mathcal Q_{\mathrm{dio}}(d)$, respectively. For antenna-side excitation, the envelope characterization also applies, with $Y_{\rm loc}$ determined by the corresponding scalar equilibrium equation. Appendix~\ref{app:globaldiode} gives exact nonlinear pulse powers and arbitrary-profile extrema for prescribed terminal voltage.
\subsection{Accepted RF Power and Antenna-Side Resistance}\label{sec:diodephysical}
The prescribed-voltage analysis holds the RF terminal amplitude fixed. In a physical rectenna, however, the input impedance varies with the diode operating point and affects the power drawn from the source. To distinguish load-power selectivity from conversion efficiency, we characterize the accepted and available RF powers.
The mean accepted RF power $P_{{\rm acc},i}$ follows by averaging the product of terminal voltage and diode current over the carrier and modulation period. With $a_i^{\mathrm{dio}}=V_{\rm RF,i}/(n_iV_T)$, let $I_1$ denote the modified Bessel function of the first kind of order one. The mean accepted RF power and RF-to-direct-current (DC) conversion efficiency are
\begin{equation}\label{eq:accepted}
P_{{\rm acc},i}=n_iV_TI_{s,i}\avg{a_i^{\mathrm{dio}}e^{-y_i}I_1(a_i^{\mathrm{dio}})},\quad
\eta_{{\rm dc},i}=\frac{H_i}{P_{{\rm acc},i}}.
\end{equation}
Indeed, the carrier average of $\cos\phi_{\rm RF}\,e^{z_{\rm RF}\cos\phi_{\rm RF}}$ is $I_1(z_{\rm RF})$, where $\phi_{\rm RF}$ is carrier phase and $z_{\rm RF}$ is a normalized voltage argument. In periodic steady state, the mean rectifier input power equals the sum of load power and carrier-averaged diode dissipation. The capacitor has zero net energy change, and the Shockley current and junction voltage have the same sign. Hence $H_i\le P_{{\rm acc},i}$.

In Fig.~\ref{fig:systemmodel}(b), the incident field induces the open-circuit voltage of the Th\'evenin equivalent. The antenna-side resistance $R_{{\rm src},i}>0$ differs from the transmitter output and load resistances. To close the Th\'evenin relation, we assume a direct-current return path with negligible voltage drop, sinusoidal terminal voltage, and harmonic rejection, retaining only the fundamental component of the diode current in the Th\'evenin voltage relation. Let $a_i^{\rm oc}$ be the open-circuit peak voltage normalized by $n_iV_T$ and let $r_{{\rm src},i}=R_{{\rm src},i}/R_{L,i}$ be the normalized antenna-side resistance. Then
\begin{equation}\label{eq:source}
a_i^{\rm oc}=a_i^{\mathrm{dio}}+2r_{{\rm src},i}\varrho_i e^{-y_i}I_1(a_i^{\mathrm{dio}}).
\end{equation}
Let $r_{{\rm in},i}=R_{{\rm in},i}/R_{L,i}$ denote the normalized diode input resistance at the fundamental frequency. For positive terminal amplitude, \eqref{eq:source} gives $r_{{\rm in},i}=a_i^{\mathrm{dio}}/[2\varrho_i e^{-y_i}I_1(a_i^{\mathrm{dio}})]$ and $a_i^{\rm oc}=a_i^{\mathrm{dio}}(1+r_{{\rm src},i}/r_{{\rm in},i})$. At a static match, $r_{{\rm src},i}=r_{{\rm in},i}$, so $a_i^{\mathrm{dio}}=a_i^{\rm oc}/2$.
At fixed output voltage, the right-hand side of \eqref{eq:source} increases strictly with terminal amplitude. Substitution of its unique nonnegative solution into \eqref{eq:dode} gives a drift strictly decreasing in $y_i$. Indeed, implicit differentiation gives $0\le\partial a_i^{\mathrm{dio}}/\partial y_i<I_1(a_i^{\mathrm{dio}})/I_1'(a_i^{\mathrm{dio}})$ for positive drive, where primes denote differentiation with respect to the Bessel function argument. The inequality $I_0 I_1'>I_1^2$ follows from strict log-convexity of $I_0$. The state derivative is also negative at zero drive. The mean available RF power, which is the maximum power delivered to a matched load, is $P_{{\rm av},i}=(n_iV_T)^2\avg{(a_i^{\rm oc})^2}/(8R_{{\rm src},i})$. For equal static circuit parameters and common $a_i^{\rm oc}=a_{\rm src}\sqrt T$, the available power is identical for the two receivers. Here $a_{\rm src}$ is the normalized open-circuit amplitude scale, and the on-level amplitude for $T=2$ is $\sqrt{2}a_{\rm src}$. The Th\'evenin relation and $4a_i^{\mathrm{dio}}(a_i^{\rm oc}-a_i^{\mathrm{dio}})\le (a_i^{\rm oc})^2$ ensure $P_{{\rm acc},i}\le P_{{\rm av},i}$. Since diode input resistance varies with amplitude and output voltage, a static resistance match generally does not persist throughout modulation. The fundamental-frequency model omits diode series resistance and harmonic loading. A reactive matching network with bandwidth comparable to the modulation bandwidth introduces dynamics beyond this scalar model.

For this model with antenna-side resistance, take $\vartheta_{\rm drv}=a_i^{\rm oc}$ in Proposition~\ref{prop:generaldiode}. Implicit differentiation of \eqref{eq:source} supplies the state and drive derivatives of \eqref{eq:dode}. In particular, the curvature term is common to receivers with equal static circuit parameters, and the sign of $\varsigma_{\rm g}$ determines their local delivered-power ordering. We next establish a uniform lower bound at every positive static resistance match.

\begin{figure*}[!t]\centering\includegraphics[width=\textwidth]{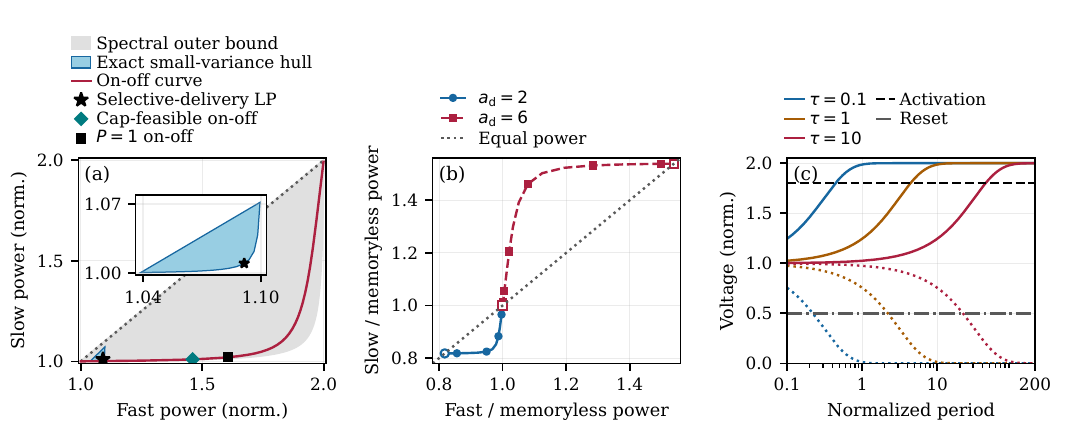}\caption{Joint delivered-power regions and selective wake-up. (a) Spectral outer bound, equality diagonal (dotted), exact small-variance hull, on-off curve, selective-delivery LP, and cap-feasible and $P=1$ on-off benchmarks. (b) Prescribed-voltage diode power pairs normalized by the memoryless power. Open endpoints denote the memoryless and rapid-switching limits, and filled markers denote periodic-state calculations. (c) Exact peak (solid) and trough (dotted) voltages for three time constants, with common activation and reset thresholds. Panel (a) uses the affine power scale, panel (b) uses the memoryless power as reference, and panel (c) uses normalized voltage and period as defined in Section~\ref{sec:numerical}.}\label{fig:reversal}\end{figure*}
\subsection{Selectivity Under Static Resistance Matching}
Prescribed terminal voltage does not account for the interaction between rectifier input impedance and the source. To determine whether the reversal persists when the circuit is matched, we evaluate the small-signal coefficient at static resistance matching.

\begin{proposition}\label{prop:matchpositive}
In the carrier-averaged diode model \eqref{eq:dode} and \eqref{eq:source}, suppose $\varrho>0$ and the antenna-side resistance equals the equilibrium diode input resistance at a positive constant open-circuit amplitude within the no-breakdown regime. Then
\begin{equation}\label{eq:matchlower}
\varsigma_{\rm g}>\frac{14}{25}=0.56.
\end{equation}
For receivers differing only in capacitance, Proposition~\ref{prop:generaldiode} then gives strictly greater load power at the faster receiver for sufficiently small nonconstant modulation about the matched operating point. Throughout modulation, the sum of output and peak terminal RF voltages must stay below the reverse-breakdown voltage.
\end{proposition}
\begin{proof}
Suppress the receiver index and let $a_{\rm m}>0$ denote the equilibrium terminal amplitude at the static match. Define $\lambda_{\rm m}=\varrho e^{-y_0}$ and $\mathcal B_{\rm m}=I_1(a_{\rm m})/I_0(a_{\rm m})$. The Th\'evenin relation gives $2r_{\rm src}\lambda_{\rm m}I_1(a_{\rm m})=a_{\rm m}$. The integral representations of $I_0$ and $I_1$ give $0<\mathcal B_{\rm m}<1$. The derivative identities $I_0'=I_1$ and $I_1'=I_0-I_1/a_{\rm m}$ yield
\begin{equation}\label{eq:matchriccati}
\mathcal B_{\rm m}'=1-\mathcal B_{\rm m}^2-\mathcal B_{\rm m}/a_{\rm m},
\end{equation}
where the prime denotes differentiation with respect to $a_{\rm m}$. Implicit differentiation of \eqref{eq:source}, with $r_{\rm src}$ held fixed during modulation, gives the derivatives at the matched equilibrium as follows.
\begin{align}
\mu&=1+\lambda_{\rm m}I_0(a_{\rm m})(1-\mathcal B_{\rm m}^2),\\
\frac{\mathcal A_{y\vartheta}}{\mathcal A_{\vartheta}}&=\mathcal B_{\rm m}'-2\mathcal B_{\rm m}^2/a_{\rm m}^2,\\
\frac{\mathcal A_{yy}}{\lambda_{\rm m}I_0(a_{\rm m})}&=\mathcal B_{\rm m}'(1+\mathcal B_{\rm m}^2+\mathcal B_{\rm m}/a_{\rm m})\nonumber\\
&\quad+(1-2\mathcal B_{\rm m}^2)\mathcal B_{\rm m}^2/a_{\rm m}^2.
\end{align}
Since $\varrho+y_0=\lambda_{\rm m}I_0(a_{\rm m})$, define the functions
\begin{align}
\mathcal W_{\rm m}&=1-\mathcal B_{\rm m}/a_{\rm m}-\mathcal B_{\rm m}^2-2\mathcal B_{\rm m}^2/a_{\rm m}^2,\\
\mathcal V_{\rm m}&=1-\mathcal B_{\rm m}^4-2\mathcal B_{\rm m}^3/a_{\rm m}-2\mathcal B_{\rm m}^4/a_{\rm m}^2.
\end{align}
Substituting the derivatives into \eqref{eq:generalsign} gives the exact matched coefficient
\begin{equation}\label{eq:matchclosed}
\varsigma_{\rm g}=1+2y_0\mathcal W_{\rm m}+\frac{y_0(\varrho+y_0)\mathcal V_{\rm m}}{1+(\varrho+y_0)(1-\mathcal B_{\rm m}^2)}.
\end{equation}
Define the comparison function $\mathcal C_{\rm cmp}(a_{\rm m})=2a_{\rm m}/(1+\sqrt{4a_{\rm m}^2+3})$. For small positive $a_{\rm m}$, $\mathcal B_{\rm m}<a_{\rm m}/2<\mathcal C_{\rm cmp}$, where the first inequality follows from $I_0-I_2=2I_1/a_{\rm m}$ and positivity of the modified Bessel function $I_2$ of order two. Direct substitution and differentiation show that $\mathcal C_{\rm cmp}$ satisfies $1-\mathcal C_{\rm cmp}^2-\mathcal C_{\rm cmp}/a_{\rm m}=\mathcal C_{\rm cmp}^2/(2a_{\rm m}^2)$ and $\mathcal C_{\rm cmp}'>\mathcal C_{\rm cmp}^2/(2a_{\rm m}^2)$. Thus \eqref{eq:matchriccati} precludes a first crossing of $\mathcal B_{\rm m}$ above $\mathcal C_{\rm cmp}$. Since the right-hand side of \eqref{eq:matchriccati} decreases with $\mathcal B_{\rm m}>0$, this comparison also gives $\mathcal B_{\rm m}'>\mathcal B_{\rm m}^2/(2a_{\rm m}^2)$. Consequently,
\begin{align}
\mathcal W_{\rm m}&>-3\mathcal B_{\rm m}^2/(2a_{\rm m}^2),\\
\mathcal V_{\rm m}&>\frac{\mathcal B_{\rm m}^2}{2a_{\rm m}^2}\big[3(1-\mathcal B_{\rm m}^2)+\mathcal B_{\rm m}/a_{\rm m}\big]>0.
\end{align}
It follows from \eqref{eq:matchclosed} that
\begin{equation}\label{eq:matchintermediate}
\varsigma_{\rm g}>1-\frac{3y_0\mathcal C_{\rm cmp}^2}{a_{\rm m}^2}.
\end{equation}
The equilibrium relation $e^{y_0}(1+y_0/\varrho)=I_0(a_{\rm m})$ gives $0<y_0<\ln I_0(a_{\rm m})$. Integrating $(\ln I_0)'=\mathcal B_{\rm m}$ gives $y_0<a_{\rm m}^2/4$. For $0<a_{\rm m}\le2$, monotonicity of $\mathcal C_{\rm cmp}$ and $\mathcal C_{\rm cmp}(2)<3/4$ yield $3y_0\mathcal C_{\rm cmp}^2/a_{\rm m}^2<27/64<11/25$.

For $a_{\rm m}\ge2$, use $\mathcal B_{\rm m}<\mathcal C_{\rm cmp}<2a_{\rm m}/(1+2a_{\rm m})$ and integrate from two, using $\ln I_0(2)<1$ from the preceding bound. This gives
\begin{align}
y_0&<a_{\rm m}-1-\tfrac12\ln\frac{1+2a_{\rm m}}{5}\nonumber\\
&\le \frac{a_{\rm m}^2+a_{\rm m}-1}{a_{\rm m}+3},
\end{align}
where the last inequality uses the logarithmic bound $\ln z_{\rm m}\ge2(z_{\rm m}-1)/(z_{\rm m}+1)$ at $z_{\rm m}=(1+2a_{\rm m})/5\ge1$. Also, $\sqrt{4a_{\rm m}^2+3}>2a_{\rm m}+3/(4a_{\rm m}+1)$ in this range. Therefore,
\begin{equation}
\frac{3y_0\mathcal C_{\rm cmp}^2}{a_{\rm m}^2}<\frac{12(a_{\rm m}^2+a_{\rm m}-1)}{(a_{\rm m}+3)\left(4a_{\rm m}^2+4+4a_{\rm m}+\frac{6}{4a_{\rm m}+1}\right)}<\frac{11}{25}.
\end{equation}
For the second inequality, cross-multiply the positive denominators and write $h_{\rm m}=a_{\rm m}-2\ge0$. The resulting polynomial is
\begin{equation*}
176h_{\rm m}^4+956h_{\rm m}^3+892h_{\rm m}^2-602h_{\rm m}+690>0.
\end{equation*}
The quadratic polynomial $892h_{\rm m}^2-602h_{\rm m}+690$ is strictly positive because its leading coefficient is positive and its discriminant is negative. The cubic and quartic terms are nonnegative for $h_{\rm m}\ge0$. Combining the two amplitude ranges gives $3y_0\mathcal C_{\rm cmp}^2/a_{\rm m}^2<11/25$. Substitution into \eqref{eq:matchintermediate} proves \eqref{eq:matchlower}.
\end{proof}
A numerical search of \eqref{eq:matchclosed} over $a_{\rm m}\in[0.01,100]$ and $\varrho\in[0.001,1000]$ yields an observed minimum of 0.92. Equation~\eqref{eq:matchlower} provides a rigorous bound over all positive parameters.

At finite modulation amplitudes, higher-order terms may change the power ordering.

Under prescribed terminal voltage or low antenna-side resistance, a slower receiver can deliver more average power. However, Proposition~\ref{prop:matchpositive} guarantees faster-receiver preference for small modulation at a static match. For receivers differing only in capacitance, Proposition~\ref{prop:wakeorder} applies locally. Exact nesting holds for periodic two-level diode excitation with one dwell per level. Between the trough and peak, the scaled high- and low-drive state derivatives have opposite signs and decrease with voltage. Their reciprocal-magnitude integrals equal the dwell times divided by $\tau^{\mathrm{dio}}$. The high-to-low dwell ratio is a weighted average of the strictly increasing ratio of reciprocal derivative magnitudes. Reducing $\tau^{\mathrm{dio}}$ increases both integrals at a fixed ratio. An inward shift of either endpoint would require the other to move in the same direction, changing the ratio. The trough decreases and the peak increases.
\begin{figure*}[!t]\centering\includegraphics[width=\textwidth]{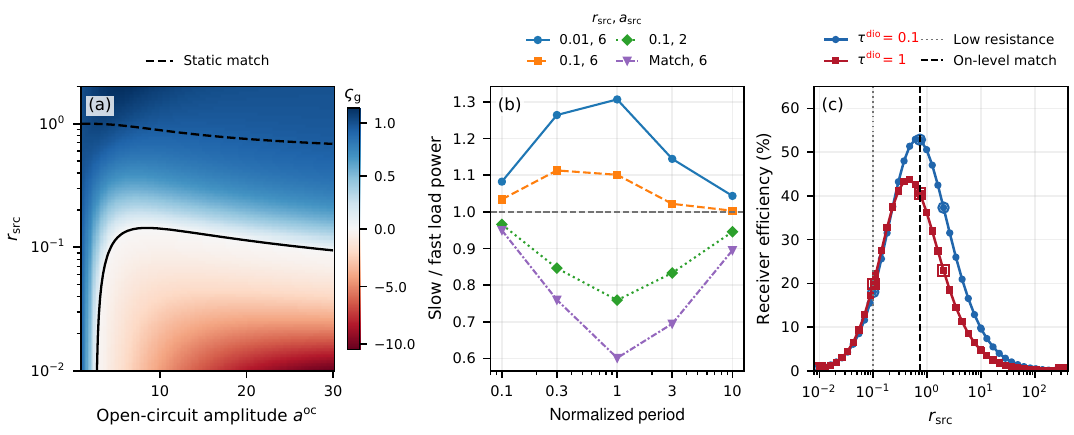}\caption{Effects of antenna-side resistance on selectivity for $\varrho_i=1$. (a) Dimensionless selectivity coefficient, zero contour, and static resistance match. Positive (negative) coefficients favor faster (slower) rectifiers under small modulation. The colorbar is nonuniform. The resistance $r_{\rm src}$ and open-circuit amplitude $a^{\rm oc}$ are dimensionless; periods and time constants use the reference time in Section~\ref{sec:numerical}. (b) Slow-to-fast load-power ratio for half-duty excitation. Markers denote periodic-state solutions. (c) Receiver efficiency versus antenna-side resistance at equal mean available RF power of 45 and $P=1$.}\label{fig:sourcecomparison}\end{figure*}
\subsection{Two-Limit Calibration of Rectifier Dynamics}\label{sec:calibration}
The reduced model provides analytical expressions for waveform design, but its time constants must represent the operating regime of the physical rectifier. Matching the rapid limit and the leading slow-switching correction determines these constants for the selected binary excitation.

For binary excitation, let $y_{\rm r}$ be the rapid-limit voltage strictly between the static levels $y_{\rm L}^\star<y_{\rm H}^\star$. Motivated by moment matching~\cite{astolfi}, we calibrate the two-rate model to this voltage and the leading long-period power correction in \eqref{eq:asymcompact}, giving
\begin{align}
\Lambda_{\rm cal}&=\frac{(1-d_{\rm on})(y_{\rm r}-y_{\rm L}^\star)}{d_{\rm on}(y_{\rm H}^\star-y_{\rm r})},\\
\tau_{\uparrow,\rm cal}&=\frac{2\tau^{\mathrm{dio}}\mathcal J_{\rm tr}}{(y_{\rm H}^\star-y_{\rm L}^\star){ \mathcal K_{\rm cal}}},
\end{align}
where $\tau_{\downarrow,\rm cal}=\Lambda_{\rm cal}\tau_{\uparrow,\rm cal}$, ${ \mathcal K_{\rm cal}}=\Lambda_{\rm cal}(y_{\rm H}^\star+3y_{\rm L}^\star)-(3y_{\rm H}^\star+y_{\rm L}^\star)$, and $\mathcal J_{\rm tr}$ is the sum of the rising and falling transient integrals $\int_{y_{\rm prev}^\star}^{y_{\rm next}^\star}[y^2-(y_{\rm next}^\star)^2]/\mathcal A(y,\vartheta_{\rm next})\,dy$ for the two successive levels $\vartheta_{\rm next}$. Separation of variables gives the nonlinear long-period correction $\tau^{\mathrm{dio}}\mathcal J_{\rm tr}/P$. Equating the two long-period corrections determines the absolute time scale. The resulting calibration depends on the prescribed levels and duty cycle. A positive finite time scale requires ${ \mathcal K_{\rm cal}}\ne0$ and $\mathcal J_{\rm tr}/{ \mathcal K_{\rm cal}}>0$, and cancellation in ${ \mathcal K_{\rm cal}}$ can make the calibration ill-conditioned. If both vanish, the time scale is undetermined. Local-slope calibration provides an alternative when this matching is infeasible or ill-conditioned, using the symmetric time constant at a smooth equilibrium to avoid a first-order mean shift under zero-mean modulation.
\section{Numerical Results and Discussion}\label{sec:numerical}
Unless explicitly stated in physical units, all numerical examples, tables and figures use dimensionless normalized quantities. Let $t_0>0$ (s) be the reference time: numerical times, periods and time constants represent their physical values divided by $t_0$, and numerical frequencies represent physical frequencies multiplied by $t_0$. The physical frequency unit is $1/t_0$ (Hz). For affine examples, voltage, resistance and power are expressed relative to consistent reference scales $V_0$ (V), $R_0$ ($\Omega$) and $V_0^2/R_0$ (W), with unit normalized load resistance and mean RF power unless stated otherwise. Diode voltages and RF amplitudes are divided by $n_iV_T$ (V), resistances by $R_{L,i}$ ($\Omega$), and powers by $(n_iV_T)^2/R_{L,i}$ (W). Ratios, duty fractions, normalized input levels and spectral weights are dimensionless. Efficiencies are fractions unless expressed in percent; power ratios in dB use $10\log_{10}$ and voltage ratios in dB use $20\log_{10}$. The normalization also applies to numerical examples in the appendices.
For symmetric examples with $u_i=T$ and unit load resistance, the voltage unit is $\sqrt{x_iR_{L,i}/M}$. The plotted load powers are therefore in units of $x_i/M$, and voltage thresholds use the same voltage scale. Static passivity holds, as does periodic mean-power consistency.
\subsection{Modulation Rate and Tone Count}
With a 10 $\mu$s time unit, normalized time constants 0.1 and 1 correspond to 1 and 10 $\mu$s, giving $f^\star\approx50$ kHz (100 kchips/s for two equal chips per period). Figure~\ref{fig:spectraldesign}(a) shows the contrast peak of 0.82 at $f^\star\approx0.50$ ($f/f^\star=1$) for time constants 0.1 and 1, as predicted by \eqref{eq:contrast} and \eqref{eq:fstar}. In Fig.~\ref{fig:spectraldesign}(b), increasing $N$ sharpens the Fej\'er transitions at $M=2$ while preserving mean and peak feasibility, at the cost of greater frequency span.

\subsection{Joint Load-Power Regions and Selective Wake-Up}
Figure~\ref{fig:reversal}(a) shows the joint region for $u_i=T$, $M=2$, and time constants 0.1 and 1. Optimizing the modulation frequency yields a maximum two-tone gap of 0.41. A half-duty single pulse increases the gap to 0.73 at $P\approx2.31$, although this remains below the full-variance spectral bound of 0.82.

With $\sigma_T^2=0.1$, $P=10$, and admitted frequencies from 0.1 to 2 in steps of 0.1, the selective-delivery LP assigns all weight to harmonics 4 and 5 and yields fast and slow powers of 1.09 and 1.01 under a slow-receiver cap of 1.01. Without variance and harmonic restrictions, on-off excitation at $P\approx0.70$ meets the cap and delivers 1.46 at the fast receiver, whereas at $P=1$, the slow-receiver power of 1.02 exceeds the cap and the fast-receiver power is 1.61. The small-variance LP is exactly realizable because $0.1<1/6$ satisfies \eqref{eq:smallvar}.

Figure~\ref{fig:reversal}(c) shows peak-voltage activation under half-duty excitation with $u_i=T$, $M=2$, and time constants 0.1, 1, and 10. The periodic peak reaches the activation threshold of 1.8 when $P\ge2\tau_i\ln9\approx4.39\tau_i$, so periods of 2, 20, and 200 exceed the threshold for one, two, and three classes, respectively. To select the intermediate class from zero initial voltage, we introduce a reset threshold of 0.5 and apply $T=2$ for 10 time units, followed by a zero-drive dwell of 0.5 and a constant drive of 1. An initial idle dwell of 9.5 preserves unit mean power over preparation (Appendix~\ref{sec:sequentialwake}).

\subsection{Nonlinear Spectral Design and Joint Limits}
To assess the second-order approximation, we use a unit period, $G^{\mathrm{dio}}=G_{\rm ref}[1+0.05\cos(2\pi t)]$, $\varrho=1$, $G_{\rm ref}\in\{2,5,50\}$, and $\tau^{\mathrm{dio}}\in\{0.1,1\}$. The second-order power correction has a relative error below 0.2\%.

For fairness with opposite spectral signs, consider two prescribed-voltage diodes with $\varrho=1$, $G_i^{\mathrm{dio}}=I_0(a_{{\rm d},i}\sqrt T)$, amplitude scales 1 and 4, and unit effective time constants. With $P=20$, $M=2$, $\sigma_T^2=0.01$, harmonics 1 and 10, and priorities proportional to constant-drive powers, the second-order LP assigns 72.44\% of variance to harmonic 1. By combining frequencies that favor different receivers, the LP increases the minimum relative power gain to 0.65\%, compared with 0.51\% and 0.19\% for the individual harmonics. Moreover, \eqref{eq:smallvar} ensures peak feasibility of \eqref{eq:smallprofile}.

For the prescribed-voltage diode with $\varrho=1$, $G^{\mathrm{dio}}=I_0(\sqrt T)$, and normalized diode time constants 0.1 and 1, consider $P=5$ and admitted harmonics 1 and 5. At variance $\epsilon^2$, impose a second-order slow-receiver power cap halfway between the two single-harmonic powers. Maximizing the fast-receiver power in \eqref{eq:nonlinearLP} gives equal spectral weights. The resulting profile is $T=1+\epsilon[\cos(2\pi t/5)+\cos(2\pi t)]$, feasible for $M=2$ at the tested amplitudes. For $\epsilon=0.15$ and 0.3, the second-order gaps in units of $10^{-4}$ are 1.38 and 5.52, whereas direct periodic integration gives 1.38 and 5.53. The cap margins relative to the modulation-induced increase are $6.6\times10^{-3}\%$ and $2.6\times10^{-2}\%$, respectively.

Beyond the small-modulation regime, Theorem~\ref{thm:separated} characterizes the asymptotic power separation for prescribed-voltage diodes differing only in capacitance. For half-duty excitation with levels $T=0.5,1.5$ and $\varrho=1$, the amplitude scales 1 and 6 place the receivers in regimes with convex and concave local-duty curves, respectively. The nonzero exact asymptotic normalized gaps are $2.86\times10^{-3}$ in the fast-favoring case and 2.34 in the slow-favoring case. Because each voltage interval lies entirely on one side of $y_{\rm c}$, a single binary pulse per period approaches the corresponding nonzero limit as its period becomes large relative to the fast time constant and small relative to the slow one.
The global extrema also distinguish waveform designs that optimize a single receiver from those that optimize a common power gap. Appendix~\ref{app:globaltwo} gives an asymmetric example in which the exact individual limits of 0.16 and 0.26 lie outside the range of the two single-pulse limiting powers. Appendix~\ref{app:globaljoint} evaluates two cases in which the individual bounds are jointly attainable: the affine arbitrary-profile gap of 0.53 and the prescribed-voltage binary diode gap of 11.18. The latter example has unequal static responses and therefore does not measure selectivity due to response-time differences alone. The finite-ratio benchmarks in Section~\ref{sec:jointglobal} illustrate the complementary block optimization of Appendix~\ref{app:jointmethod}.
\subsection{Resistance Matching and Conversion Efficiency}
Figure~\ref{fig:reversal}(b) illustrates reversal under prescribed voltage. For half-duty excitation, $V_{\rm RF,i}/(n_iV_T)=a_{\mathrm{dio}}\sqrt T$, $\varrho_i=1$, $P=1$, and $\tau_i^{\mathrm{dio}}=0.1,1$, the fast and slow load powers are 0.34 and 0.29 at $a_{\mathrm{dio}}=2$, and 11.99 and 16.02 at $a_{\mathrm{dio}}=6$. At the higher drive, the slow receiver accepts more RF power (39.22 versus 26.55), despite its lower RF-to-DC efficiency (41\% versus 45\%).

The antenna-side resistance helps explain when such a reversal can occur. Figure~\ref{fig:sourcecomparison}(a) illustrates its effect on the coefficient in \eqref{eq:generalsign} for $\varrho_i=1$. At a constant open-circuit amplitude of 6, $\varsigma_{\rm g}=-0.26$ for $r_{\rm src}=0.1$ but approaches 1 at the static match. The finite-amplitude results in Fig.~\ref{fig:sourcecomparison}(b) show how this dependence affects the power ordering under half-duty excitation for time constants 0.1 and 1. At $r_{\rm src}=0.1$ and $P=1$, the slow-to-fast power ratio rises from 0.76 at $a_{\rm src}=2$ to 1.10 at $a_{\rm src}=6$. At the on-level match ($a_{\rm src}=6$, $r_{\rm src}=0.91$), however, the fast receiver delivers more power at all tested periods.

Define receiver efficiency $\eta_{{\rm rx},i}=H_i/P_{{\rm av},i}$. For half duty, $\varrho_i=1$, and mean available power 45, the low-resistance case uses $r_{{\rm src},i}=0.1$, $a_{\rm src}=6$. For the same available power, the on-level static match from \eqref{eq:source} gives $r_{{\rm src},i}=0.73$, $a_{\rm src}=16.2$. At $P=1$, the matched fast receiver delivers 30\% more power, with efficiencies of 53\% for the fast receiver and 41\% for the slow receiver.

At the static match and at low antenna-side resistance, $\Lambda_{\rm cal}$ is 1.42 and 3.10, respectively, and the calibrated fast-minus-slow gaps are 5.47 and $-0.96$, versus nonlinear gaps of 5.54 and $-0.82$. Local-slope reduced models can overestimate finite-amplitude gaps and miss reversal (Appendix~\ref{app:diode}). The low-resistance reversal occurs at lower receiver efficiencies of 18\% and 20\% [Fig.~\ref{fig:sourcecomparison}(c)].

\subsection{Selective Wake-Up Under Unequal Received Powers}
Differences in path loss may offset the faster receiver's power advantage. At $P=1$, an extra 0.94~dB loss at the faster receiver erases its matched advantage (1.00~dB with $P\in[0.01,100]$ optimized), with $r_{\rm src}=0.73$ fixed.

To retain class selectivity in the presence of unequal received powers, we set the local activation and reset thresholds to 90\% and 25\% of each device's high equilibrium, calibrated for its fixed link with unchanged circuit parameters across activation states. With a feasible hold, $\chi_{\mathrm{dio}}>{ \mathcal D_{\rm A}}^+/{ \mathcal D_{\rm A}}^-$ and $\chi_{\mathrm{dio}}>{ \mathcal D_{\rm R}}^+/{ \mathcal D_{\rm R}}^-$ suffice for fast- and slow-class selection, respectively. Here $\chi_{\mathrm{dio}}$ is the intrinsic slow-to-fast diode time-constant ratio, distinct from the reduced-model ratio $r_\tau$, and ${ \mathcal D_{\rm A}}^\pm$ and ${ \mathcal D_{\rm R}}^\pm$ are extrema of activation and long-dwell reset durations divided by intrinsic time constants, respectively. Over the sampled 20~dB gain range, the corresponding estimated ratio thresholds are 1.04 and 1.56. With an activation fraction of 0.8 and a $\pm1$~dB voltage-reference error, these estimates become 1.93 and 1.82. Allowing $\pm20\%$ independent time-constant deviations then requires a nominal ratio above approximately 2.89 (Appendix~\ref{app:pathloss}).

\section{Conclusion}\label{sec:conclusion}
Waveform timing can control relative load powers at a fixed power distribution. For symmetric rectifiers, the spectral region identifies the modulation frequencies and realizable power combinations for selective delivery and fairness. Asymmetric dynamics permit the ordering to reverse with the period or the sequence of input levels. Without a bandwidth restriction, the individual envelopes characterize global power extrema under binary excitation and, for the specified two-rate and prescribed-voltage diode models, under arbitrary peak-limited profiles. The joint problem is more restrictive because a common waveform cannot generally attain separate receiver optima. The nested envelopes give exact asymptotic binary power-gap limits for two otherwise identical contractive receivers, while the joint contact and curvature conditions identify cases with exact optima without requiring a large response-time ratio. Block-based optimization provides convergent bounds when such closed-form results are unavailable.

For the nonlinear diode, the operating point and antenna-side resistance govern which receiver benefits from memory. Static resistance matching favors the faster receiver under small modulation, but the 30\% advantage in the matched finite-amplitude example is lost with about 1~dB of additional path loss. Reduced-model calibration helps interpret the power ordering, although local-slope models can miss reversal. Activation and reset provide a separate form of selectivity: with calibrated thresholds and a feasible hold, the common schedule distinguishes receiver classes for the evaluated fixed-link gains spanning 20~dB, with an estimated nominal intrinsic time-constant ratio requirement of 2.89 under $\pm1$~dB reference error and $\pm20\%$ time-constant tolerance. Adaptive thresholds, frequency-selective channels, joint asymptotic limits for more than two receivers, finite-bandwidth global optimization, and experimental validation remain open.
\appendices
\section{Exact Evaluation of Finite-Level Excitation}\label{app:finite}
The binary formulas in Section~\ref{sec:exactharvest} extend to finite sequences of constant power levels by composing the corresponding dwell maps. This construction determines both the periodic initial voltage and the integrated load energy even when the active time constant varies between dwells.
For bounded nonnegative periodic driving voltages, the two-rate model admits a unique periodic steady state. At each time, the right-hand side of \eqref{eq:asymode} is continuous and decreases with voltage with slopes at most $-1/\tau_{i,\max}$. Two solutions with the same drive therefore satisfy
\begin{equation}\label{eq:asymcontract}
|v_i(t)-\widetilde v_i(t)|\le e^{-t/\tau_{i,\max}}|v_i(0)-\widetilde v_i(0)|,
\end{equation}
where $\widetilde v_i$ denotes the second trajectory. The interval between the essential infimum and supremum of the driving voltage is invariant. The period map is a contraction on this interval, so its fixed point is unique and attracts every initial condition. This also bounds the effect of the initial voltage on finite-duration charging.
For a dwell with duration $t_{\rm dw}$, constant driving voltage $u$, initial voltage $v_{\rm init}$, and active time constant $\tau_{\rm dwell}$, the integrated squared voltage is
\begin{align}
&\mathcal J(u,v_{\rm init},t_{\rm dw},\tau_{\rm dwell})\nonumber\\
&\quad=t_{\rm dw}u^2\nonumber\\
&\quad+2u(v_{\rm init}-u)\tau_{\rm dwell}(1-e^{-t_{\rm dw}/\tau_{\rm dwell}})\nonumber\\
&\quad+\frac{\tau_{\rm dwell}}{2}(v_{\rm init}-u)^2(1-e^{-2t_{\rm dw}/\tau_{\rm dwell}}),\label{eq:dwellintegral}
\end{align}
Consider $K$ successive intervals indexed by $\ell$, with normalized powers $T_\ell$, durations $t_{{\rm dw},\ell}>0$, and driving voltages $u_{i,\ell}=g_i(x_iT_\ell)$. The constraints are $\sum_\ell t_{{\rm dw},\ell}=P$ and $\sum_\ell t_{{\rm dw},\ell} T_\ell=P$. For each interval choose the active time constant $\tau_{i,\ell}$ according to whether the initial voltage is below or above $u_{i,\ell}$. The voltage cannot cross its constant driving level within the dwell, so this choice remains valid throughout the interval. Define $\delta_{i,\ell}=e^{-t_{{\rm dw},\ell}/\tau_{i,\ell}}$. The endpoint recursion is $v_{i,\ell}=u_{i,\ell}+\delta_{i,\ell}(v_{i,\ell-1}-u_{i,\ell})$. For any consistent branch sequence, periodicity yields
\begin{equation}\label{eq:asymKinitial}
v_{i,0}=\frac{\sum_{\ell=1}^{K}(1-\delta_{i,\ell})u_{i,\ell}\prod_{\ell'=\ell+1}^{K}\delta_{i,\ell'}}{1-\prod_{\ell=1}^{K}\delta_{i,\ell}},
\end{equation}
where $\ell'$ indexes product factors and the empty product equals 1. The exact load power is
\begin{equation}\label{eq:asymKpower}
H_i=\frac{\sum_{\ell=1}^K\mathcal J(u_{i,\ell},v_{i,\ell-1},t_{{\rm dw},\ell},\tau_{i,\ell})}{PR_{L,i}}.
\end{equation}
The branch sequence can be determined directly from the composition of the affine dwell maps. Each dwell map is continuous, strictly increasing, piecewise affine, and has at most one breakpoint at its driving voltage. Its two slopes are positive and less than 1. When a dwell map is composed with the preceding maps, each existing breakpoint remains a possible breakpoint, and at most one new breakpoint is introduced because the preceding composition is strictly increasing. The full period map therefore has at most $K$ breakpoints. Propagating these breakpoints and the affine coefficients gives at most $K+1$ intervals. On each interval the fixed-point equation is affine and has a unique candidate, which is retained only if it belongs to that interval. Equation~\eqref{eq:asymcontract} ensures a unique periodic voltage, even if it lies at a breakpoint. Evaluating \eqref{eq:asymKinitial} and \eqref{eq:asymKpower} with its consistent branches gives exact power for any finite sequence, including unequal response times and multiple disjoint high dwells.

For continuously varying driving voltages, the state can cross the driving voltage and change branches, so the constant-drive exponential recursion is no longer generally available. Direct integration of \eqref{eq:asymode}, or piecewise-constant approximation followed by the exact finite-level calculation, gives the periodic response. For fixed finite-level phase profiles, sending both time constants to zero or increasing $P$ at fixed dwell fractions recovers the static duty-cycle-weighted power. The transient terms in \eqref{eq:asymKpower} vanish relative to the dwell durations. These limits do not imply a uniform static-power upper bound for unequal charging and discharging time constants within each receiver.

\section{Sequential Class Selection}\label{sec:sequentialwake}
The activation and reset windows in Section~\ref{sec:exactharvest} exploit the different voltage trajectories to select an individual class. Here we derive a sufficient separation between the thresholds for the windows to exist and characterize the RF power budget required to retain the selected state.
Consider the ordered receiver classes and feasible drive levels in Section~\ref{sec:exactharvest}. For $k=1$, the reset stage can be omitted. For the remaining classes, selection requires a nonempty reset window. A sufficient condition for every class to be selectable is $v_{\rm A}/v_{\rm R}\ge e$, where $e$ is the base of the natural logarithm. To see this, differentiate the reset time with respect to a continuous time constant $\tau$ at fixed $t_{\rm w}$. With $z_{\rm w}=t_{\rm w}/\tau>0$, the derivative is
\begin{equation}
\ln\frac{u_{\rm w}(1-e^{-z_{\rm w}})}{v_{\rm R}}-\frac{z_{\rm w}}{e^{z_{\rm w}}-1}.
\end{equation}
Over activated classes the first term is at least $\ln(v_{\rm A}/v_{\rm R})$, whereas the second is strictly less than 1. Hence reset times increase strictly with the time constant, so the reset window has positive length for distinct classes. The exact feasibility test in Section~\ref{sec:exactharvest} may also hold at smaller threshold ratios.

\emph{State retention:} Choose a constant driving voltage $u_{\rm hold}$ strictly between $v_{\rm R}$ and $v_{\rm A}$. Every voltage then moves monotonically toward $u_{\rm hold}$. Faster classes that have reset cannot reach the activation threshold, class $k$ cannot reach the reset threshold, and slower classes that never activated remain inactive. Repeated high and low dwells could reactivate the faster classes, whereas the constant hold preserves the selected state. The result assumes the threshold logic remains functional during the hold stage. It is a finite-duration addressing protocol, distinct from periodic power optimization with a prescribed power distribution. The mean-power budget over a finite addressing interval must be checked separately.

\emph{Timing margins:} The midpoint of the feasible activation interval for $k<L$ leaves equal time margins to the two adjacent activation events. For $k>1$, choosing the midpoint of the reset window similarly leaves equal time margins to the earliest loss of class $k$ and the latest reset of the faster classes. With uncertain time constants or threshold voltages, the lower timing bounds must hold for every admissible realization of each class to be activated or reset, and the upper bounds must hold for every realization of each class to be preserved. A strictly positive gap between the resulting bounds is sufficient for robust selection under these uncertainties. Finite-bandwidth transitions should be included when computing the threshold crossing times. The constant hold level must lie strictly within the common intersection of the admissible threshold intervals.

\emph{RF power budget:} Let $T_{\rm w}$, $T_{\rm r}$, and $T_{\rm hold}$ denote the normalized transmitted RF power levels producing the three driving voltages. For a zero-power idle interval of duration $t_{\rm idle}$ preceding activation, the normalized mean power over preparation is unity if
\begin{equation}\label{eq:wakebudget}
t_{\rm idle}=(T_{\rm w}-1)t_{\rm w}+(T_{\rm r}-1)t_{\rm r}.
\end{equation}
This construction is feasible if $t_{\rm idle}\ge0$ and the RF power levels lie in $[0,M]$. If the hold level also satisfies $T_{\rm hold}=1$, appending any hold duration preserves the mean-power budget. These conditions enforce the RF power budget over the preparation and hold interval, while instantaneous energy conversion remains subject to the rectifier model. For other static responses, the attainable drive levels and RF power budget follow from the corresponding static voltage law.
\begin{figure*}[!t]
\centering\includegraphics[width=0.96\textwidth]{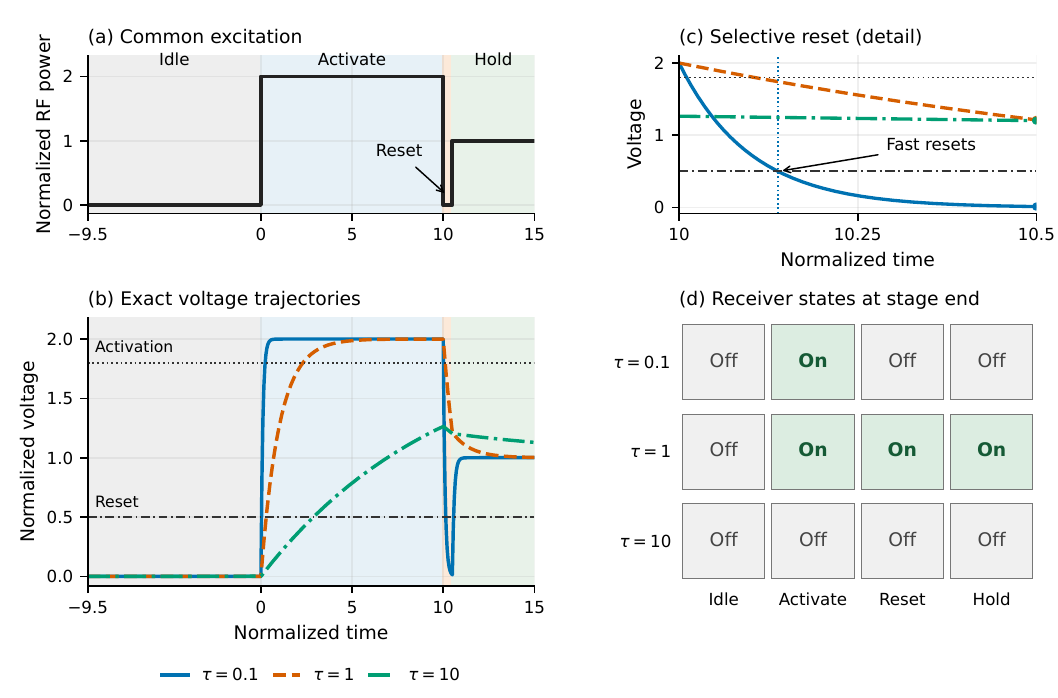}
\caption{Sequential selection of the intermediate response-time class with normalized activation and reset voltages of 1.8 and 0.5, respectively. (a) Common RF power waveform including the initial idle interval. (b) Exact first-order voltage trajectories for the three receiver classes. (c) Enlarged reset interval showing the fast receiver crossing the reset threshold while the intermediate receiver remains above it. (d) Hysteretic activation states at the end of each stage. All receivers share the same normalized affine voltage response, with physical scaling as specified in Section~\ref{sec:numerical}.}
\label{fig:sequentialwake}
\end{figure*}

Figure~\ref{fig:sequentialwake} illustrates the sequential addressing protocol. Starting from zero voltage, apply $T=2$ for 10 time units. The three end voltages are 2.00, 2.00, and 1.26 (rounded), so only the two faster classes activate. A zero-drive dwell of 0.5 gives voltages 0.01, 1.21, and 1.20, resetting only the fastest active class. A constant drive of 1 subsequently retains the intermediate class. The margin of its voltage above the reset threshold is 0.71 at the end of the zero-drive dwell. Unlike the periodic excitation in Fig.~\ref{fig:reversal}(c), the sequence uses a single activation and reset cycle. An initial idle dwell of 9.5 time units preserves the zero initial state and gives a unit mean RF power over the 20-unit preparation interval, with peak 2. The subsequent hold also has unit mean power. The exact activation crossing times are 0.23, 2.30, and 23.03 for the three classes, so the activation dwell of 10 lies strictly inside the interval for activating the two faster classes. For those two activated classes the reset crossing times, measured from the start of the zero-drive dwell, are 0.14 and 1.39. Hence the reset duration of 0.5 lies within the feasible interval. The threshold ratio of 3.60 satisfies the sufficient condition derived above. At the end of the reset stage, the faster receiver is below both thresholds, while the intermediate and slower receivers have nearly equal voltages but different activation histories. During the hold, all three voltages converge to 1 without additional threshold crossings. The intermediate and slower receivers retain different activation states despite converging to the same voltage.

\section{Finite-Ratio Joint Optimization}\label{app:jointmethod}
At finite response-time ratios, the joint optimum depends on the transient trajectories of both receivers. To characterize this optimum for general admissible profiles, we construct convergent bounds using finite-duration common-input trajectories. Consider the physical output voltages with state equations $\dot v_i=f_i^{\rm ctr}(v_i,T)$ on invariant intervals $[v_{i,\rm lo}^{\rm ctr},v_{i,\rm hi}^{\rm ctr}]\subset[0,\infty)$, with continuous drifts uniformly Lipschitz in voltage. Assume uniform contractivity, namely that two trajectories under the same input satisfy $|v_i(t)-\widetilde v_i(t)|\le e^{-k_i^{\rm ctr}t}|v_i(0)-\widetilde v_i(0)|$ for $k_i^{\rm ctr}>0$ (s$^{-1}$). This includes \eqref{eq:asymode} and the contractive diode models after converting normalized states to physical voltage.

For real dimensionless receiver weights $\omega_i$, define the signed sum $J=\sum_i\omega_iH_i$. Let $P_{\rm blk}>0$ (s) be a block duration and fix one reference initial voltage in each interval. For a common measurable block input $T:[0,P_{\rm blk}]\to[0,M]$, define the block mean and block powers
\begin{align}
m_{\rm blk}(T)&=P_{\rm blk}^{-1}\int_0^{P_{\rm blk}}T(t)\,dt,\nonumber\\
H_i^{\rm blk}(T)&=\frac{1}{P_{\rm blk}R_{L,i}}\int_0^{P_{\rm blk}}v_i(t)^2\,dt,\label{eq:jointblock}
\end{align}
with all voltages initialized at their respective reference values. Write $\mathcal C_{\rm blk}(P_{\rm blk})$ for the closed convex hull of these block mean--power vectors, and let $J^{\rm blk}$ be the maximum signed power sum in its section at $m_{\rm blk}=1$. The joint optimization uses the same block input for every receiver. Define the transient energy constants
\begin{equation}\label{eq:jointtransient}
\mathcal C_i^{\rm tr}=\frac{2v_{i,\rm hi}^{\rm ctr}(v_{i,\rm hi}^{\rm ctr}-v_{i,\rm lo}^{\rm ctr})}{R_{L,i}k_i^{\rm ctr}}.
\end{equation}

The same input drives every receiver in each block. Bounding the energy error introduced by block initialization therefore gives a quantitative approximation of the joint optimum.
\begin{theorem}\label{thm:jointblock}
For unrestricted periods without a bandwidth constraint, the supremum of the signed power sum over \eqref{eq:constraints} obeys
\begin{equation}\label{eq:jointblockbound}
\left|\sup_{P,T}J-J^{\rm blk}\right|\le\frac{\sum_i|\omega_i|\mathcal C_i^{\rm tr}}{P_{\rm blk}}.
\end{equation}
More generally, the closure of the joint periodic mean--power region and the block convex hull approximate one another with coordinate errors at most $\mathcal C_i^{\rm tr}/P_{\rm blk}$ in the powers, at the same mean. The block formulation therefore converges to the joint global optimum as $P_{\rm blk}\to\infty$.
\end{theorem}

To approximate $J^{\rm blk}$ with a finite library of common-input blocks, we formulate an LP in which each column contains the mean and all receiver powers for one block, evaluated using the dwell recursion and integral in \eqref{eq:asymKpower} with the reference initial voltage instead of the periodic fixed point for the two-rate model or scalar integration for the diode. The nonnegative column weights sum to 1, and their weighted input mean is 1. Maximizing the weighted objective is a linear program even though each receiver's dynamics is nonlinear. The columns with nonzero weights specify a common sequence of blocks through the constructive proof of Theorem~\ref{thm:jointblock}. Receiver-specific power constraints can also be imposed on the same joint vectors, with the coordinate errors used to tighten or relax the constraints as appropriate.

A finite library can be made systematically accurate. Partition the block into cells of duration $h_{\rm cell}$ (s), choosing ${ P_{\rm blk}}/h_{\rm cell}$ to be an integer. Round input levels to a grid of $K_{\rm grid}$ values containing 0 and $M$, with maximum rounding error $\epsilon_{\rm grid}$. Within a cell, collect the time fractions at these grid levels, round the fractions to multiples of $1/N_{\rm frac}$ that sum to 1, and arrange the levels in increasing order. Enumerating all such integer allocations in each cell gives a finite library. Here $N_{\rm frac}$ is a positive integer. Let $D_i^{\rm ctr}$ (V/s) bound $|f_i^{\rm ctr}|$, let $L_i^{\rm ctr}$ (s$^{-1}$) be a voltage Lipschitz constant, and let $\Omega_i^{\rm ctr}(\epsilon_{\rm grid})$ (V/s) be the uniform modulus of continuity of the drift in its input. The derivation in the proof below bounds the error in the voltage trajectory. The resulting uniform voltage error is at most
\begin{align}
E_i^{\rm grid}&=\frac{\Omega_i^{\rm ctr}(\epsilon_{\rm grid})}{k_i^{\rm ctr}}+2D_i^{\rm ctr}h_{\rm cell}\nonumber\\
&\quad+\frac{L_i^{\rm ctr}D_i^{\rm ctr}h_{\rm cell}^2+2D_i^{\rm ctr}K_{\rm grid}h_{\rm cell}/N_{\rm frac}}{1-e^{-k_i^{\rm ctr}h_{\rm cell}}}.\label{eq:jointgriderror}
\end{align}
The block mean error is at most $\delta_{\rm mean}=\epsilon_{\rm grid}+2MK_{\rm grid}/N_{\rm frac}$. The block signed-power error is at most $\sum_i 2|\omega_i|v_{i,\rm hi}^{\rm ctr}E_i^{\rm grid}/R_{L,i}$. Mixing the approximate mean with a constant-0 or constant-$M$ column restores mean 1, for $M>1$, with a mixture fraction no greater than $\delta_{\rm mean}/\min\{1,M-1\}$. Since the absolute signed power is at most $J_{\rm bd}=\sum_i|\omega_i|(v_{i,\rm hi}^{\rm ctr})^2/R_{L,i}$, the resulting objective adjustment is at most $2J_{\rm bd}\delta_{\rm mean}/\min\{1,M-1\}$.

If $J_{\rm lib}$ is the optimum of the finite-library linear program, the preceding bounds give
\begin{align}
J_{\rm lib}-\frac{\sum_i|\omega_i|\mathcal C_i^{\rm tr}}{{ P_{\rm blk}}}
&\le \sup_{P,T}J,\nonumber\\
\sup_{P,T}J&\le J_{\rm lib}+\frac{\sum_i|\omega_i|\mathcal C_i^{\rm tr}}{{ P_{\rm blk}}}\nonumber\\
&\quad+\sum_i\frac{2|\omega_i|v_{i,\rm hi}^{\rm ctr}E_i^{\rm grid}}{R_{L,i}}\nonumber\\
&\quad+\frac{2J_{\rm bd}\delta_{\rm mean}}{\min\{1,M-1\}}.\label{eq:jointlibbound}
\end{align}
These errors vanish as the block duration increases and the grid is refined with $h_{\rm cell}\to0$, $\epsilon_{\rm grid}\to0$, and $K_{\rm grid}/N_{\rm frac}\to0$. For $M=1$, constant input is the only admissible profile. For a prescribed binary input alphabet the same construction uses just two levels without input-level rounding, and the block mean constraint is replaced by the prescribed duty fraction. The resulting finite-library optimization converges to the global optimum, although the library can grow rapidly with block length and refinement. For general receiver parameters, this convergent optimization characterizes the optimum. The symmetric spectral formulation in Section~\ref{sec:dynamicregion} remains more efficient when its assumptions apply. A finite bandwidth or prescribed period requires additional waveform constraints. The unrestricted-period construction cannot guarantee feasibility under those constraints.
\subsection{Proof and Discretization of the Block Bound}
For any two initial conditions and the same block input, contractivity bounds the difference of integrated load powers by
\begin{align*}
&\frac{1}{R_{L,i}}\int_0^{{ P_{\rm blk}}}|v_i(t)^2-\widetilde v_i(t)^2|dt\\
&\quad\le \mathcal C_i^{\rm tr}(1-e^{-k_i^{\rm ctr}{ P_{\rm blk}}})\le \mathcal C_i^{\rm tr}.
\end{align*}
To bound periodic performance from above, repeat any periodic profile and divide the resulting trajectory into blocks of duration ${ P_{\rm blk}}$. Resetting the initial voltages for the evaluation of each block changes its powers by at most $\mathcal C_i^{\rm tr}/{ P_{\rm blk}}$. It does not change the block input means. The empirical mean--power vector of the reset blocks lies in their convex hull. As the number of blocks increases, the original average converges to the periodic mean--power vector, so compactness gives a point of $\mathcal C_{\rm blk}({ P_{\rm blk}})$ at the same mean within the stated coordinate bounds.

Conversely, approximate any convex-hull point by a finite mixture of actual block vectors and approximate its mixture weights by rational numbers. Concatenate the corresponding integer numbers of blocks and repeat the entire sequence periodically. Each block's actual initial voltages belong to the invariant intervals. Replacing them by the reference values in its evaluation changes the average powers by at most the same bounds. If the approximate mixture mean differs from the desired mean in $(0,M)$, append a constant input of 0 or $M$ with duration chosen to restore the desired mean exactly. The fraction of added time tends to zero as the mixture approximation improves, and the bounded powers on that interval do not affect the limit. At mean 0 or $M$, any sequence of block mixtures approaching that mean also approaches the corresponding constant-input block vector. This follows from boundedness, uniform continuity of the drift in the input, and continuous dependence of the finite-duration trajectory. The same coordinate estimate then follows directly from contractivity for the constant input. Taking limits proves the region statement and weighting the coordinate bounds proves \eqref{eq:jointblockbound}.

For the discretization, rounding the input levels changes the trajectory by at most $\Omega_i^{\rm ctr}(\epsilon_{\rm grid})/k_i^{\rm ctr}$ by contractivity. At equal initial voltage, the cell-end discrepancy after reordering and rounding the time fractions is bounded by $L_i^{\rm ctr}D_i^{\rm ctr}h_{\rm cell}^2+2D_i^{\rm ctr}K_{\rm grid}h_{\rm cell}/N_{\rm frac}$. Indeed, freezing both states at the initial voltage gives the same integrated drift before rounding the fractions. Unfreezing the states costs at most $L_i^{\rm ctr}D_i^{\rm ctr}h_{\rm cell}^2$, and the sum of absolute fraction errors can be bounded by $2K_{\rm grid}/N_{\rm frac}$. Contractivity propagates this cell-end error with ratio $e^{-k_i^{\rm ctr}h_{\rm cell}}$. Within a cell the two voltages can move by at most $2D_i^{\rm ctr}h_{\rm cell}$ in total. This yields the voltage bound in \eqref{eq:jointgriderror}.

\section{Supporting Diode Power and Calibration Results}\label{app:diode}
The examples below provide additional circuit-level context for the resistance-matching and calibration results in the main text.

\subsection{Operating-Point Dependence of Receiver Classes}
The effective response time depends on both the intrinsic capacitance and the slope of the nonlinear drift. We quantify how this dependence affects receiver ordering and compare conversion efficiencies at different resistance configurations.
A receiver class is defined by its response at a specified excitation and load. Capacitance alone cannot determine this response. For the prescribed-voltage diode, linearization at a constant drive gives $\tau_{{\rm eff},i}=\tau_i^{\mathrm{dio}}/(1+\varrho_i+y_{0,i})$. Away from equilibrium the local state derivative depends on the instantaneous voltage and drive. For instance, with $\varrho_i=1$ and $V_{\rm RF,i}/(n_iV_T)=6\sqrt{T}$, the on-level $T=2$ gives equilibrium voltage 4.76 and a local time constant $\tau_i^{\mathrm{dio}}/6.76$. At zero RF drive, the incremental decay rate approaches $1/\tau_i^{\mathrm{dio}}$ at high voltage but becomes $2/\tau_i^{\mathrm{dio}}$ near zero voltage. A single exponential cannot describe the entire charge and discharge trajectory. The two-rate model in \eqref{eq:asymode} provides a reduced approximation, while \eqref{eq:dode} and \eqref{eq:source} retain the voltage dependence.

Unequal path losses change the operating point and can reorder the effective time constants. Consider otherwise identical diode and load parameters with $\varrho_i=1$ and $r_{{\rm src},i}=0.01$. A receiver with normalized $\tau_i^{\mathrm{dio}}=1$ at constant open-circuit amplitude 2 has $\mu_i=2.42$ and $\tau_{{\rm eff},i}=0.41$. A second receiver with twice the capacitance and amplitude 12 has $\mu_i=8.39$ and $\tau_{{\rm eff},i}=0.24$. The available-power difference is about 16~dB, and the receiver with the larger capacitance responds faster locally. These are illustrative operating points, not an assumption that the rectifiers are statically matched. Their static powers also differ, so the common-voltage nesting theorem does not directly compare them. In the small-signal region, the scaled and translated spectral region accounts for each receiver's own static power, curvature coefficient, and effective time constant. The LP can therefore use these receiver-specific quantities at a calibrated operating point. For an intended fast and slow class, suppose their positive local slope factors range over $[\mu_{\min},\mu_{\max}]$. Since $\tau_{{\rm eff},i}=\tau_i^{\mathrm{dio}}/\mu_i$, strict ordering for all combinations in this interval holds if
\begin{equation}\label{eq:robustclass}
\frac{\tau_{\rm slow}^{\mathrm{dio}}}{\tau_{\rm fast}^{\mathrm{dio}}}>\frac{\mu_{\max}}{\mu_{\min}}.
\end{equation}
The condition follows by comparing the largest possible fast time constant with the smallest possible slow time constant. For independent class-specific intervals, the corresponding right-hand side is the maximum slow-class slope factor divided by the minimum fast-class slope factor. For prescribed terminal voltage and $\varrho=1$, terminal amplitudes 1 and 6 give $\mu=2.12$ and 4.86, respectively. With fixed impedance, their squared-amplitude ratio corresponds to 15.6~dB in the driving-power scale. The required nominal time-constant ratio is greater than 2.29 across this constant-terminal-amplitude range. Extending the upper amplitude to $6\sqrt2$ gives $\mu=6.76$ and a ratio of 3.19. For example, at minimum amplitude 1, spreads of 1, 3, and 6~dB give ratio thresholds of approximately 1.01, 1.05, and 1.15, respectively. At minimum amplitude 6, the corresponding thresholds are 1.11, 1.39, and 1.99. The tolerable spread depends on the nominal operating point. A 1~dB spread changes input power by a factor of 1.26, but its effect on delivered power depends on the nonlinear voltage response and matching. The 30\% matched power advantage in the numerical resistance-matching example is an equal-available-power comparison, not a guaranteed margin against path loss. For the half-duty matched example ($r_{\rm src}=0.73$, $a_{\rm src}=16.2$, $P=1$), hold the slow receiver drive fixed and reduce the fast receiver available RF power by a loss of $\ell_{\rm PL}$~dB. The open-circuit amplitude at the fast receiver is then $16.2\,10^{-\ell_{\rm PL}/20}$. For $\tau_{\rm fast}^{\mathrm{dio}}=0.1$ and $\tau_{\rm slow}^{\mathrm{dio}}=1$, the fast-to-slow load-power ratios at losses of 0, 0.5, and 1~dB are 1.30, 1.13, and 0.98. The powers become equal at approximately 0.94~dB. Hence a large separation of intrinsic response times does not ensure a large path-loss margin in delivered power.
For the prescribed-voltage example with $V_{\rm RF,i}/(n_iV_T)=6\sqrt T$ and $\varrho_i=1$, both load power and mean rectifier input RF power are normalized by $(n_iV_T)^2/R_{L,i}$. At $P=1$, the fast and slow receivers deliver 11.99 and 16.02, respectively, and receive 26.55 and 39.22 at their RF input terminals. The slower receiver delivers more power despite a lower conversion efficiency (41\% versus 45\%). At $P=0.3$, the slower receiver delivers 17.26 and receives an RF input power of 40.96, with a conversion efficiency of 42\%. The memoryless receiver delivers 11.34 and receives an RF input power of 22.96, with an efficiency of 49\%. Prescribed terminal voltage does not fix the RF power delivered to the rectifier input.
The coefficient in Fig.~\ref{fig:sourcecomparison}(a) is positive at the static resistance matches tested. A logarithmic sweep over terminal amplitudes from $10^{-3}$ to $10^3$ and $\varrho_i$ from $10^{-5}$ to $10^5$, including the limiting case $\varrho_i\to\infty$, gives matched coefficients from 0.92 to 1.36, consistent with the analytical lower bound in~\eqref{eq:matchlower}.
To compare resistance configurations at equal available power, we use the RF power transfer efficiency from the antenna-side equivalent to the rectifier $P_{{\rm acc},i}/P_{{\rm av},i}$, the RF-to-direct-current (DC) conversion efficiency $\eta_{{\rm dc},i}=H_i/P_{{\rm acc},i}$, and the receiver efficiency $\eta_{{\rm rx},i}=H_i/P_{{\rm av},i}$. For half-duty excitation, $\varrho_i=1$, and a normalized mean available power of 45, the low-resistance case uses $r_{{\rm src},i}=0.1$ and $a_{\rm src}=6$. The equal-available-power on-level static match requires $r_{{\rm src},i}=0.73$ and $a_{\rm src}=16.2$, found by solving \eqref{eq:source} at its static equilibrium together with the equal-available-power condition. Table~\ref{tab:equalavailable} compares the corresponding efficiencies. In this finite-amplitude matched example, the fast receiver delivers 30\% more load power, with receiver efficiencies of 53\% and 41\% for fast and slow receivers. At low resistance, the slower receiver delivers more load power at equal available RF power, but both receivers have substantially lower receiver efficiencies. Figure~\ref{fig:sourcecomparison}(c) shows how the receiver efficiencies vary with antenna-side resistance at fixed available power. At $r_{{\rm src},i}=300$, both receiver efficiencies fall below 0.1\%. In the slow-switching limit, transfer, conversion, and receiver efficiencies are 39\%, 46\%, and 18\% for the low-resistance case, compared with 100\%, 58\%, and 58\% at the static match.
\begin{table}[!t]
\caption{Efficiencies at equal normalized mean available power of 45, half-duty excitation, and normalized period $P=1$. Power is in units of $(n_iV_T)^2/R_{L,i}$; time constants are in units of $t_0$.}\label{tab:equalavailable}
\centering
\scriptsize\setlength{\tabcolsep}{3pt}\begin{tabular}{llrrr}\toprule
Case & { $\tau_i^{\mathrm{dio}}/t_0$} & Transfer (\%) & RF--DC (\%) & Receiver (\%)\\\midrule
Low $r_{\rm src}$ & 0.1 & 42.5 & 42.4 & 18.0\\
& 1 & 55.9 & 35.5 & 19.9\\
Match & 0.1 & 97.9 & 54.0 & 52.8\\
& 1 & 93.7 & 43.2 & 40.5\\\bottomrule
\end{tabular}
\end{table}
For the calibration in Section~\ref{sec:calibration}, the rapid-limit weighted mean determines $\Lambda_{\rm cal}$. In the long-period limit the normalized voltage excursion and midpoint converge to $y_{\rm H}^\star-y_{\rm L}^\star$ and $(y_{\rm H}^\star+y_{\rm L}^\star)/2$, respectively. Substitution into \eqref{eq:asymcompact}, in normalized voltage units, gives the coefficient $(y_{\rm H}^\star-y_{\rm L}^\star)\tau_{\uparrow,\rm cal}{ \mathcal K_{\rm cal}}/2$ of $1/P$ in the mean-square voltage. In the diode model, separation of variables gives $dt=\tau^{\mathrm{dio}}dy/\mathcal A(y,\vartheta_{\rm next})$ during each dwell. Exponential convergence makes the dwell endpoints converge to the corresponding static voltages. The normalized transient contribution is therefore $\tau^{\mathrm{dio}}\mathcal J_{\rm tr}/P+o(P^{-1})$. Equating the coefficients gives the calibrated time scale.
\begin{table}[!t]
\caption{Normalized fast-minus-slow load-power gap for half-duty on-off excitation, for normalized diode time constants 0.1 and 1. Power gaps are in units of $(n_iV_T)^2/R_{L,i}$ and periods in units of $t_0$.}
\label{tab:limitsapp}
\centering\scriptsize\setlength{\tabcolsep}{3pt}\begin{tabular}{lrrr}\toprule
Case & $P/t_0$ & Diode (norm.) & Two-limit (norm.)\\\midrule
Match &0.3&1.82&2.07\\
 &1&5.54&5.47\\
 &3&5.48&5.23\\
Low resistance &0.3&$-0.94$&$-0.73$\\
 &1&$-0.82$&$-0.96$\\
 &3&$-0.18$&$-0.40$\\\bottomrule
\end{tabular}
\end{table}
For the half-duty low-resistance example ($r_{{\rm src},i}=0.1$, $a_{\rm src}=6$, $P=1$), the reduced models use the nonlinear equilibrium voltages at each applied level. The symmetric model uses the local time constant at $T=1$, and the two-rate model uses those at $T=2$ and $T=0$ for charging and discharging, respectively. Their fast-minus-slow gaps are 2.85 and 0.94, whereas the nonlinear model gives $-0.82$. Table~\ref{tab:limitsapp} compares the two-limit calibration with the nonlinear model at three periods. The two-limit model preserves the receiver preference at these operating points, but matching the two switching limits does not uniquely determine intermediate-period dynamics.

\section{Unequal Received Powers and Calibrated Thresholds}\label{app:pathloss}
The equal-available-power examples in Section~\ref{sec:numerical} assume identical link gains. Here we examine how unequal gains affect both delivered-power ordering and threshold-based receiver selection. In the source-coupled diode model, let the slow receiver retain $a_{\rm src}=16.2$ and let the fast receiver have amplitude scale $16.2\,10^{-\ell_{\rm PL}/20}$, where positive $\ell_{\rm PL}$ denotes additional path loss at the fast receiver in dB. Both receivers retain $\varrho_i=1$ and $r_{{\rm src},i}=0.73$. The slow receiver has $\tau_{\rm slow}^{\mathrm{dio}}=1$, and the intrinsic diode time-constant ratio is $\chi_{\mathrm{dio}}=\tau_{\rm slow}^{\mathrm{dio}}/\tau_{\rm fast}^{\mathrm{dio}}$. The antenna-side resistances remain fixed when the path loss changes, so the fast receiver is not rematched at every operating point. The common excitation remains half-duty on-off with $M=2$ and unit mean transmitted power.

\begin{figure*}[!t]
\centering\includegraphics[width=0.94\textwidth]{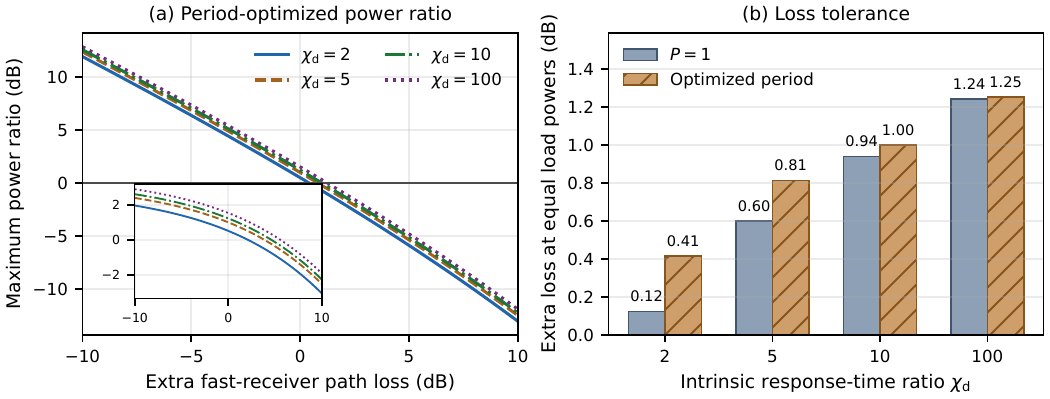}
\caption{Absolute load-power selectivity with unequal available RF powers. (a) Maximum fast-to-slow power ratio in dB over the tested modulation periods from 0.01 to 100 in units of $t_0$, for different intrinsic diode time-constant ratios. The inset adds the extra path loss in dB to the plotted power ratio in dB to distinguish the curves. (b) Additional fast-receiver path loss at equal delivered powers for fixed and optimized periods. The antenna-side resistances are fixed at the nominal reference match.}\label{fig:pathlossenergy}
\end{figure*}
\begin{figure*}[!t]
\centering\includegraphics[width=0.94\textwidth]{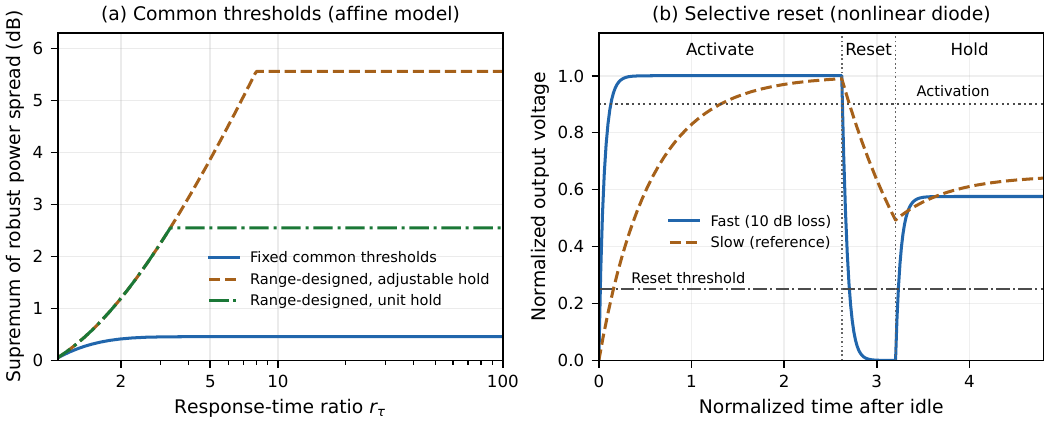}
\caption{Receiver selection under unequal RF powers. (a) Supremum of the tolerable power spread for selecting either of two affine receiver classes using common thresholds, with fixed thresholds $(v_{\rm A},v_{\rm R})=(1.8,0.5)$ or range-designed thresholds $(1.8c_{\min},0.5c_{\min})$ with adjustable or unit hold power. (b) Selection of the slow nonlinear diode receiver when the fast receiver has 10~dB of additional path loss, with $\chi_{\mathrm{dio}}=10$ and calibrated individual thresholds. Each voltage is normalized by its own equilibrium at $T=2$. The horizontal time axis is in units of $t_0$; the idle interval is omitted.}\label{fig:pathlosswake}
\end{figure*}

Figure~\ref{fig:pathlossenergy} compares $\chi_{\mathrm{dio}}=2,5,10,100$ over $\ell_{\rm PL}$ from $-10$ to 10~dB. The period is selected to maximize $H_{\rm fast}/H_{\rm slow}$ over the normalized interval $[0.01,100]$, by a logarithmic grid followed by local refinement. At equal available power, the optimized ratios are 1.12, 1.26, 1.33, and 1.42, respectively. At $P=1$, the corresponding extra path losses at which the load powers become equal are 0.12, 0.60, 0.94, and 1.24~dB. Period optimization increases these margins to approximately 0.41, 0.81, 1.00, and 1.25~dB. Increasing the intrinsic time separation improves the power margin, although the margin remains small compared with the range of path losses considered. These margins pertain to the half-duty binary family and the considered circuit parameters, not to unrestricted waveform or matching-network optimization. When assessing waveform benefits for one receiver, its delivered power can instead be compared with its own memoryless or constant-input reference at the same available RF power. Such relative improvements and absolute inter-receiver power ordering answer different design questions.
To assess the effect of unequal gains on threshold-based selection, consider the symmetric affine model $u_i=c_{{\rm ch},i}T$, with normalized gains $c_{{\rm ch},i}\in[c_{\min},1]$ and $0<v_{\rm R}<v_{\rm A}<2c_{\min}$. With high power 2 and zero reset power, the activation time is $\tau_i\ln[2c_{{\rm ch},i}/(2c_{{\rm ch},i}-v_{\rm A})]$ and the long-high-dwell reset time approaches $\tau_i\ln(2c_{{\rm ch},i}/v_{\rm R})$. Comparing the latest fast activation with the earliest slow activation, and the longest fast reset with the shortest limiting slow reset, gives the strict conditions
\begin{align}
r_\tau&>\frac{\ln[2c_{\min}/(2c_{\min}-v_{\rm A})]}{\ln[2/(2-v_{\rm A})]},\nonumber\\
r_\tau&>\frac{\ln(2/v_{\rm R})}{\ln(2c_{\min}/v_{\rm R})},\qquad
\frac{v_{\rm R}}{c_{\min}}<T_{\rm hold}<v_{\rm A}.
\end{align}
The reset condition ensures a positive reset window for sufficiently long finite activation dwells. The hold condition keeps every receiver's equilibrium between the thresholds. With fixed thresholds 1.8 and 0.5, the weakest receiver requires $c_{\min}>0.9$, limiting the spread to less than 0.46~dB. Choosing common thresholds $1.8c_{\min}$ and $0.5c_{\min}$ instead gives
\begin{equation}
c_{\min}>\max\left\{\frac{1-10^{-1/r_\tau}}{0.9},4^{1-r_\tau},\frac{5}{18}\right\}.
\end{equation}
The resulting upper limits on the spread $-10\log_{10}c_{\min}$ are 1.19, 3.87, 5.56, and 5.56~dB for $r_\tau=2,5,10,100$, respectively [Fig.~\ref{fig:pathlosswake}(a)]. These limits allow adjustable hold power. Unit hold, which preserves the mean-power budget for arbitrary hold duration, additionally requires $c_{\min}>5/9$. The resulting spread limits are 1.19, 2.55, 2.55, and 2.55~dB, respectively. A subunit hold reduces the mean power over preparation and hold. These bounds assume fixed response times and independently varying fixed gains within the interval.

Alternatively, individual thresholds $1.8c_{{\rm ch},i}$ and $0.5c_{{\rm ch},i}$ cancel the gain dependence of both crossing times and permit a unit hold power, subject to hardware feasibility. We extend this approach to the nonlinear diode. Let $\mathcal A_i(y,T)$ denote the right-hand side of the normalized state equation after substituting \eqref{eq:source}, and let $y_{i,{\rm w}}^\star$ and $y_{i,{\rm hold}}^\star$ denote its equilibria at $T=2$ and $T=1$. For a device with calibrated dimensionless thresholds $y_{{\rm A},i}$ and $y_{{\rm R},i}$, the activation and reset times from zero and from the high-dwell end voltage $y_{i,{\rm w}}$, respectively, are
\begin{align}
 t_{i,{\rm A}}&=\tau_i^{\mathrm{dio}}\int_0^{y_{{\rm A},i}}\frac{dy}{\mathcal A_i(y,2)},\label{eq:nlactloss}\\
 t_{i,{\rm R}}&=\tau_i^{\mathrm{dio}}\int_{y_{{\rm R},i}}^{y_{i,{\rm w}}}\frac{dy}{-\mathcal A_i(y,0)}.\label{eq:nlresetloss}
\end{align}
The integrals apply when the high equilibrium exceeds the activation threshold and the end voltage exceeds the reset threshold. The activation and reset windows in Section~\ref{sec:exactharvest} apply with these receiver-specific crossing times. A hold equilibrium between the two thresholds preserves the selected state by monotonicity of the scalar response. The full nonlinear trajectories determine the crossing times and feasible timing windows.

For the circuit and path-loss range of Fig.~\ref{fig:pathlossenergy}, set $y_{{\rm A},i}=0.9y_{i,{\rm w}}^\star$ and $y_{{\rm R},i}=0.25y_{i,{\rm w}}^\star$. The hold equilibrium at $T=1$ lies between the calibrated thresholds at every sampled loss from $-10$ to 10~dB. Both receiver classes are individually selectable with $\chi_{\mathrm{dio}}=2,5,10,100$ over this sampled range. For the fast class, the high dwell is selected between the two activation times. For the slow class, a sufficiently long high dwell activates both receivers and a subsequent zero-drive dwell resets only the fast receiver. For example, at $\chi_{\mathrm{dio}}=10$ and $\ell_{\rm PL}=10$~dB, the high-dwell equilibrium voltages are 1.53 and 7.22 for the fast and slow receivers. The respective activation times are 0.13 and 1.31. The slow receiver can be selected with a high dwell of 2.62, a zero-drive dwell of 0.58, and a unit hold power, as illustrated in Fig.~\ref{fig:pathlosswake}(b). The reset leaves the slow receiver at approximately 49\% of its high equilibrium, above its reset threshold of 25\%, while the fast receiver has reset. The initial zero-power idle duration is approximately 2.04, giving unit mean transmitted power over preparation and arbitrary hold duration. Although the fast receiver receives one tenth of the slow receiver's available RF power, the threshold-based protocol can still select either class in this example. The threshold settings depend on the calibrated static response, and actual minimum operating voltages, threshold errors, changes in circuit load upon activation, and time-varying channel gains constrain hardware feasibility. The preceding schedules are specific to known fixed gains. We next design a common schedule when the transmitter knows only a gain interval, while each receiver has a local equilibrium reference calibrated at its own fixed link gain.

\subsubsection{Common Timing Under Uncertain Fixed Gains}
Let $\ell_{\rm PL}\in\mathcal I$ denote any receiver's loss relative to the nominal link, independently for each receiver, with $r_{\rm src}=0.73$ fixed. Define the normalized activation duration ${ \mathcal D_{\rm A}}(\ell_{\rm PL})=t_{i,{\rm A}}/\tau_i^{\mathrm{dio}}$ from \eqref{eq:nlactloss} and the limiting normalized reset duration ${ \mathcal D_{\rm R}}(\ell_{\rm PL})$ from \eqref{eq:nlresetloss} with $y_{i,{\rm w}}=y_{i,{\rm w}}^\star$. For $\mathrm{op}\in\{{\rm A},{\rm R}\}$, write ${ \mathcal D_{\mathrm{op}}}^{-}=\inf_{\ell_{\rm PL}\in\mathcal I}{ \mathcal D_{\mathrm{op}}}(\ell_{\rm PL})$ and ${ \mathcal D_{\mathrm{op}}}^{+}=\sup_{\ell_{\rm PL}\in\mathcal I}{ \mathcal D_{\mathrm{op}}}(\ell_{\rm PL})$. If the hold equilibrium lies strictly between the local thresholds throughout the interval, then a common schedule can select the fast class if
\begin{equation}\label{eq:commonfast}
\chi_{\mathrm{dio}}>{ \mathcal D_{\rm A}}^{+}/{ \mathcal D_{\rm A}}^{-}.
\end{equation}
Indeed, a high dwell between $\tau_{\rm fast}^{\mathrm{dio}}{ \mathcal D_{\rm A}}^{+}$ and $\tau_{\rm slow}^{\mathrm{dio}}{ \mathcal D_{\rm A}}^{-}$ activates only the fast class. For the slow class, a sufficient condition is
\begin{equation}\label{eq:commonslow}
\chi_{\mathrm{dio}}>{ \mathcal D_{\rm R}}^{+}/{ \mathcal D_{\rm R}}^{-}.
\end{equation}
Choose a high dwell long enough to activate both classes. Uniform convergence to the high equilibrium on the compact gain interval follows from the strictly negative state derivative bounded away from zero for this circuit. The strict reset inequality therefore persists for sufficiently long finite high dwells. A reset duration between the largest fast-class and smallest slow-class reset times then selects the slow class. The high dwell may be increased further so that the reset is shorter than the high dwell, allowing the preparation power budget to be met. In both cases, a common hold level preserves the resulting states.

For the circuit in Fig.~\ref{fig:pathlosswake}, with thresholds equal to 0.9 and 0.25 of each local high equilibrium, Table~\ref{tab:commonwake} reports numerical estimates of the two duration ratios. The gain intervals are centered at the nominal link, and the two receivers' gains may vary independently within them. Across the 20~dB interval, the normalized activation duration ranges from 1.29 to 1.34 and the limiting reset duration from 0.82 to 1.28. The hold-equilibrium fraction at $T=1$ ranges from 0.58 to 0.68. Both ratios are below 2 at the sampled gains. For normalized intrinsic times 0.5 and 1, a common high dwell of 1 followed by unit hold selects the fast class; a high dwell of 4 followed by zero drive for 0.72 and unit hold selects the slow class. The corresponding sampled reset window is approximately $(0.64,0.82)$. These schedules do not require transmitter knowledge of individual link gains.

\begin{table}[!t]
\centering
\caption{Estimated duration ratios for common-schedule class selection with locally calibrated thresholds. Both duration ratios are dimensionless.}\label{tab:commonwake}
\begin{tabular}{lcc}\toprule
Gain interval & ${ \mathcal D_{\rm A}}^{+}/{ \mathcal D_{\rm A}}^{-}$ & ${ \mathcal D_{\rm R}}^{+}/{ \mathcal D_{\rm R}}^{-}$\\\midrule
$[-5,5]$ dB & 1.02 & 1.27\\
$[-10,10]$ dB & 1.04 & 1.56\\
$[-10,10]$ dB, error case$^\dagger$ & 1.93 & 1.82\\\bottomrule
\end{tabular}
\par\footnotesize $^\dagger$ Voltage-reference error $\pm1$ dB, activation fraction 0.8.
\end{table}

\subsubsection{Threshold Calibration and Reference Error}
A passive implementation requires a local reference for the high equilibrium, for example a per-deployment calibration with a stored threshold setting for a fixed link. An adaptive peak-hold reference would require a separate settling and tracking analysis. During a training preamble, the activation logic would have to be inhibited or reset before addressing. The analysis treats the local threshold reference as an available circuit parameter. To quantify reference accuracy, let the estimated high equilibrium be $\widehat y_{i,{\rm w}}^\star=y_{i,{\rm w}}^\star 10^{\delta_i/20}$, where $\delta_i$ is a voltage-reference error in dB, not an RF-power estimation error. The same reference error scales both thresholds at a given receiver. With the original activation fraction 0.9, a positive error of 1~dB produces an activation threshold above the true high equilibrium. The threshold design cannot therefore tolerate the full $\pm1$~dB reference uncertainty. Reducing the activation fraction to 0.8 while retaining the reset fraction 0.25 yields activation and reset fractions in $[0.71,0.90]$ and $[0.22,0.28]$, respectively. Replacing the extrema in \eqref{eq:commonfast} and \eqref{eq:commonslow} by extrema over both loss and reference error gives the last row of Table~\ref{tab:commonwake}. For $\chi_{\mathrm{dio}}=2$, a high dwell of 0.67 followed by unit hold selects the fast class, and a high dwell of 4 followed by a zero-drive dwell of 0.72 and unit hold selects the slow class at the sampled operating points. The sampled activation window for the first schedule is approximately $(0.66,0.69)$ and the reset window for the second is $(0.69,0.76)$. An initial idle dwell equal to the high dwell minus the reset dwell restores unit mean power before hold. The timing margins at ratio 2 are narrow. Moreover, the maximum sampled hold fraction is 0.68, about 0.03 below the lowest activation fraction. A feasible hold therefore also requires reference and hold-level margins.

\subsubsection{Intrinsic Response-Time Tolerance}
Let $\delta_\tau\in[0,1)$ bound independent fractional deviations of intrinsic time constants from their nominal values, with the other circuit parameters fixed. Write $\chi_{\mathrm{dio}}$ for the nominal slow-to-fast ratio in this tolerance analysis. The smallest actual ratio is $\chi_{\mathrm{dio}}(1-\delta_\tau)/(1+\delta_\tau)$. Substitution in \eqref{eq:commonfast} and \eqref{eq:commonslow} gives the sufficient condition for both classes to be selectable,
\begin{equation}\label{eq:hardwaretol}
\chi_{\mathrm{dio}}>\frac{1+\delta_\tau}{1-\delta_\tau}\max\left\{\frac{{ \mathcal D_{\rm A}}^{+}}{{ \mathcal D_{\rm A}}^{-}},\frac{{ \mathcal D_{\rm R}}^{+}}{{ \mathcal D_{\rm R}}^{-}}\right\}.
\end{equation}
Here the duration extrema include the gain and reference uncertainty, and the common hold equilibrium must remain between the local thresholds. The last row of Table~\ref{tab:commonwake} yields estimated required ratios of 2.35 and 2.89 at tolerances of 10\% and 20\%, respectively. Without reference error, the corresponding ratios are 1.91 and 2.34.

For example, choose nominal intrinsic times of 0.25 and 1, allowing each to vary independently by 20\%, with the same 20~dB gain interval and $\pm1$~dB reference error. A high dwell of 0.47 followed by unit hold selects the fast class. The sampled activation window is approximately $(0.40,0.55)$. A high dwell of 5, a zero-drive dwell of 0.5, and unit hold select the slow class, with a sampled reset window of $(0.41,0.61)$. The initial idle durations of 0.47 and 4.5, respectively, preserve unit mean transmitted power. This larger nominal separation provides more timing margin than ratio 2. The tolerance model applies directly to capacitance variations at fixed load; load variations can also change equilibrium voltages and the dimensionless state equation. The numerical duration extrema are sampled estimates for the specified circuit, and hardware feasibility additionally depends on the minimum operating voltages and fixed-link calibration.

\section{Approximation Bounds and Asymptotic Selectivity for Asymmetric Rectifiers}\label{app:asymbounds}
The limiting powers in Proposition~\ref{prop:asymgeneralend} determine the endpoints of the period-dependent response. The bounds below quantify errors from waveform approximation, while the asymptotic coefficients determine the direction of approach to the endpoints and, hence, receiver preference.
\subsection{Approximation Bounds for Asymmetric Dynamics}
For two periodic driving voltages $u_i$ and $\widetilde u_i$, let $e_i^{\rm drv}=u_i-\widetilde u_i$ and $e_i^{\rm out}=v_i-\widetilde v_i$ denote the differences between the drives and their periodic responses. The piecewise-linear dependence on $u_i-v_i$ in \eqref{eq:asymode} gives $\dot e_i^{\rm out}=\lambda_i^{\rm a}(t)(e_i^{\rm drv}-e_i^{\rm out})$, with $1/\tau_{i,\max}\le\lambda_i^{\rm a}(t)\le1/\tau_{i,\min}$. The coefficient is the secant slope of the continuous two-rate drift as a function of the drive minus the state, with either one-sided slope at a coincident argument. Multiplication by $e_i^{\rm out}$ and integration over a period give $\avg{\lambda_i^{\rm a}(e_i^{\rm out})^2}=\avg{\lambda_i^{\rm a}e_i^{\rm out}e_i^{\rm drv}}$. The weighted Cauchy--Schwarz inequality therefore yields
\begin{equation}\label{eq:asymL2}
\sqrt{\avg{(e_i^{\rm out})^2}}\le\sqrt{\frac{\tau_{i,\max}}{\tau_{i,\min}}}\sqrt{\avg{(e_i^{\rm drv})^2}}.
\end{equation}
The factor is 1 for equal time constants and increases with the degree of asymmetry. For strongly asymmetric dynamics, a given drive approximation can therefore yield a larger output error. Combining \eqref{eq:asymL2} with the voltage bound $g_{i,\max}$ in Theorem~\ref{thm:approx} gives an asymmetric extension of \eqref{eq:err}: its right-hand side is multiplied by $\sqrt{\tau_{i,\max}/\tau_{i,\min}}$. Thus finite-level and peak-feasible multitone approximations converge in load power for fixed positive time constants.

For a driving voltage with a square-integrable weak derivative, the tracking error satisfies $\frac{d}{dt}(v_i-u_i)=-(v_i-u_i)/\tau_{i,\rm act}(t)-\dot u_i$. Multiplying by $v_i-u_i$ and averaging gives $\avg{(v_i-u_i)^2/\tau_{i,\rm act}(t)}=-\avg{(v_i-u_i)\dot u_i}$. Consequently,
\begin{equation}\label{eq:asymtrack}
\sqrt{\avg{(v_i-u_i)^2}}\le\tau_{i,\max}\sqrt{\avg{\dot u_i^2}}.
\end{equation}
For bounded drive and response voltages with absolute values no larger than $g_{i,\max}$, the absolute difference between dynamic and static load powers is at most $2g_{i,\max}\tau_{i,\max}\sqrt{\avg{\dot u_i^2}}/R_{L,i}$. The bound justifies the memoryless approximation for sufficiently slow, smooth modulation even when charging and discharging rates differ. Unlike the symmetric bound, the power error can have either sign.

The same secant-slope relation gives an $L^1$ bound. Almost everywhere, $d|e_i^{\rm out}|/dt\le |e_i^{\rm drv}|/\tau_{i,\min}-|e_i^{\rm out}|/\tau_{i,\max}$. Averaging over a period yields
\begin{equation}\label{eq:asymL1}
\avg{|e_i^{\rm out}|}\le\frac{\tau_{i,\max}}{\tau_{i,\min}}\avg{|e_i^{\rm drv}|}.
\end{equation}
For bounded driving voltages this also bounds load-power errors through $|v_i^2-\widetilde v_i^2|\le 2g_{i,\max}|v_i-\widetilde v_i|$.

For arbitrary periodic excitation, define the total voltage rise $\mathcal V_{i,+}=\int_0^P(\dot v_i)_+dt$. Periodicity makes the total voltage fall equal to $\mathcal V_{i,+}$. Integrating $u_i=v_i+\tau_{i,\rm act}\dot v_i$ gives
\begin{equation}\label{eq:asymmeanany}
\avg{v_i}=\avg{u_i}+(\tau_{i,\downarrow}-\tau_{i,\uparrow})\mathcal V_{i,+}/P.
\end{equation}
Asymmetric receivers can differ in both mean voltage and voltage variance. Slower discharge than charge increases the mean voltage above the mean drive because upward excursions are retained for longer.

\subsection{Short- and Long-Period Expansions}
In this subsection, the receiver index is suppressed, so $H$, $R_L$, $\mathfrak e$, and $\Lambda$ denote the corresponding quantities for one receiver. Set $\ell_{\rm H}=d_{\rm on}/\tau_\uparrow$, $\ell_{\rm L}=(1-d_{\rm on})/\tau_\downarrow$, and $q_{\rm sw}=\ell_{\rm H}\ell_{\rm L}/(\ell_{\rm H}+\ell_{\rm L})$, all in s$^{-1}$. The excursion factor in \eqref{eq:asympeak}--\eqref{eq:asymtrough} can be written as
\begin{equation}\label{eq:asymcoth}
\frac{\Delta v}{\Delta}=\frac{2}{\coth(\ell_{\rm H}P/2)+\coth(\ell_{\rm L}P/2)}.
\end{equation}
Both $P\coth(\ell_{\rm H}P/2)$ and $P\coth(\ell_{\rm L}P/2)$ strictly increase with $P$. Therefore the mean-voltage correction in \eqref{eq:asymmeanany} decreases in magnitude with period. For faster charging than discharging, the mean voltage decreases strictly with period, and the slower of two proportionally scaled receivers has the higher mean voltage. The load-power ordering can differ because the faster receiver can have larger voltage variance.

The competing mean-voltage and variance contributions determine the leading power corrections at both period extremes. Expanding the exact two-level formula gives
\begin{align}
R_LH(P)&=\mathfrak e^2+B_{\rm short}P^2+O(P^4),\label{eq:asymshortexp}\\
B_{\rm short}&=\frac{\Delta^2 q_{\rm sw}^2-2\ell_{\rm H}\ell_{\rm L}\mathfrak e(\mathfrak e-\avg{u})}{12},\nonumber\\
R_LH(P)&=\avg{u^2}+B_{\rm long}/P+O(e^{-\gamma_{\rm sw}P}/P),\label{eq:asymlongexp}\\
B_{\rm long}&=\frac{\Delta}{2}[\tau_\downarrow(u_H+3u_L)\nonumber\\
&\hspace{20mm}-\tau_\uparrow(3u_H+u_L)],\nonumber
\end{align}
where $\gamma_{\rm sw}=\min\{\ell_{\rm H},\ell_{\rm L}\}>0$. Here $B_{\rm short}$ and $B_{\rm long}$ have units V$^2$/s$^2$ and V$^2$s, respectively. The short expansion follows by expanding \eqref{eq:asymcoth} as $q_{\rm sw}P(1-\ell_{\rm H}\ell_{\rm L}P^2/12)+O(P^5)$ and using the mean correction and the leading triangular voltage ripple, whose variance is $(\Delta q_{\rm sw}P)^2/12$. The exact power formula is even and analytic near $P=0$ after continuous extension to $P=0$. For the long expansion, both exponential factors vanish, the excursion approaches $\Delta$, and the midpoint approaches $(u_H+u_L)/2$ in \eqref{eq:asymcompact}.

For $u_L=0$, $B_{\rm short}=(u_H q_{\rm sw})^2[1-2d_{\rm on}(\Lambda-1)]/12$. For otherwise identical receivers with proportionally scaled time constants, the fast-minus-slow gap has short-period leading term $B_{\rm short}P^2(1-r_\tau^{-2})/R_L$ and long-period leading term $-(r_\tau-1)B_{\rm long}/(PR_L)$, with coefficients evaluated for the faster receiver. The short- and long-period sign thresholds in $\Lambda=\tau_\downarrow/\tau_\uparrow$ are $1+1/(2d_{\rm on})$ and $3$, respectively. For half duty they are 2 and 3, so any ratio strictly between these values favors the slower receiver at sufficiently short periods and the faster receiver at sufficiently long periods. A negative $B_{\rm short}$ favors the slow receiver at short periods, and a positive $B_{\rm long}$ favors it at long periods. At a zero coefficient, higher-order terms must be considered. For nonzero lower voltage the long threshold is $(3u_H+u_L)/(u_H+3u_L)$.

For a fixed finite-level phase profile, the long-period power correction in the two-rate model also has an explicit form. Let $\Delta u_\ell=u_\ell-u_{\ell-1}$ denote its successive voltage jumps, with cyclic indexing, and let $\tau_{\ell,\rm jump}$ be the charging or discharging time constant according to the sign of the jump. If $\mathcal S_{u,+}$ denotes the sum of the positive increments of $u_\ell^2$, then
\begin{align}\label{eq:asymmultilong}
 R_LH&=\avg{u^2}+(\tau_\downarrow-\tau_\uparrow)\mathcal S_{u,+}/P\nonumber\\
 &\quad-\frac{1}{2P}\sum_\ell\tau_{\ell,\rm jump}(\Delta u_\ell)^2+o(P^{-1}).
\end{align}
All dwell fractions are fixed and positive, and a zero jump contributes zero regardless of the chosen time constant. The expansion follows from \eqref{eq:dwellintegral} by taking the initial voltage of each dwell to its previous equilibrium, with exponentially small error. The same calculation for a twice continuously differentiable periodic phase profile gives the correction $(\tau_\downarrow-\tau_\uparrow)\mathcal S_{u,+}/P$, where now $\mathcal S_{u,+}$ is the total positive variation of $u^2$ over a period. To see this, the approximate state is $u-\tau_{\rm sign}\dot u$, with $\tau_{\rm sign}$ selected by the sign of $\dot u$. Its derivative differs from the two-rate equation by $O(P^{-2})$ almost everywhere, including the junctions between rising and falling phases, because the correction is continuous at zero slope. Contraction bounds the periodic state error by $O(P^{-2})$. Squaring this state and averaging gives the stated correction.

For example, consider half-duty excitation at normalized driving levels 0 and 1, unit normalized load resistance, and charging and discharging time constants 1 and 2.5 at the faster receiver. The slower receiver has both time constants multiplied by 10. This passive affine example uses normalized input levels 0 and 2 and unit mean input power. The fast-minus-slow gap in \eqref{eq:asymcompact} is $-2.26\times10^{-2}$ at $P=10$ and $1.07\times10^{-2}$ at $P=100$. The distinct short- and long-period thresholds explain the change in ordering at a fixed power distribution.

\subsection{Time Ordering at Short Periods}
The leading rapid-switching voltage depends only on the distribution of the driving levels. To determine when their order becomes relevant, we retain the first period-dependent correction to the averaged state. Consider a scalar state $\mathfrak b$ satisfying $\tau_{\rm ref}\dot{\mathfrak b}=\mathcal F_{\rm ph}(\mathfrak b,s)$, where $\tau_{\rm ref}>0$ is a reference time, $s=t/P$ is the unit-period phase, and the averaged state equation has a root $\mathfrak b_{\rm r}$. Assume a bounded invariant state interval, bounded drift, and that $\partial_{\mathfrak b}\mathcal F_{\rm ph}$ is bounded above by a strictly negative constant and that $\mathcal F_{\rm ph}$ has a uniform second-order Taylor remainder near $\mathfrak b_{\rm r}$. This holds for the smooth diode model at bounded drive and for finite-level two-rate excitation provided no driving level equals its rapid-limit voltage. Define $\mathcal Z_{\rm ph}(s)$ as the zero-mean periodic antiderivative of $\mathcal F_{\rm ph}(\mathfrak b_{\rm r},s)$.
\begin{proposition}[Short-period time-ordering coefficient]\label{prop:timeordering}
With $\varepsilon_P=P/\tau_{\rm ref}$, the periodic state satisfies
\begin{align}
 \mathfrak b(s)&=\mathfrak b_{\rm r}+\varepsilon_P[\mathcal Z_{\rm ph}(s)+\mathfrak b_{\rm lin}]+O(\varepsilon_P^2),\label{eq:rapidfirst}\\
 \mathfrak b_{\rm lin}&=-\frac{\int_0^1\partial_{\mathfrak b}\mathcal F_{\rm ph}(\mathfrak b_{\rm r},s)\mathcal Z_{\rm ph}(s)ds}{\int_0^1\partial_{\mathfrak b}\mathcal F_{\rm ph}(\mathfrak b_{\rm r},s)ds}.\label{eq:rapidcoef}
\end{align}
The coefficient changes sign under time reversal and vanishes for time-symmetric profiles or a drift derivative constant in phase. For two receivers with identical static response and proportionally scaled response times, and equal load-power scaling, a nonzero $\mathfrak b_{\rm r}\mathfrak b_{\rm lin}$ makes a waveform and its reverse favor opposite receivers at sufficiently short periods.
\end{proposition}
\begin{proof}
The bounded drift and strictly decreasing averaged state equation give an $O(\varepsilon_P)$ state oscillation and displacement from the averaged root, as in Proposition~\ref{prop:asymgeneralend}. Integrating the phase equation gives $\mathfrak b(s)-\mathfrak b(0)=\varepsilon_P[\mathcal Z_{\rm ph}(s)-\mathcal Z_{\rm ph}(0)]+O(\varepsilon_P^2)$. The mean of the state equation vanishes, so its Taylor expansion determines the mean displacement as $\varepsilon_P \mathfrak b_{\rm lin}+O(\varepsilon_P^2)$. Thus $\avg{\mathfrak b^2}=\mathfrak b_{\rm r}^2+2\varepsilon_P \mathfrak b_{\rm r}\mathfrak b_{\rm lin}+O(\varepsilon_P^2)$. Reversing the phase profile changes $\mathcal Z_{\rm ph}(s)$ to $-\mathcal Z_{\rm ph}(-s)$ and changes the sign of $\mathfrak b_{\rm lin}$. A time-symmetric profile has $\mathfrak b_{\rm lin}=0$, since the antiderivative is odd about a symmetry point and the drift derivative is even. The coefficient also vanishes when the drift derivative with respect to the state is constant in phase, as in the symmetric linear model.
\end{proof}
For the nonlinear diode model, consider the normalized parameters $r_{\rm src}=0.73$, $a_{\rm src}=16.2$, $\varrho=1$, and intrinsic diode time constants 0.1 and 1. The profile visits power levels 2, 1, and 0 for fractions $1/4$, $1/2$, and $1/4$ of the period. At $P=0.005$, the normalized fast-minus-slow load-power gaps are approximately $-1.13\times10^{-2}$ for this profile and $1.16\times10^{-2}$ for its time reverse. Equation~\eqref{eq:rapidcoef} predicts opposite leading gaps of magnitude $1.14\times10^{-2}$. The two waveforms have identical power distributions and period. The example illustrates a sign change in the carrier-averaged model. With the 10~$\mu$s reference time, $P=0.005$ corresponds to 50~ns; its physical realization requires a carrier well above the 20~MHz modulation rate and suitably band-limited transitions.

\section{Global Power Bounds for Asymmetric Rectifiers}\label{app:globaltwo}
The exact binary responses of Section~\ref{sec:exactharvest} characterize one contiguous pulse. This appendix identifies conditions under which that pulse is optimal among all arrangements with the same duty fraction, and evaluates the individual extrema for unrestricted periods. The optimization is over the specified power levels or profiles without a modulation bandwidth constraint. For physical interpretation, the load-power consistency conditions of Section~\ref{sec:common} must hold for the optimizing constructions. The sufficient uniform bound $\operatorname*{ess\,sup}_t u_i^2/R_{L,i}\le x_i$ guarantees this for the two-rate model. If passivity imposes an additional restriction on admissible profiles, the upper and lower bounds remain valid but attainment may change.

The single upper-level pulse also maximizes the attainable periodic peak among all two-level profiles with the same total high and low dwell times at fixed $P$, and minimizes the attainable trough. To prove this, normalize the voltage to $[0,1]$ by subtracting $u_{i,L}$ and dividing by $\Delta_i$. A high dwell maps a normalized voltage $\bar v$ to $1-\delta_{\rm hi}+\delta_{\rm hi}\bar v$, and a low dwell maps it to $\delta_{\rm lo}\bar v$, where $\delta_{\rm hi}$ and $\delta_{\rm lo}$ are the respective dimensionless exponential factors in $(0,1]$. Applying the low dwell before the high dwell gives a normalized voltage larger by $(1-\delta_{\rm hi})(1-\delta_{\rm lo})$ than the reverse order. All subsequent dwell maps are increasing. For a peak at the end of a period, moving every high dwell after every low dwell can therefore only increase the period-map output for the same initial state. The resulting map is $\bar v\mapsto1-\delta_{i,H}+\delta_{i,H}\delta_{i,L}\bar v$. The periodic peak of any split-pulse profile must be no greater than its fixed point, which is \eqref{eq:asympeak} in voltage units. Reversing the order yields the trough bound in \eqref{eq:asymtrough}. Approximation of measurable binary profiles in $L^1$, together with continuous dependence of the contractive period map on the drive, extends the bounds to arbitrary measurable two-level profiles. This result concerns peak and trough voltages, not the average-power gap between receivers.

\subsection{Power Bounds Over Two-Level Pulse Arrangements}
The peak bounds above can also determine the optimal pulse arrangement for average load power under specific rate conditions. Fix the two driving levels, duty cycle, and period. Define the normalized voltage coordinate $\zeta_{\rm cr}=(v_i-u_{i,L})/\Delta_i$, and let $n_i^{\rm cross}(\zeta_{\rm cr})$ count upward crossings of that level in one period of a finite binary pulse train. Periodicity gives the same number of downward crossings almost everywhere. The time spent in a voltage interval $d\zeta_{\rm cr}$ is $\tau_{i,\uparrow}n_i^{\rm cross}(\zeta_{\rm cr})d\zeta_{\rm cr}/(1-\zeta_{\rm cr})$ on the rising segments and $\tau_{i,\downarrow}n_i^{\rm cross}(\zeta_{\rm cr})d\zeta_{\rm cr}/\zeta_{\rm cr}$ on the falling segments. Define the rate $k_i^{\rm bin}=d_{\rm on}/\tau_{i,\uparrow}+(1-d_{\rm on})/\tau_{i,\downarrow}$ (s$^{-1}$) and the dimensionless probability measure
\begin{equation}\label{eq:crossmeasure}
 d\mathsf M_i(\zeta_{\rm cr})=\frac{n_i^{\rm cross}(\zeta_{\rm cr})}{Pk_i^{\rm bin}\zeta_{\rm cr}(1-\zeta_{\rm cr})}\,d\zeta_{\rm cr}.
\end{equation}
The high and low dwell-time constraints imply that $\int d\mathsf M_i=1$ and $\int \zeta_{\rm cr}\,d\mathsf M_i=m_i^{\rm bin}$, where $m_i^{\rm bin}=d_{\rm on}/(\tau_{i,\uparrow} k_i^{\rm bin})$. The mean of this measure is determined solely by the duty cycle and the two time constants. With the time weight $w_i^{\rm bin}(\zeta_{\rm cr})=\tau_{i,\downarrow}+(\tau_{i,\uparrow}-\tau_{i,\downarrow})\zeta_{\rm cr}$ (s), define
\begin{align}
 { \mathcal K_i^{\rm bin}}(\zeta_{\rm cr})&=w_i^{\rm bin}(\zeta_{\rm cr})(u_{i,L}+\Delta_i \zeta_{\rm cr})^2,\label{eq:bincubic}\\
 R_{L,i}H_i&=k_i^{\rm bin}\int { \mathcal K_i^{\rm bin}}(\zeta_{\rm cr})\,d\mathsf M_i(\zeta_{\rm cr}).\label{eq:binpowermeasure}
\end{align}
Equation~\eqref{eq:binpowermeasure} follows by integrating the squared voltage separately over all rising and falling segments. The cubic ${ \mathcal K_i^{\rm bin}}$ has units V$^2$s, and the right-hand side of \eqref{eq:binpowermeasure} has units V$^2$.

The crossing measure has a fixed mean under the duty constraint, so the curvature of the weighted squared voltage determines whether wider voltage excursions increase or decrease average power.
\begin{proposition}\label{prop:binaryarrangement}
Let $u_{i,H}>u_{i,L}\ge0$ and $0<d_{\rm on}<1$. At fixed $P$, if ${ \mathcal K_i^{\rm bin}}$ is convex on the normalized voltage range of the single-pulse waveform, one contiguous high pulse maximizes $H_i$ over all measurable two-level profiles with the prescribed duty cycle. The infimum is $(u_{i,L}+\Delta_i m_i^{\rm bin})^2/R_{L,i}$, approached by arbitrarily rapid periodic repetitions. If ${ \mathcal K_i^{\rm bin}}$ is concave on that range, the single pulse minimizes $H_i$ and rapid repetitions approach the supremum.
\end{proposition}
\begin{proof}
Let $[z_{i,-}^{\rm sp},z_{i,+}^{\rm sp}]$ be the single-pulse voltage range and $[z_{i,-}^{\rm alt},z_{i,+}^{\rm alt}]$ the range of another finite pulse train, both normalized as above. The peak and trough bounds give inclusion of the latter interval in the former. The single pulse crosses each interior level once in each direction, whereas the alternative crosses every interior level of its own range at least once. Thus the difference of their probability densities in \eqref{eq:crossmeasure} is nonnegative outside the alternative range and nonpositive inside it. Both measures have the same mass and mean. For a convex ${ \mathcal K_i^{\rm bin}}$, subtract the affine secant through its values at $z_{i,-}^{\rm alt}$ and $z_{i,+}^{\rm alt}$. The residual is nonpositive inside this interval and nonnegative outside it within the single-pulse range. Its integral against the difference of the measures is therefore nonnegative. The affine part integrates to zero against that difference. Equation~\eqref{eq:binpowermeasure} gives the claimed maximum. Jensen's inequality gives the lower bound $k_i^{\rm bin}{ \mathcal K_i^{\rm bin}}(m_i^{\rm bin})/R_{L,i}$, which equals the stated infimum since $k_i^{\rm bin}w_i^{\rm bin}(m_i^{\rm bin})=1$. Repeating the binary waveform with subperiod $P/J_{\rm rep}$ for integers $J_{\rm rep}\to\infty$ approaches this limit. Applying the same argument to $-{ \mathcal K_i^{\rm bin}}$ gives the concave case. Finite pulse trains with the prescribed duty cycle approximate measurable binary profiles in $L^1$. The contraction and continuous dependence of the periodic solution on the drive extend the bounds to the latter profiles.
\end{proof}

The curvature condition is explicit because
\begin{align}\label{eq:bincurvature}
 ({ \mathcal K_i^{\rm bin}})''(\zeta_{\rm cr})=2\Delta_i^2\tau_{i,\downarrow}
 +2\Delta_i(\tau_{i,\uparrow}-\tau_{i,\downarrow})\nonumber\\
 \hspace{25mm}\times(2u_{i,L}+3\Delta_i \zeta_{\rm cr}).
\end{align}
Convexity holds on $[0,1]$ whenever $\tau_{i,\uparrow}\ge\tau_{i,\downarrow}$. For faster charging, let $r_i^{\rm bin}=\tau_{i,\uparrow}/\tau_{i,\downarrow}<1$. A sufficient condition for convexity on $[0,1]$ is $r_i^{\rm bin}\ge1-\Delta_i/(2u_{i,L}+3\Delta_i)$. If $u_{i,L}>0$, concavity on $[0,1]$ holds when $r_i^{\rm bin}\le1-\Delta_i/(2u_{i,L})$, provided this bound is positive. Sharper conditions at fixed period follow by evaluating \eqref{eq:bincurvature} at the appropriate endpoint of the single-pulse range. In particular, the symmetric case gives a convex quadratic and hence recovers contiguous-pulse optimality for individual receiver power among binary profiles.

For a single pulse, increasing $P$ expands its voltage range. Its density in \eqref{eq:crossmeasure} is proportional to $1/[\zeta_{\rm cr}(1-\zeta_{\rm cr})]$ on that range, with coefficient inversely proportional to $P$. The same secant argument used in Proposition~\ref{prop:binaryarrangement} shows that its power increases with $P$ when the cubic is convex throughout $[0,1]$ and decreases when it is concave. The monotonicity is strict for strict curvature. For receivers with identical voltage levels and load resistances whose pairs of time constants are proportional, reducing both time constants by a common factor has the same effect as increasing $P$ by the reciprocal factor. This gives a sufficient condition for faster- or slower-receiver preference under finite-amplitude binary excitation. Optimality for individual powers alone, however, cannot determine the pulse arrangement that maximizes a signed difference of powers.

\subsection{Binary Power Bounds Over Unrestricted Periods}
When that curvature changes sign, a single pulse and uniform rapid switching may both be suboptimal. Optimizing the crossing measure at its fixed mean allows the exact unrestricted-period extrema to be characterized. Let $\operatorname{conv} { \mathcal K_i^{\rm bin}}$ and $\operatorname{conc} { \mathcal K_i^{\rm bin}}$ denote the greatest convex minorant and least concave majorant of the cubic on $[0,1]$, respectively.
\begin{proposition}\label{prop:binaryenvelope}
For the two driving levels and prescribed duty cycle of Proposition~\ref{prop:binaryarrangement}, the infimum and supremum over binary profiles and unrestricted periods, without a bandwidth constraint, are
\begin{align}
 H_{i,\inf}^{\rm bin}&=\frac{k_i^{\rm bin}}{R_{L,i}}(\operatorname{conv} { \mathcal K_i^{\rm bin}})(m_i^{\rm bin}),\label{eq:bininf}\\
 H_{i,\sup}^{\rm bin}&=\frac{k_i^{\rm bin}}{R_{L,i}}(\operatorname{conc} { \mathcal K_i^{\rm bin}})(m_i^{\rm bin}).\label{eq:binsup}
\end{align}
\end{proposition}
\begin{proof}
Equation~\eqref{eq:binpowermeasure} and the fixed mean of $\mathsf M_i$ give the bounds by Jensen's inequality applied to the two envelopes. To approach either bound, represent its value at $m_i^{\rm bin}$ by a convex combination of the cubic at at most two voltage coordinates $z_{\ell_{\rm mix}}^{\rm mix}\in[0,1]$, with weights $p_{\ell_{\rm mix}}^{\rm mix}\ge0$ of sum 1 and weighted mean $m_i^{\rm bin}$. Here $\ell_{\rm mix}$ indexes the mixture components. Assign each component a physical fraction $p_{\ell_{\rm mix}}^{\rm mix}w_i^{\rm bin}(z_{\ell_{\rm mix}}^{\rm mix})/w_i^{\rm bin}(m_i^{\rm bin})$ of a long period and a local high-level duty cycle $\tau_{i,\uparrow}z_{\ell_{\rm mix}}^{\rm mix}/w_i^{\rm bin}(z_{\ell_{\rm mix}}^{\rm mix})$. These fractions sum to 1 and their duty-cycle-weighted sum equals $d_{\rm on}$. Within each fraction, repeat the two-level waveform with a small subperiod to approach the constant voltage $u_{i,L}+\Delta_i z_{\ell_{\rm mix}}^{\rm mix}$, using the rapid-switching limit in Proposition~\ref{prop:asymgeneralend}. The endpoint coordinates correspond to constant low and high drives. Increasing the length of the full period makes the contribution of transitions between the fractions vanish by \eqref{eq:asymcontract}. The limiting power is $k_i^{\rm bin}\sum_{\ell_{\rm mix}} p_{\ell_{\rm mix}}^{\rm mix}{ \mathcal K_i^{\rm bin}}(z_{\ell_{\rm mix}}^{\rm mix})/R_{L,i}$, which attains the desired envelope value in the limit.
\end{proof}

Both envelopes admit closed-form expressions. If $\tau_{i,\uparrow}\ge\tau_{i,\downarrow}$, the convex minorant is the cubic itself and the concave majorant is its endpoint chord. Otherwise, define
\begin{equation}\label{eq:bintangency}
 s_i^{\rm bin}=\frac{\tau_{i,\downarrow}}{2(\tau_{i,\downarrow}-\tau_{i,\uparrow})}-\frac{u_{i,L}}{\Delta_i}.
\end{equation}
Let $z_{i,+}^{\rm tan}=\min\{1,\max\{0,s_i^{\rm bin}\}\}$ and $z_{i,-}^{\rm tan}=\min\{1,\max\{0,s_i^{\rm bin}-1/2\}\}$. For $\zeta_{\rm cr}<z_{i,+}^{\rm tan}$ the concave majorant equals
\begin{equation*}
{ \mathcal K_i^{\rm bin}}(0)+\frac{\zeta_{\rm cr}}{z_{i,+}^{\rm tan}}[{ \mathcal K_i^{\rm bin}}(z_{i,+}^{\rm tan})-{ \mathcal K_i^{\rm bin}}(0)],
\end{equation*}
and equals ${ \mathcal K_i^{\rm bin}}(\zeta_{\rm cr})$ otherwise. For $\zeta_{\rm cr}>z_{i,-}^{\rm tan}$ the convex minorant equals
\begin{equation*}
{ \mathcal K_i^{\rm bin}}(1)-\frac{1-\zeta_{\rm cr}}{1-z_{i,-}^{\rm tan}}[{ \mathcal K_i^{\rm bin}}(1)-{ \mathcal K_i^{\rm bin}}(z_{i,-}^{\rm tan})],
\end{equation*}
and equals ${ \mathcal K_i^{\rm bin}}(\zeta_{\rm cr})$ otherwise. The chord branch is absent when its length is zero. To verify these expressions, write the cubic as a polynomial with quadratic and cubic coefficients $A_{i,2}^{\rm bin}=\tau_{i,\downarrow}\Delta_i^2+2(\tau_{i,\uparrow}-\tau_{i,\downarrow})u_{i,L}\Delta_i$ and $A_{i,3}^{\rm bin}=(\tau_{i,\uparrow}-\tau_{i,\downarrow})\Delta_i^2<0$. Equating the derivative to the secant slope from 0 gives the nonzero tangency coordinate $-A_{i,2}^{\rm bin}/(2A_{i,3}^{\rm bin})=s_i^{\rm bin}$. The tangency to the chord ending at 1 gives $s_i^{\rm bin}-1/2$. On the chord intervals the difference between the cubic and its tangent chord is a cubic with a double root at the tangency coordinate and a simple root at the endpoint. Its sign gives the required majorization or minorization. When the tangency coordinate is outside $[0,1]$, the corresponding envelope is the full endpoint chord or the original cubic. The curvature in \eqref{eq:bincurvature} establishes convexity or concavity of the remaining portions. Since any convex minorant lies below the interpolating chord between two contact points, and any concave majorant lies above it, these envelopes are optimal.

For illustration, take normalized voltage levels 0 and 1, normalized load resistance 1, and normalized response times $\tau_{i,\uparrow}=0.2$ and $\tau_{i,\downarrow}=1$. The high-level duty cycle $1/6$ gives $m_i^{\rm bin}=1/2$. Equations~\eqref{eq:bininf} and \eqref{eq:binsup} give normalized load-power limits $5/32$ and $25/96$, respectively (approximately 0.16 and 0.26). The rapid-switching and slow-single-pulse limits are $1/4$ and $1/6$, respectively. Thus the supremum exceeds both simple limiting powers, and the infimum is below both. With unit mean received RF power and upper input power 6, this example admits a passive static map with upper voltage 1 and zero lower voltage. The invariant interval gives $H_i\le1$ for all periods. The rapid limit is 0.25 and the global maximum is 0.26, both below the unit RF budget. The construction uses two time scales and may require frequencies outside an imposed transmitter bandwidth. The envelope extrema are receiver-specific and cannot generally be attained simultaneously under common excitation.

\subsection{Individual Extrema Over Arbitrary Power Profiles}
The binary analysis leaves open whether intermediate input levels could improve the individual extrema. We therefore use the curvature of the static voltage response and the asymmetry of the dynamics to compare arbitrary profiles with their endpoint mixtures. Let $g_i$ be nonnegative and nondecreasing. For this subsection, take the binary endpoint powers $T_L=0$ and $T_H=M$, so that $u_{i,L}=g_i(0)$ and $u_{i,H}=g_i(x_iM)$. Define
\begin{equation}\label{eq:arballcurve}
\mathcal Q_{i,\rm a}(d)=\left[\frac{\Lambda_id u_{i,H}+(1-d)u_{i,L}}{\Lambda_id+1-d}\right]^2,
\end{equation}
where $d\in[0,1]$ is the local upper-level duty fraction.
\begin{proposition}[Individual power bounds for arbitrary profiles]\label{prop:arbitrarytwo}
If $g_i$ is convex and $\Lambda_i\ge1$, the exact extrema over arbitrary admissible power profiles and unrestricted periods are
\begin{align}
\inf_{P,T}H_i&=g_i(x_i)^2/R_{L,i},\label{eq:arballmin}\\
\sup_{P,T}H_i&=(\operatorname{conc}\mathcal Q_{i,\rm a})(1/M)/R_{L,i}.\label{eq:arballmax}
\end{align}
The minimum is attained by constant drive, and the supremum is the binary envelope in \eqref{eq:binsup} for duty $1/M$, which already has the closed-form cubic-envelope evaluation. Conversely, if $g_i$ is concave and $\Lambda_i\le1$, then
\begin{align}
\inf_{P,T}H_i&=\mathcal Q_{i,\rm a}(1/M)/R_{L,i},\label{eq:arballmin2}\\
\sup_{P,T}H_i&=(\operatorname{conc}[g_i(x_i T)^2])(1)/R_{L,i},\label{eq:arballmax2}
\end{align}
where the envelope in \eqref{eq:arballmax2} is taken over $T\in[0,M]$. The infimum is approached by rapid on-off switching, and the supremum by slow excitation at at most two power levels. For an affine voltage response with nonnegative intercept, the last supremum is simply $[u_{i,L}^2+(u_{i,H}^2-u_{i,L}^2)/M]/R_{L,i}$. For affine responses, both arbitrary-waveform extrema therefore admit closed-form evaluation for either direction of asymmetry.
\end{proposition}
\begin{proof}
Sample time uniformly in a period and condition on the state $v_i$. Integrating the derivative of an antiderivative of any continuous function of $v_i$ shows that the conditional mean drift is zero almost surely, as in Proposition~\ref{prop:individual}. Define $m_{\rm loc}=\mathbb{E}[T\mid v_i]$, the conditional mean input level, with $\mathbb{E}[m_{\rm loc}]=1$. At the sampled voltage the conditional input distribution therefore has zero mean drift. For $\Lambda_i\ge1$ the two-rate drift is convex and nondecreasing as a function of driving voltage. Composition with convex $g_i$ makes the drift convex in the power-profile level. Its average is zero at a local equilibrium. Jensen's inequality and the endpoint chord bound therefore place that equilibrium between $g_i(x_i m_{\rm loc})$ and the rapid binary voltage of \eqref{eq:arballcurve} with $d=m_{\rm loc}/M$. Squaring and averaging preserves this ordering because the voltages are nonnegative. The lower curve $g_i(x_i m_{\rm loc})^2$ is convex, and the upper curve is bounded by its concave majorant. Constant drive attains the lower bound, and the binary mixture construction of Proposition~\ref{prop:individual} approaches the upper bound. For $\Lambda_i\le1$ and concave $g_i$, the drift is concave in the power-profile level and both local inequalities reverse. The rapid binary voltage is then nonnegative, increasing and convex in $d$, so its square is convex. The upper curve is bounded by its concave majorant and attained through slow mixtures of static equilibria. These arguments also cover the symmetric affine model. If the endpoint voltages coincide, monotonicity makes the drive constant. For $M=1$, only constant excitation is admissible.
\end{proof}

\section{Global Power Bounds for Nonlinear Diodes}\label{app:globaldiode}
\subsection{Binary Excitation and Fixed-Period Pulse Optimality}
The time-domain analysis can be extended beyond the two-rate approximation. Suppress the receiver index and write the carrier-averaged model as $\tau^{\mathrm{dio}}\dot y=\mathcal A(y,\vartheta_{\rm drv})$, as in Section~\ref{sec:nonlineartheory}. For binary drive, denote its right-hand sides at the high and low levels by ${ \mathcal A_{\rm H}^{\mathrm{dio}}}(y)$ and ${ \mathcal A_{\rm L}^{\mathrm{dio}}}(y)$, respectively. Assume both are continuously differentiable, strictly decreasing with slope bounded away from zero, and have ordered nonnegative equilibria $y_{\rm L}^\star<y_{\rm H}^\star$. These conditions hold for the prescribed-voltage model and the model with antenna-side resistance at distinct drive levels. On the intervening interval, ${ \mathcal A_{\rm H}^{\mathrm{dio}}}>0$ and ${ \mathcal A_{\rm L}^{\mathrm{dio}}}<0$. Define the local high-level fraction
\begin{equation}\label{eq:diodelocalduty}
 d_{\rm loc}(y)=\frac{-{ \mathcal A_{\rm L}^{\mathrm{dio}}}(y)}{{ \mathcal A_{\rm H}^{\mathrm{dio}}}(y)-{ \mathcal A_{\rm L}^{\mathrm{dio}}}(y)}.
\end{equation}
It increases strictly from 0 to 1 because the magnitude of the falling rate increases and the rising rate decreases with voltage. The inverse of $d_{\rm loc}$ is the equilibrium of the state equation averaged at duty $d\in[0,1]$. For prescribed terminal voltage this is $Y_{\rm loc}(d)$ in \eqref{eq:diodelocalcurve}. The corresponding normalized power is $\mathcal Q_{\mathrm{dio}}(d)$. For antenna-side excitation we evaluate the same curve using its scalar equilibrium equation. Proposition~\ref{prop:individual} gives the exact infimum and supremum as its convex minorant and concave majorant at $d_{\rm on}$. Physical load powers are obtained by multiplying by $(n_iV_T)^2/R_{L,i}$.
For a single high dwell followed by a single low dwell, the exact periodic trough $y_{\rm tr}$ and peak $y_{\rm pk}$ are determined by
\begin{align}
\int_{y_{\rm tr}}^{y_{\rm pk}}\frac{dy}{{ \mathcal A_{\rm H}^{\mathrm{dio}}}(y)}&=d_{\rm on}P/\tau^{\mathrm{dio}},\\
\int_{y_{\rm tr}}^{y_{\rm pk}}\frac{-dy}{{ \mathcal A_{\rm L}^{\mathrm{dio}}}(y)}&=(1-d_{\rm on})P/\tau^{\mathrm{dio}}.
\end{align}
The periodic average is then
\begin{equation}\label{eq:diodequadpower}
\avg{y^2}=\frac{\tau^{\mathrm{dio}}}{P}\int_{y_{\rm tr}}^{y_{\rm pk}} y^2\left[\frac{1}{{ \mathcal A_{\rm H}^{\mathrm{dio}}}(y)}-\frac{1}{{ \mathcal A_{\rm L}^{\mathrm{dio}}}(y)}\right]dy.
\end{equation}
These equations follow by separation of variables and specify a unique pair because the period map is contractive. The integrals can be evaluated by scalar quadrature.

At fixed period, a contiguous upper-level pulse maximizes the peak and minimizes the trough for this scalar model. On the invariant voltage interval, the high drift is nonnegative and decreasing, whereas the low drift is nonpositive and decreasing. Let $\Phi_{\rm H}^{t_{\rm dwell}}$ denote the flow for a high dwell of duration $t_{\rm dwell}\ge0$. Its derivative with respect to the initial state lies in $(0,1]$, and $\Phi_{\rm H}^{t_{\rm dwell}}(y)\ge y$. Therefore $(\Phi_{\rm H}^{t_{\rm dwell}})^\prime(y){ \mathcal A_{\rm L}^{\mathrm{dio}}}(y)\ge { \mathcal A_{\rm L}^{\mathrm{dio}}}(\Phi_{\rm H}^{t_{\rm dwell}}(y))$. Scalar comparison along a low dwell shows that applying a low dwell before a high dwell gives a state at least as large as applying the high dwell before the low dwell. Repeatedly exchanging adjacent dwells proves the peak bound by comparison of the resulting period maps, and reversing the exchange proves the trough bound. For a finite binary pulse train, let $n_{\mathrm{dio}}^{\rm cross}(y)$ count the upward crossings of voltage $y$. Its time-occupation density is $\tau^{\mathrm{dio}}n_{\mathrm{dio}}^{\rm cross}(y)[1/{ \mathcal A_{\rm H}^{\mathrm{dio}}}(y)-1/{ \mathcal A_{\rm L}^{\mathrm{dio}}}(y)]/P$. The occupation density of a single pulse minus that of any alternative is nonnegative outside the alternative's voltage interval and nonpositive inside it. Both measures have the same total mass and the same mean of $d_{\rm loc}$. Subtracting the affine secant through the endpoints of the alternative interval in the $d_{\rm loc}$ coordinate, as in Proposition~\ref{prop:binaryarrangement}, proves single-pulse power optimality when $\mathcal Q_{\mathrm{dio}}$ is convex on the single-pulse range, and minimality when it is concave. Rapid repetitions approach the opposite bound by Jensen's inequality. The $L^1$ approximation argument in Proposition~\ref{prop:binaryarrangement} extends these conclusions to measurable binary profiles. For the two-rate model, $d_{\rm loc}=\tau_{i,\uparrow}\zeta_{\rm cr}/w_i^{\rm bin}(\zeta_{\rm cr})$ using the weight in Appendix~\ref{app:globaltwo}. The curvature of the equilibrium squared voltage with respect to $d_{\rm loc}$ equals $(w_i^{\rm bin})^3({ \mathcal K_i^{\rm bin}})''/(\tau_{i,\uparrow}^2\tau_{i,\downarrow}^2)$ by the chain rule. The two curvature tests are therefore equivalent.

\subsection{Arbitrary-Profile Prescribed-Voltage Extrema}
The preceding pulse-arrangement result assumes two prescribed input levels. Since the Bessel drive is nonlinear in the incident power, intermediate levels may change the attainable load power. We extend the optimization to arbitrary peak-limited power profiles and identify the mixtures that approach each extremum.
\begin{proposition}[Arbitrary-profile prescribed-voltage extrema]\label{prop:arbitrarydiode}
For the prescribed-terminal-voltage diode with $G^{\mathrm{dio}}(T)=I_0(a_{\mathrm{dio}}\sqrt T)$ and $a_{\mathrm{dio}}>0$, the supremum of normalized load power over unrestricted periods and admissible profiles is the least concave majorant of the local binary equilibrium-power curve evaluated at duty $1/M$. The infimum is the greatest convex minorant of the static equilibrium-power curve evaluated at mean power 1. Binary rapid-switching mixtures attain the supremum in the limit, and slow mixtures of at most two static levels attain the infimum in the limit. For $M=1$, both are the constant-input power.
\end{proposition}
\begin{proof}
Under the prescribed excitation in \eqref{eq:constraints}, multiplying \eqref{eq:dode} by $e^y$ and averaging yields the exact identity
\begin{equation}\label{eq:diodemoment}
 \avg{\mathcal G_{\rm eq}(y)}=\avg{G^{\mathrm{dio}}(T)}.
\end{equation}
Here the average of $e^y\dot y$ vanishes by periodicity. The power series of $I_0(a_{\mathrm{dio}}\sqrt T)$ has nonnegative coefficients, so this function is convex on $[0,M]$. For $M>1$, set $G_{\rm L}^{\mathrm{dio}}=G^{\mathrm{dio}}(0)$ and $G_{\rm H}^{\mathrm{dio}}=G^{\mathrm{dio}}(M)$ in \eqref{eq:diodelocalcurve}. Convexity and unit mean give $\avg{G^{\mathrm{dio}}(T)}\le G_{\rm L}^{\mathrm{dio}}+(G_{\rm H}^{\mathrm{dio}}-G_{\rm L}^{\mathrm{dio}})/M$. The state lies between the two equilibrium voltages and, by \eqref{eq:diodemoment}, the mean of the coordinate $(\mathcal G_{\rm eq}(y)-G_{\rm L}^{\mathrm{dio}})/(G_{\rm H}^{\mathrm{dio}}-G_{\rm L}^{\mathrm{dio}})$ is at most $1/M$. The least concave majorant of the increasing curve $\mathcal Q_{\mathrm{dio}}$ is also nondecreasing, since the curve is increasing on each contact interval and its connecting chords have nonnegative slopes. Jensen's inequality therefore gives
\begin{equation}\label{eq:diodeglobalmax}
 \sup_{P,T}\avg{y^2}=(\operatorname{conc}\mathcal Q_{\mathrm{dio}})(1/M).
\end{equation}
For $M>1$, equality as a supremum follows from the binary construction in Proposition~\ref{prop:individual}, which uses levels 0 and $M$ with total duty $1/M$. When $M=1$, constant excitation is the only admissible profile and gives the same value. Thus binary excitation suffices for unrestricted-period individual power maximization in the prescribed-voltage nonlinear diode model, but it may require a mixture of distinct local switching duties. This result differs from fixed-period quadratic spectral optimality and does not characterize the fast--slow power gap or the optimum under a finite bandwidth. The rapid-switching and long-period constructions are mathematical limits of the carrier-averaged model.

For $M>1$, the unrestricted-period infimum over arbitrary profiles also has an exact characterization for prescribed terminal voltage. Write $p_{\rm eq}(y)=(G^{\mathrm{dio}})^{-1}(\mathcal G_{\rm eq}(y))$, where the inverse exists on the nondegenerate drive interval, and let ${ \mathcal S_{\rm stat}}(p)=[W_0(\varrho e^{\varrho}G^{\mathrm{dio}}(p))-\varrho]^2$ for $p\in[0,M]$. The variable $p$ is a dimensionless power-profile level. Regarding a uniformly sampled time in a period as random, the periodic state equation gives
\begin{equation*}
\mathbb{E}[G^{\mathrm{dio}}(T)\mid y]=\mathcal G_{\rm eq}(y).
\end{equation*}
Indeed, for any continuous test function $\varphi_{\rm test}(y)$, multiplying the state equation by $e^y\varphi_{\rm test}(y)$ and integrating gives the corresponding weighted moment identity, since $e^y\varphi_{\rm test}(y)\dot y$ is a total derivative. Conditional Jensen's inequality for the increasing convex function $G^{\mathrm{dio}}$ implies $\mathbb{E}[T\mid y]\le p_{\rm eq}(y)$. Consequently, $\avg{p_{\rm eq}(y)}\ge1$, and Jensen's inequality for the greatest convex minorant of the increasing static-power curve gives
\begin{equation}\label{eq:diodeglobalmin}
 \inf_{P,T}\avg{y^2}=(\operatorname{conv}{ \mathcal S_{\rm stat}})(1).
\end{equation}
Slow excitation at at most two static power levels with mean 1 attains this bound in the limit. The minorant is nondecreasing because the original curve is increasing and the chords between contact points have nonnegative slopes. Equations~\eqref{eq:diodeglobalmax} and \eqref{eq:diodeglobalmin} therefore characterize both individual-power extrema under arbitrary admissible prescribed-voltage profiles. For $M=1$ both reduce to the power at constant excitation. The two extrema may require different distributions or time scales. These extrema are subject to the prescribed terminal-voltage input constraint. The corresponding optimization at fixed accepted RF power and the joint receiver optimum are distinct problems.
\end{proof}

\section{Exact Joint Optima Under Common Excitation}\label{app:globaljoint}
The individual bounds in Appendices~\ref{app:globaltwo} and~\ref{app:globaldiode} give joint bounds when the receivers share a waveform. The following results characterize cases in which the individual extrema can be approached simultaneously, including receivers with different asymmetry ratios.
\subsection{Joint Binary Power Bounds and Exact Optima}
The individual envelopes bound the signed sum of powers, but simultaneous attainment is not guaranteed. A common mixture of local duties provides an achievable lower bound, allowing us to identify circumstances in which the joint optimum equals the separate bounds.
Fix two input levels with a prescribed upper-level fraction $d_{\rm on}\in(0,1)$. Let $J=\sum_i\omega_i H_i$, where $\omega_i$ are real dimensionless weights, and let $Q_i(d)$ denote the individual load power (W) at the equilibrium of the state equation averaged with local duty fraction $d$. For the two-rate model, $Q_i(d)$ is given by \eqref{eq:arballcurve} divided by $R_{L,i}$, using the static voltages at the two specified levels in place of the endpoint voltages at 0 and $M$. For the nonlinear diode it is $(n_iV_T)^2Y_{\rm loc,i}(d)^2/R_{L,i}$, where $Y_{\rm loc,i}$ is the receiver-specific inverse of \eqref{eq:diodelocalduty}. Define $\omega_i^{+}=\max\{\omega_i,0\}$ and $\omega_i^{-}=\min\{\omega_i,0\}$.
\begin{proposition}\label{prop:jointbinary}
Over all binary waveforms with unrestricted periods and the prescribed duty fraction, the joint supremum $J^{\star}$ satisfies
\begin{align}
J^{\star}&\ge \left(\operatorname{conc}\left[\sum_i \omega_iQ_i\right]\right)(d_{\rm on}),\label{eq:jointlower}\\
J^{\star}&\le \sum_i \omega_i^{+}(\operatorname{conc}Q_i)(d_{\rm on})\nonumber\\
&\quad+\sum_i \omega_i^{-}(\operatorname{conv}Q_i)(d_{\rm on}).\label{eq:jointupper}
\end{align}
If every positively weighted curve coincides with its concave majorant at $d_{\rm on}$ and every negatively weighted curve coincides with its convex minorant there, rapid switching at that common duty fraction attains the supremum in the limit. In particular, this holds when the positively weighted curves are concave and the negatively weighted curves convex on $[0,1]$.

At a fixed period, suppose the positively weighted curves are convex and the negatively weighted curves concave over the local-duty intervals traversed by their respective single-pulse trajectories. One common contiguous upper-level pulse then maximizes $J$ over all binary profiles with that period and duty fraction. If these curvature conditions hold on $[0,1]$, the unrestricted-period optimum is the common slow-switching limit.
\end{proposition}
\begin{proof}
The upper bound follows from the individual envelopes in Proposition~\ref{prop:individual}, applied separately to each receiver. To attain the lower bound, select at most two local duty fractions realizing the concave majorant of the signed sum in \eqref{eq:jointlower}. In each of two long intervals, use the same rapidly repeated binary waveform for every receiver, with the selected local fraction. Each receiver approaches its corresponding averaged equilibrium as the subperiod decreases. Contractivity makes the contribution of transitions between the long intervals negligible as their durations increase. The overall duty fraction remains $d_{\rm on}$. If all the stated envelope contacts hold, a single local duty fraction attains the upper bound, proving equality.

For the fixed-period claim, the time occupation density of a single pulse minus that of any alternative is nonnegative outside the alternative voltage interval and nonpositive inside it. Both occupation measures have the same mass and the same mean of the local duty fraction for each receiver. Since the local duty fraction increases strictly with voltage, subtracting the secant of $Q_i$ through the alternative's endpoints establishes the individual maximum or minimum according to curvature. This is the same crossing argument used for the nonlinear binary model in Appendix~\ref{app:globaldiode}. The common single pulse attains every required individual extremum simultaneously. If the curvature conditions hold on the whole interval, the two individual envelopes are the endpoint chords and the common slow limit attains them jointly.
\end{proof}
The envelope of the signed sum in \eqref{eq:jointlower} describes an implementable common waveform, whereas the separate envelopes in \eqref{eq:jointupper} allow each receiver to approach its own optimum. A single-pulse search using the exact two-rate expressions or nonlinear quadratures gives another achievable lower bound, which may be larger when the receivers have similar static responses but different response times.

\subsection{Closed-Form Optimum for Arbitrary Profiles With Affine Responses}
For two receivers with affine voltage responses, a closed-form optimum extends beyond binary excitation when their asymmetry ratios satisfy the following conditions. Suppose the driving voltage is $g_i(x_iT)=U_iT/M$ with $U_i>0$ (V), $M>1$, and denote the target and protected receivers by indices $i_{\rm t}$ and $i_{\rm p}$. If
\begin{equation}\label{eq:jointasymcondition}
\Lambda_{i_{\rm t}}\ge 1+M,\qquad 0<\Lambda_{i_{\rm p}}\le1,
\end{equation}
then the exact supremum over \emph{all} admissible profiles in \eqref{eq:constraints} and unrestricted periods is
\begin{align}
\sup_{P,T}(H_{i_{\rm t}}-H_{i_{\rm p}})&=\frac{U_{i_{\rm t}}^2}{R_{L,i_{\rm t}}}\left(\frac{\Lambda_{i_{\rm t}}}{\Lambda_{i_{\rm t}}+M-1}\right)^2\nonumber\\
&\quad-\frac{U_{i_{\rm p}}^2}{R_{L,i_{\rm p}}}\left(\frac{\Lambda_{i_{\rm p}}}{\Lambda_{i_{\rm p}}+M-1}\right)^2.\label{eq:jointaffineopt}
\end{align}
Rapid on-off excitation with duty $1/M$ approaches both required extrema together. To derive the result, write the normalized local power curve as $q(d)=[\Lambda d/(1+(\Lambda-1)d)]^2$, where $\Lambda$ is a receiver's asymmetry ratio. For $\Lambda>2$, its concave majorant is the chord from the origin to $d=1/(\Lambda-1)$, followed by the original curve. The chord is tangent because $q(d)/d$ is maximized there, and the remaining curve is concave since $q''(d)=2\Lambda^2[1-2(\Lambda-1)d]/[1+(\Lambda-1)d]^4$. The first condition in \eqref{eq:jointasymcondition} puts the prescribed duty on the original curve. By \eqref{eq:arballmax}, the target's individual supremum over arbitrary profiles is therefore its rapid on-off power. For the protected receiver, \eqref{eq:arballmin2} gives its individual infimum as the rapid on-off power. Their difference yields an upper bound and the common rapid profile approaches it, proving \eqref{eq:jointaffineopt}.

For normalized upper voltages and load resistances of 1, take $M=2$, normalized charging and discharging times $(0.25,1)$ for the target and $(1,0.5)$ for the protected receiver, unit mean input power, and zero lower voltage. The invariant interval ensures mean-power consistency for both receivers. Equation~\eqref{eq:jointaffineopt} gives the exact gap supremum $16/25-1/9\approx0.53$. The single-pulse gaps at normalized periods 1, 0.1, and 0.01 are 0.49, 0.53, and 0.53, respectively, approaching the bound. The protected receiver discharges faster than it charges, an admissible reduced-model regime absent from the diode calibrations in Section~\ref{sec:numerical}. An engineered discharge path could realize this regime, subject to circuit validation.

For the prescribed-terminal-voltage diode, take $\varrho=1$, normalized input levels 0.5 and 1.5 with equal dwells, and normalized terminal amplitude scales of 6 and 1 for the target and protected receivers, respectively. The normalized static output-voltage ranges are $[1.66,3.87]$ and $[0.06,0.18]$. The critical voltage in \eqref{eq:diodecritical} is $\sqrt{3}-1\approx0.73$, so the target local power curve is concave and the protected curve convex. With equal normalized load-power scales and normalized diode time constants of 1, the exact binary gap supremum given by Proposition~\ref{prop:jointbinary} is 11.18. Direct periodic integration at normalized periods 1 and 0.1 yields gaps of 10.57 and 11.17. The memoryless gap for the same half-duty waveform is 8.84, so memory increases the gap by 26\%. The sixfold disparity in terminal-voltage amplitudes dominates the raw gap. This bound concerns a fixed pair of input levels and unequal static responses. { The unequal-drive memoryless baseline accounts for approximately 79\% of the total power gap. The remaining increase reflects the effect of nonlinear rectifier memory under unequal excitation. Thus, the total gap does not isolate selectivity arising from differences in receiver response times.}

\begin{IEEEbiography}[{\includegraphics[width=1in,height=1.25in,clip,keepaspectratio]{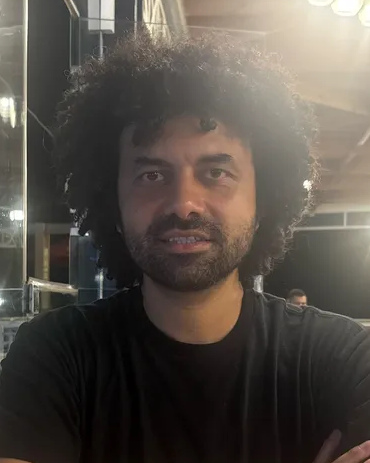}}]{Ahmed El Shafie (Senior Member, IEEE)}
received the Ph.D. degree in electrical engineering from The University of Texas at Dallas, USA, in 2018. He is a Wireless Systems Engineer with Apple Inc., San Diego, CA, USA. From 2018 to 2023, he was a Senior/Staff Systems Engineer with Qualcomm Technologies, Inc., where he contributed to modem product development and 3GPP RAN1 standardization. He is a named inventor on 420 granted U.S. patents and more than 690 U.S. patent applications. He received the 2026 IEEE Communications Society Exemplary Editor Award for IEEE Communications Surveys \& Tutorials, the David Daniel Best Doctoral Thesis Award in 2018, the Jonsson School Industrial Advisory Council Fellowship Award in 2017, three IEEE Transactions on Communications Exemplary Reviewer Awards, and multiple Qualcomm Star Awards. He currently serves as an Editor of the IEEE Transactions on Communications, as a Senior Editor of IEEE Communications Letters, and as an Associate Editor of IEEE Communications Surveys \& Tutorials and IEEE Internet of Things Journal. He has also held editorial and guest editorial roles with several other communications journals. His research interests include wireless system design, physical-layer security, MIMO-OFDM, energy harvesting, and wireless standardization.
\end{IEEEbiography}
\end{document}